\pdfoutput=1
\documentclass[a4paper,11pt]{article}
\usepackage{jheppub}

\usepackage{tikz}
\usetikzlibrary{arrows.meta,calc,patterns}
\definecolor{facL}{RGB}{31,94,168}
\definecolor{facR}{RGB}{196,58,40}
\tikzset{
  ibarr/.style={-{Stealth[length=5pt]},thick},
  iblab/.style={font=\scriptsize},
  ibpA/.style={circle,draw,fill,inner sep=0pt,minimum size=5pt},
  ibpB/.style={circle,draw,fill=white,inner sep=0pt,minimum size=5pt,thick},
}

\usepackage{xcolor}
\usepackage[normalem]{ulem}
\usepackage{xltabular}
\usepackage{booktabs}
\newcolumntype{C}{>{$}c<{$}}
\definecolor{multSzeroRzerozero}{HTML}{01528D}
\definecolor{multStwoRzerozero}{HTML}{2A60D6}
\definecolor{multSfourRzerozero}{HTML}{4E84FD}
\definecolor{multSsixRzerozero}{HTML}{58AEFD}
\definecolor{multSzeroRzeroone}{HTML}{9C0105}
\definecolor{multStwoRzeroone}{HTML}{CD1D04}
\definecolor{multSfourRzeroone}{HTML}{FE6857}
\definecolor{multSzeroRzerotwo}{HTML}{0B7542}
\definecolor{multStwoRzerotwo}{HTML}{1BB167}
\definecolor{multSzeroRzerothree}{HTML}{9B8D06}
\definecolor{multSzeroRtwozero}{HTML}{D93689}
\definecolor{multStwoRtwozero}{HTML}{FF69C6}
\definecolor{multSzeroRtwoone}{HTML}{00899F}
\definecolor{multSoneRonezero}{HTML}{6131BA}
\definecolor{multSthreeRonezero}{HTML}{C45DD8}
\definecolor{multSoneRoneone}{HTML}{9B9B9B}

\newcommand{\bP}{\mathbf{P}}
\newcommand{\bQ}{\mathbf{Q}}

\preprint{DESY-26-196}
\title{\boldmath Quantum Spectral Curve for Generic States of the Wilson Line Defect CFT in $\mathcal{N}=4$ Super-Yang-Mills}

\author[a]{\'Arp\'ad Heged\H{u}s,}
\author[b]{Julius Julius}
\author[c]{and Nika Sergeevna Sokolova}

\affiliation[a]{HUN-REN Wigner Research Centre for Physics,
  H-1525 Budapest 114, P.O.B. 49, Hungary}
\affiliation[b]{Laboratoire de Physique de l'\'Ecole Normale Sup\'erieure, Universit\'e Paris Sciences et Lettres,
  Centre National de la Recherche Scientifique, Sorbonne Universit\'e, Universit\'e Paris Cit\'e,\\
  24 rue Lhomond, 75005 Paris, France}
\affiliation[c]{Deutsches Elektronen-Synchrotron DESY,
  Notkestra\ss e 85, 22607 Hamburg, Germany}

\emailAdd{hegedus.arpad@wigner.hun-ren.hu}
\emailAdd{julius.julius@phys.ens.fr}
\emailAdd{nika.sokolova@desy.de}

\abstract{
We find a new class of solutions of the quantum spectral curve (QSC) of the supersymmetric Wilson line defect in planar $\mathcal{N}=4$ Super-Yang-Mills theory, which had not been considered before.
The integrable boundary conditions imposed by the defect imply that the states of the defect CFT are invariant under a combination of the two discrete symmetries of the QSC, and need not be invariant under each of them.
Until now, the QSC had been solved for a part of the defect spectrum, in which all the states were invariant under both discrete symmetries individually.
The new solutions describe the states that are invariant only under the combination.
With these, the whole planar defect spectrum should be accessible.
We construct the perturbative and the numerical solution for both types of states.
As a result, we obtain the scaling dimensions of all 230 long multiplets of the defect CFT with bare dimension $\Delta_0\leq 4$, to three loops with exact coefficients, and up to the 't~Hooft coupling $\lambda\sim 600$ numerically.
We validate our construction and the obtained data against the state counting at zero and infinite coupling, as well as the predictions for the first correction to the dimensions at strong coupling, due to Ferrero and Meneghelli, finding agreement in all cases.
We have made the code of the numerical solver and the data publicly available via a {\tt \href{https://github.com/julius-julius/qsc}{GitHub}} repository.
}

\begin{document}
\maketitle
\flushbottom

\section{Introduction}

In this paper, we study the supersymmetric Wilson line defect in planar $\mathcal{N}=4$ Super-Yang-Mills (SYM) theory~\cite{Maldacena:1998im,Erickson:2000af,Rey:1998ik}. This theory has been studied in many contexts over the past years, and is relevant for many aspects of the $\mathcal{N}=4$ SYM physics, probing the bulk space. 

\begin{figure}[!b]
\centering
\IfFileExists{fig_spectrum.pdf}{\includegraphics[width=0.9\linewidth]{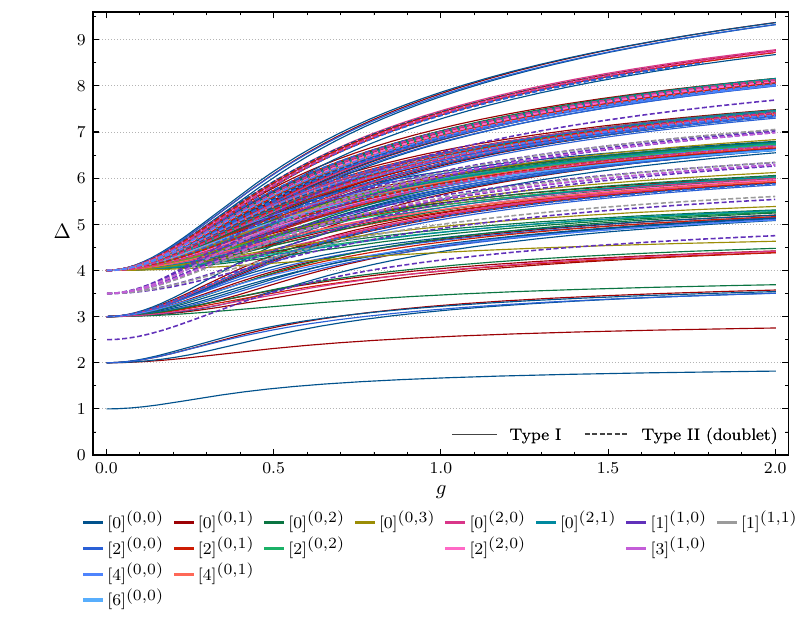}}{\fbox{fig\_spectrum.pdf}}
\caption{{The scaling dimensions $\Delta(g)$ of the long multiplets with $\Delta_0\leq4$ as functions of the coupling $g$.
The figure shows 188 curves: the 146 states of Type~I as solid lines and the 42 doublets of Type~II as dashed lines.
The colour gives the quantum numbers $[S]^{(R_1,R_2)}$ of the multiplet, as listed in table~\ref{tab:countweak} of section~\ref{sec:count}.
Each representation $(R_1,R_2)$ has its own shade, which is lighter for larger $S$.}}
\label{fig:spectrum}
\end{figure}

Operators can be inserted along the Wilson line, and their correlators behave as those of a one-dimensional defect conformal field theory (CFT)~\cite{Drukker:2006xg}.
In the planar limit, $N\to\infty$ for the gauge group $\mathrm{SU}(N)$, the scaling dimensions of these insertions are functions of the 't~Hooft coupling. At strong coupling the Wilson line is dual to a string world-sheet that ends on it~\cite{Giombi:2017cqn}.

The Wilson line, together with its cusped version, provides a perfect playground for various ideas and methods, such as
for supersymmetric localisation
\cite{Erickson:2000af,Drukker:2000rr,Pestun:2007rz,Correa:2012at,Fiol:2012sg,Giombi:2018qox,Giombi:2018hsx,Giombi:2021zfb},
for perturbative and analytical bootstrap \cite{Barrat:2020vch,Barrat:2021tpn,Barrat:2022eim,Artico:2024wut,Artico:2024wnt,Liendo:2016ymz,Barrat:2022psm,Bianchi:2022ppi,Gimenez-Grau:2023fcy,Girault:2025kzt,Belton:2025ief,Chen:2026iai},
as well as for superconformal bootstrap
\cite{Ferrero:2021bsb,Ferrero:2023znz,Ferrero:2023gnu,Liendo:2018ukf,Barrat:2021yvp}, integrated constraints
\cite{Cavaglia:2022qpg,Cavaglia:2022yvv,Drukker:2022pxk,Pufu:2023vwo,Gabai:2025zcs,Kong:2025sbk,Drukker:2025dfm,Niarchos:2023lot,Billo:2024kri,Dempsey:2024vkf,Dorigoni:2024vrb,Dorigoni:2024csx,DeLillo:2025hal,DeLillo:2025eqg,Girault:2025kzt,Belton:2025ief,DeLillo:2026gyy,Erhan:2026qsr}
and, recently, the bootstrap of cusped defects \cite{Bianchi:2026dhj,Lanzetta:2026ogn}. The theory of the defect has
been essential in bridging together integrability and conformal bootstrap via the Bootstrability program
\cite{Cavaglia:2021bnz,Cavaglia:2022qpg,Cavaglia:2022yvv,Cavaglia:2023mmu,Cavaglia:2024dkk}, and in understanding the
aspects of integrability of $\mathcal{N}=4$ in the presence of the defect
\cite{Correa:2018fgz,Chernikov:2026lcv,Drukker:2006xg,Correa:2012hh,Drukker:2012de,Gromov:2012eu,Gromov:2013qga,Bajnok:2013sya,Kim:2017phs,Kiryu:2018phb}.
In the ladders limit, the cusp anomalous dimension and three-point functions are known at finite coupling
\cite{Correa:2012nk,Kim:2017sju,Cavaglia:2018lxi,McGovern:2019sdd}. Integrability also describes other defects of
$\mathcal{N}=4$ SYM, such as the D3--D5 domain wall and the 't~Hooft line
\cite{deLeeuw:2015hxa,Kristjansen:2023ysz,Gombor:2024api,Kristjansen:2024map,Kristjansen:2024dnm}. The physics of the
Wilson line defect is relevant for the scattering amplitudes, for instance, on the Coulomb branch
\cite{Alday:2025pmg,Alday:2026cpk}, as well as for unveiling the spectrum of the AdS flux tubes
\cite{Gabai:2025hwf,Gabai:2026myo,Gorbenko:2026zcu}.

\begin{figure}[!t]
\centering
\begin{minipage}[t]{0.48\linewidth}
\centering
\IfFileExists{fig_spectrum_singlets.pdf}{\includegraphics[width=\linewidth]{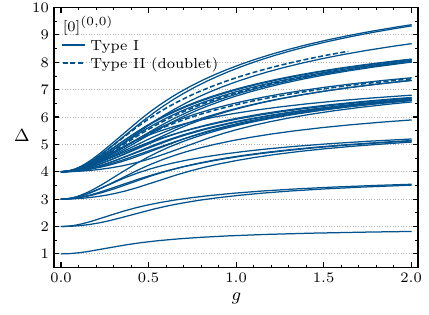}}{\fbox{fig\_spectrum\_singlets.pdf}}
\caption{The scalar states, with the quantum numbers $[0]^{(0,0)}$.
The figure shows the 34 long multiplets with these quantum numbers and $\Delta_0\leq4$: 28 states of Type~I as solid lines and 3 doublets of Type~II as dashed lines.}
\label{fig:singlets}
\end{minipage}\hfill
\begin{minipage}[t]{0.48\linewidth}
\centering
\IfFileExists{fig_spectrum_fermions.pdf}{\includegraphics[width=\linewidth]{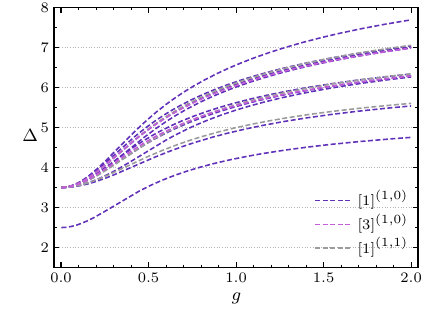}}{\fbox{fig\_spectrum\_fermions.pdf}}
\caption{The fermionic states.
The figure shows the 28 long multiplets with odd $S$ and $\Delta_0\leq4$, which form 14 doublets of Type~II, as dashed lines in the colours of the multiplets $[1]^{(1,0)}$, $[3]^{(1,0)}$ and $[1]^{(1,1)}$, as in Figure~\ref{fig:spectrum}.}
\label{fig:fermions}
\end{minipage}
\end{figure}

The Quantum Spectral Curve (QSC) gives the spectrum of local operators of the planar theory at any coupling~\cite{Gromov:2013pga,Gromov:2014caa, Gromov:2015wca,Hegedus:2016eop}, and it was adapted to the cusped Wilson line~\cite{Gromov:2015dfa, Gromov:2016rrp} and to the insertions on the straight Wilson line, that is, to the defect CFT~\cite{Grabner:2020nis}.
Its spectrum has been studied with integrability~\cite{Correa:2018fgz,Grabner:2020nis,Julius:2021uka,Cavaglia:2021bnz,Cavaglia:2024dkk,Julius:2025dce}. Firstly, the spectrum of a sub-sector of operator insertions was found at one loop \cite{Correa:2018fgz,Drukker:2006xg,Alday:2007he}. Then, the first excited state has been found non-perturbatively numerically with QSC \cite{Grabner:2020nis}, followed by the twist-2 states \cite{Julius:2021uka}, first  of scalar states \cite{Julius:2021uka}, $R$-charged states \cite{Cavaglia:2024dkk}, and states with spin \cite{Julius:2025dce}. All these states are of one type, which we call Type~I below. However, the QSC of the Wilson line has a further class of solutions, not considered before, which describes states with non-trivial discrete symmetry of the underlying integrable boundary, as will be introduced. With this new class of states, the spectrum of the excited states should be complete. 

Thus, in this paper, we construct this new class of solutions.
The solutions of the QSC of the Wilson line are then of two types, which we call ``Type~I'' and ``Type~II'', and which differ in their behaviour under the two discrete symmetries of the QSC: the left-right (LR) symmetry and the parity, the reflection $u\to-u$ of the spectral parameter (as will be introduced in Section \ref{sec:qsc}).
A Type~I state is invariant under each of the two separately, and its functions $\mathbf{P}_a$ have a definite parity; a Type~II state is invariant only under their combination, and the Type~II states come in pairs with the same dimension which we call ``doublets''.

We solve the QSC perturbatively to three loops and numerically up to $\lambda\sim600\footnote{At the time of writing, nine of the 188 solutions have not yet reached this coupling, which is $g=2$ in the normalisation of~\eqref{eq:g}: the states of Type~I ${}_{4}[2;01;3]_{2}$ and ${}_{4}[2;01;3]_{8}$ and the doublets of Type~II ${}_{4}[0;00;3]_{9}$, ${}_{4}[2;00;3]_{12}$, ${}_{4}[2;00;3]_{13}$, ${}_{4}[2;00;3]_{14}$, ${}_{4}[2;00;3]_{16}$, ${}_{4}[2;01;3]_{15}$ and ${}_{4}[2;20;3]_{7}$, in the labels of~\eqref{eq:stateID}. Their data end between $g=1.64$ and $g=1.995$.}$ for all 230 long multiplets with bare dimension $\Delta_0\leq4$: 146 states of Type~I and 42 doublets of Type~II, whose dimensions Figure~\ref{fig:spectrum} shows as functions of the coupling.
Our solutions account for every long multiplet with $\Delta_0\leq4$ of the count at zero coupling~\cite{Ferrero:2023znz,Julius:2025dce}.
At strong coupling the dimension of a solution approaches a value $\Delta_\infty$, and all our solutions reproduce the prediction of~\cite{Ferrero:2021bsb,Ferrero:2023gnu} at the first order.

We make the code of the numerical solver publicly available via {\tt \href{https://github.com/julius-julius/qsc}{GitHub}},\footnote{\url{https://github.com/julius-julius/qsc}} alongside the scripts that drive a run. We also share the perturbative data and the numerical values of $\Delta(g)$ of all 188 solutions.

For reader's convenience, we show the plots of the dimensions of some important sectors. Figure~\ref{fig:singlets} shows the scalar states (states with the quantum numbers $[0]^{(0,0)}$, as introduced in Section \ref{sec:model}), and Figure~\ref{fig:fermions} the fermionic states, those with odd $S$ and half-integer $\Delta_0$, all of which are doublets of Type~II. 

Our paper is organised as follows. In Section~\ref{sec:setup}, we describe the Wilson line defect and the essentials of its QSC description.
Section~\ref{sec:pert} describes our procedure to find the perturbative solution at weak coupling, and Section~\ref{sec:num} the numerical algorithm at finite coupling.
In Section~\ref{sec:results}, we discuss our results further: the count of the states and the comparison at strong coupling with the available predictions \cite{Ferrero:2021bsb, Ferrero:2023gnu}.
We conclude in Section~\ref{sec:conclusion}, and discuss potential use of this spectrum. In the end, we provide the Appendix~\ref{app:data}, which gives the spectral data of all the states with $\Delta_0\leq4$, together with the Appendix \ref{app:exact}, which lists perturbative dimensions at weak coupling.

\section{Setup}
\label{sec:setup}
{In this section we will describe the setup of this paper.
In section~\ref{sec:model} we will introduce the supersymmetric Wilson line, the 1D defect CFT that lives on it, the symmetries that the Wilson line preserves and how the states are labelled.
Then, in section~\ref{sec:qsc} we will describe the QSC description of the Wilson line defect CFT.}

\subsection{The supersymmetric Wilson line defect}
\label{sec:model}
{We study the 1D defect CFT that lives on the straight supersymmetric Wilson line (Malda\-cena--Wilson line), in planar $\mathcal{N}=4$ SYM~\cite{Maldacena:1998im,Erickson:2000af}.
Consider the supersymmetric Wilson line:
\begin{equation}\label{eq:MWL}
  \mathcal{W}=\operatorname{Tr}W_{-\infty}^{+\infty}\,,\qquad
  W_{t_1}^{t_2}\equiv\operatorname{P}\exp\int_{t_1}^{t_2}dt\,\Big(i\,A_\mu\,\dot x^\mu+\Phi_{\parallel}\,|\dot x|\Big)\,,
\end{equation}
where $x^\mu(t)$ is a straight line parametrised by $t$, $\operatorname{P}$ denotes path ordering and $A_\mu$ is the gauge field.
In addition to the gauge field, the Wilson line couples to one of the six real scalars of the theory, which we denote as $\Phi_\parallel$.
The other five scalars, $\Phi_\perp^m$ with $m=1,\dots,5$, do not couple to the Wilson line.}

\begin{figure}[ht]
\centering
\begin{tikzpicture}[>=stealth,line cap=round]
  \draw[line width=1.6pt] (-5.2,0) -- (5.2,0);
  \draw[line width=1.6pt,dotted] (-6.0,0) -- (-5.3,0);
  \draw[line width=1.6pt,dotted] (5.3,0) -- (6.0,0);
  \fill (-1.4,0) circle (3.2pt);
  \fill (2.0,0) circle (3.2pt);
  \node[above=5pt] at (-1.4,0) {$\mathcal{O}_1(t_1)$};
  \node[above=5pt] at (2.0,0) {$\mathcal{O}_2(t_2)$};
  \node[below=4pt] at (-3.6,0) {$W_{-\infty}^{t_1}$};
  \node[below=4pt] at (0.3,0) {$W_{t_1}^{t_2}$};
  \node[below=4pt] at (3.8,0) {$W_{t_2}^{+\infty}$};
  \draw[->] (-6.0,-1.2) -- (6.0,-1.2) node[right] {$t$};
\end{tikzpicture}
\caption{{The straight supersymmetric Wilson line~\eqref{eq:MWL} along the coordinate $t$, with two insertions $\mathcal{O}_1$ and $\mathcal{O}_2$ at the points $t_1$ and $t_2$. The segments $W$ of the Wilson line connect consecutive insertions and extend to $t=\pm\infty$. The expectation value of this configuration, divided by that of the Wilson line alone, is the two-point function $\langle\langle\mathcal{O}_1(t_1)\,\mathcal{O}_2(t_2)\rangle\rangle$ of the defect CFT~\eqref{eq:corr}.}}
\label{fig:line}
\end{figure}
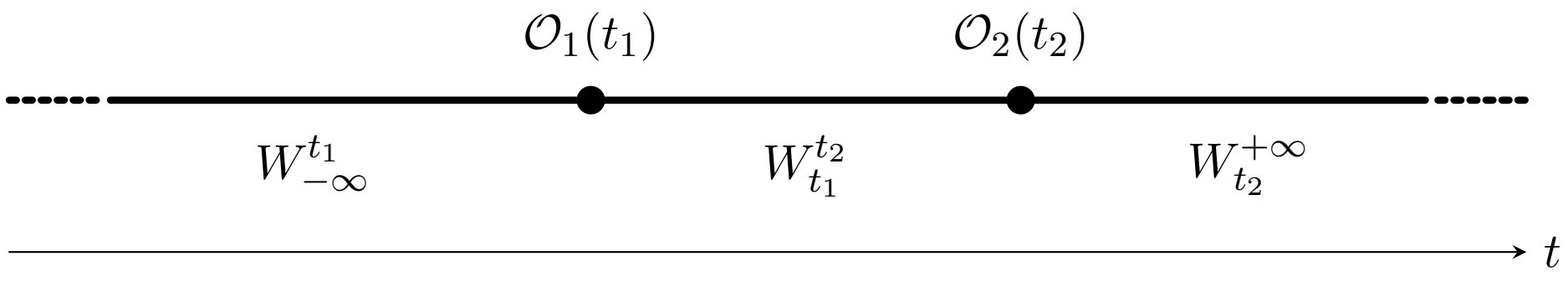

{Products of the fundamental fields of $\mathcal{N}=4$ SYM and their covariant derivatives can be inserted along the Wilson line. Define the following observable:
\begin{equation}\label{eq:corr}
  \langle\langle\mathcal{O}_1(t_1)\cdots\mathcal{O}_n(t_n)\rangle\rangle
  \equiv\frac{\big\langle\operatorname{Tr}\operatorname{P}\big[W_{-\infty}^{t_1}\,\mathcal{O}_1(t_1)\,W_{t_1}^{t_2}\cdots W_{t_{n-1}}^{t_n}\,\mathcal{O}_n(t_n)\,W_{t_n}^{+\infty}\big]\big\rangle}{\langle\mathcal{W}\rangle}\,,
\end{equation}
for $t_1<t_2<\dots<t_n$, 
where $\mathcal{O}_n$ corresponds to an insertion made with some fields and their covariant derivatives,
as drawn in figure~\ref{fig:line}.
It was observed in~\cite{Drukker:2006xg} that such observables behave like $n$-point functions in a one-dimensional defect CFT.}

{The states of this theory are characterised by their charges under the symmetries that the Wilson line preserves, which we describe below.
We normalise an operator $\mathcal{O}$ of definite scaling dimension $\Delta$ so that its two-point function reads
\begin{equation}\label{eq:2pt}
  \langle\langle\mathcal{O}(t_1)\,\bar{\mathcal{O}}(t_2)\rangle\rangle=\frac{1}{|t_1-t_2|^{2\Delta}}\,,
\end{equation}
where $\bar{\mathcal{O}}$ is the conjugate operator~\cite{Cavaglia:2024dkk}.
}

{We work in the planar limit at fixed 't~Hooft coupling $\lambda=g_{\rm YM}^2N$, and use the coupling
\begin{equation}\label{eq:g}
  g\equiv\frac{\sqrt{\lambda}}{4\pi}\,.
\end{equation}
The scaling dimension of an insertion is then a function $\Delta(g)$.
At weak coupling it starts at the bare dimension $\Delta_0$ of the free theory, $\Delta=\Delta_0+O(g^2)$.}

{We now describe the continuous symmetries of the bulk theory that the Wilson line preserves~\cite{Liendo:2016ymz,Cavaglia:2021bnz,Cavaglia:2024dkk,Julius:2025dce}.
The four-dimensional conformal group breaks into
\begin{equation}\label{eq:spacetime}
  \mathrm{SO}(4,2)\;\to\;\mathrm{SO}(1,2)\times\mathrm{SO}(3)\,,\qquad\mathrm{SO}(3)\cong\mathrm{SU}(2)\,.
\end{equation}
The first factor, $\mathrm{SO}(1,2)\cong\mathrm{SL}(2,\mathbb{R})$, is the conformal group of the Wilson line, which contains the translation, the dilatation and the special conformal transformation along $t$.
The second factor rotates the three directions transverse to the Wilson line.}

{Since the Wilson line couples to $\Phi_\parallel$, it chooses a direction in the space of the six scalars, and the R-symmetry breaks to
\begin{equation}\label{eq:Rsym}
  \mathrm{SO}(6)\cong\mathrm{SU}(4)\;\to\;\mathrm{SO}(5)\cong\mathrm{USp}(4)\,.
\end{equation}
The supersymmetric Wilson line is half-BPS: it preserves 16 of the 32 supercharges of $\mathrm{PSU}(2,2|4)$.
Together with the bosonic symmetries above they generate the superconformal group of the defect CFT~\cite{Liendo:2016ymz,Cavaglia:2021bnz,Cavaglia:2024dkk},
\begin{equation}\label{eq:osp}
  \mathrm{PSU}(2,2|4)\;\to\;\mathrm{OSp}(4^*|4)\,.
\end{equation}
Its bosonic subgroup is $\mathrm{SO}(1,2)\times\mathrm{SU}(2)\times\mathrm{USp}(4)$.}

{{The insertions organise into multiplets of $\mathrm{OSp}(4^*|4)$. 
The dimensions of states of long multiplets are not protected, and are non-trivial functions of the coupling $g$.}
The anomalous dimensions of all members of a supermultiplet are the same, and hence 
we label a multiplet by {the charges of its superconformal primary} under this bosonic subgroup: the scaling dimension $\Delta$ of $\mathrm{SO}(1,2)$, the Dynkin label $S$ of $\mathrm{SU}(2)$, and the two Dynkin labels $(R_1,R_2)$ of $\mathrm{USp}(4)$.
}
Therefore, we denote the multiplet as $[S]^{(R_1,R_2)}_{\Delta}$.
{We call a state bosonic if it contains an even number of fermionic fields at zero coupling, and fermionic otherwise. For a bosonic state $S$ and $R_1$ are even, and for a fermionic state both are odd.}

{The fundamental fields of $\mathcal{N} = 4$ SYM, from which the states are built, decompose under the preserved symmetry as follows.
The six scalars split into the singlet $\Phi_\parallel$ and the vector $\Phi^m_\perp$ of $\mathrm{SO}(5)$~\cite{Julius:2025dce}.
The four Weyl fermions and their conjugates combine into two sets of eight fermions, each a spinor $(1,0)$ of $\mathrm{USp}(4)$ and a doublet of $\mathrm{SU}(2)$.
The field strength splits into $F_{ti}$ and $F_{ij}$, where $i,j=1,2,3$ label the transverse directions.
The covariant derivative $D_t$ along the Wilson line generates conformal descendants, while the transverse derivatives $D_i$ carry $\mathrm{SU}(2)$ spin.}

{At zero coupling several states can share the bare dimension $\Delta_0$, the label $S$ and the labels $(R_1,R_2)$.
Following~\cite{Cavaglia:2024dkk,Julius:2025dce}, we therefore identify a state by its State ID
\begin{equation}\label{eq:stateID}
  {}_{\Delta_0}[S;R_1R_2;T]_{\texttt{sol}}\,.
\end{equation}
Here $T$ is the twist, the number of fundamental fields, or letters, in the state at zero coupling.
A letter is a field together with the transverse derivatives $D_i$ that act on it; the derivatives $D_t$ along the Wilson line are not counted.
The label $\texttt{sol}$ is a multiplicity label, which numbers the states with the same $\Delta_0$, $S$, $(R_1,R_2)$ and $T$, where a doublet of Type~II counts as one (section~\ref{sec:types}).} For example, the insertion of $\Phi_\parallel$ has $\Delta_0=1$ and $T=1$, and its State ID is ${}_{1}[0;00;1]_{1}$.

At strong coupling the Wilson line is dual to an open string in $AdS_5\times S^5$ whose world-sheet ends on the Wilson line and spans an $AdS_2$.
At infinite coupling a state is a word built from the fluctuations of the string world-sheet~\cite{Giombi:2017cqn,Ferrero:2023znz} and their derivatives along the Wilson line.
We write $\Delta_\infty$ for the limit of $\Delta$ as $g\to\infty$.
The fluctuations are five bosons of dimension 1 in the vector $(0,1)$ of $\mathrm{USp}(4)$, eight fermions of dimension $\frac32$ in the spinor $(1,0)$ of $\mathrm{USp}(4)$ and the doublet $[1]$ of $\mathrm{SU}(2)$, and three bosons of dimension 2 in the triplet $[2]$ of $\mathrm{SU}(2)$.

{This completes the description of the Wilson line and of the labels of its states.
In the next section we will describe the quantum spectral curve, from which we obtain the scaling dimension $\Delta(g)$ of each of these states.}

\subsection{QSC description}
\label{sec:qsc}
{The QSC describes the spectrum of local operators in planar $\mathcal{N}=4$ SYM at any coupling~\cite{Gromov:2013pga,Gromov:2014caa}. It was adapted to the cusped Wilson line in~\cite{Gromov:2015dfa} and to insertions into the straight Wilson line in~\cite{Grabner:2020nis}, and it was used for the spectrum of the Wilson line in~\cite{Cavaglia:2021bnz,Cavaglia:2022qpg,Cavaglia:2023mmu,Cavaglia:2024dkk,Julius:2025dce,Julius:2021uka}.

\subsubsection{QSC essentials.}
The QSC is a Riemann-Hilbert problem on Q-functions: functions of a complex variable $u$ called the spectral parameter.
In practice one only needs to specify a subset of all Q-functions, in order to close the system.
They are: four functions $\mathbf{P}_a(u)$ with a single square-root cut on $u\in[-2g,2g]$, four functions $\mathbf{Q}_i(u)$ with an infinite ladder of cuts in the lower half-plane, and the functions $Q_{a|i}(u)$ that link them through the QQ-relations. 

{Let us introduce the notation $f^{\pm}=f(u\pm\tfrac i2)$ and $f^{[n]}=f(u+\tfrac{n i}{2})$, which correspond to integer shifts of a function $f(u)$ along the imaginary axis.
The QQ-relations read
\begin{equation}
\label{eq:QQ}
  Q_{a|i}^{+}-Q_{a|i}^{-}=\mathbf{P}_a\mathbf{Q}_i\,,\qquad
  \mathbf{Q}_i=-\mathbf{P}^a\,Q_{a|i}^{\pm}\,,\qquad
  \mathbf{P}_a=-\mathbf{Q}^i\,Q_{a|i}^{\pm}\,,\qquad
  Q_{a|i}\,Q^{a|j}=-\delta_i^j\,,
\end{equation}
with a sum over repeated indices.
{The Q-functions with upper indices satisfy
\begin{equation}\label{eq:QQup}
\begin{gathered}
  Q^{a|i\,+}-Q^{a|i\,-}=\mathbf{P}^a\mathbf{Q}^i\,,\qquad
  \mathbf{Q}^i=\mathbf{P}_a\,Q^{a|i\,\pm}\,,\qquad
  \mathbf{P}^a=\mathbf{Q}_i\,Q^{a|i\,\pm}\,,\\
  \det Q_{a|i}=\det Q^{a|i}=1\,.
\end{gathered}
\end{equation}}
{The Q-functions, together with the QQ-relations between them, form the Q-system.} One of the consequences of the {QQ-relations} is that
\begin{align}
    \bP_a\bP^a=0\;,\qquad \bQ_i\bQ^i=0\;.
\end{align}
The first two relations of \eqref{eq:QQ} combine into a closed equation for $Q_{a|i}$, in which only $\bP_a$ and $\bP^a$ appear:
\begin{equation}\label{eq:QQclosed}
  Q^+_{a|i}-Q^-_{a|i}=-\bP_a\bP^bQ^{{\pm}}_{b|i}  .
\end{equation}
{The QQ-relations have a symmetry that we use below.} As for local operators~\cite{Gromov:2014caa}, the QQ-relations \eqref{eq:QQ} are invariant under the linear transformations
\begin{equation}
 \bP_a\to H_a{}^b\bP_b,\ \ \ \bP^a\to\bP^b\,(H^{-1})_b{}^a,\ \ \ Q_{a|i}\to H_a{}^b\,Q_{b|i},
\end{equation}
with a constant matrix $H$. They leave $\bQ_i$ and $\tilde\bQ_i$, and with them
the gluing conditions \eqref{eq:gluing}, unchanged, so that solutions related by $H$ describe the same state: $H$ is a
gauge symmetry. {This symmetry is called H-symmetry.}

{The QSC has two discrete symmetries~\cite{Gromov:2014caa,Gromov:2023hzc}. The first is the left-right (LR) symmetry. It exchanges the Q-functions with lower indices and those with upper indices, and it corresponds to the exchange of the left and the right $\mathfrak{su}(2|2)$ subalgebras of $\mathfrak{psu}(2,2|4)$. The second is the parity symmetry, the reflection $u\to-u$ of the spectral parameter. The Wilson line represents an integrable boundary condition that couples the two symmetries~\cite{Correa:2012hh,Drukker:2012de}: every state on the Wilson line is invariant under their combination, and, as the Type~II states of section~\ref{sec:types} show, it need not be invariant under either of them individually.}
For the Wilson line the functions {$\mathbf{P}^a$} {therefore} satisfy a simple relation with {the $\mathbf{P}_a$}:
the {$\mathbf{P}^a$} may be obtained from the {$\mathbf{P}_a$ by} taking $u \to -u$  and  contracting them with a matrix:
\begin{align}\label{eq:chi}
    \chi=\begin{pmatrix}0&0&0&-1\\0&0&1&0\\0&-1&0&0\\1&0&0&0\end{pmatrix}\;.
\end{align}
{We give the precise relation in section~\ref{sec:types}.}
Finally, we introduce the Zhukovsky variable
\begin{equation}\label{eq:zhukovsky}
  x(u)=\frac{u+\sqrt{u-2g}\,\sqrt{u+2g}}{2g}\,,\qquad x+\frac1x=\frac ug\,,
\end{equation}
which maps the cut $[-2g,2g]$ to the unit circle and behaves as $x\simeq u/g$ at large $u$.

}

\paragraph{Asymptotics.}
\label{sec:asymptotics}
At large $u$ the single-index functions have the following asymptotics
\begin{equation}\label{eq:asym}
  \mathbf{P}_a\simeq A_a\,u^{\hat p_a}\,,\qquad
  \mathbf{P}^a\simeq A^a\,u^{-\hat p_a-1}\,,\qquad
  \mathbf{Q}_i\simeq B_i\,u^{\hat q_i}\,,\qquad
  \mathbf{Q}^i\simeq B^i\,u^{-\hat q_i-1}\,,
\end{equation}
with the powers
\begin{equation}
\label{eq:powers}
\begin{aligned}
  \hat p&=\Big(-\tfrac52-R_1-R_2\,,\ -\tfrac32-R_2\,,\ \tfrac12+R_2\,,\ \tfrac32+R_1+R_2\Big)\,,\\
  \hat q&=\Big(\tfrac32+\Delta+\tfrac{S}{2}\,,\ \tfrac12+\Delta-\tfrac{S}{2}\,,\ -\tfrac32-\Delta+\tfrac{S}{2}\,,\ -\tfrac52-\Delta-\tfrac{S}{2}\Big)\,.
\end{aligned}
\end{equation}
{For these powers $\mathbf{Q}_1$ and $\mathbf{Q}_2$ grow at large $u$, and $\mathbf{Q}_3$ and $\mathbf{Q}_4$ decay.}

{%
{We notice that the powers $\hat p_a$ are half-integers, and the powers $\hat q_i$ are half-integers shifted by $\pm\Delta$. We therefore also introduce $\mathbf{p}_a=\mathbf{P}_a/\sqrt u$ and $\mathbf{q}_i=\mathbf{Q}_i/\sqrt u$.}
The $\mathbf{P}_a$ can be expanded as
\begin{equation}
\label{eq:Pexp}
  \mathbf{P}_a=A_a\,\sqrt u\,(g x)^{\hat p_a-\frac12}\Big(1+\sum_{n=1}^{\infty}\frac{c_{a,n}}{x^{n}}\Big)\,,
\end{equation}
which converges on the whole first sheet and around the cut. We parametrise the solution by the coefficients $c_{a,n}$ and by $\Delta$.}

{The QQ-relations fix the products of the leading coefficients~\eqref{eq:asym}. Therefore, we have 
\begin{equation}\label{eq:AAgeneral}
  A_aA^a=-i\,\frac{\prod_{j=1}^4(\hat p_a+\hat q_j+1)}{\prod_{b\neq a}(\hat p_a-\hat p_b)}\,,\qquad
  B_iB^i=-i\,\frac{\prod_{b=1}^4(\hat p_b+\hat q_i+1)}{\prod_{j\neq i}(\hat q_i-\hat q_j)}\,.
\end{equation}
}
{The leading coefficients obey $A^a=\chi^{ab}A_b$ and $B^i=\chi^{ij}B_j$, so that
{\medmuskip=0mu
{%
\begin{equation}\label{eq:AABB}
\begin{aligned}
  A_1A_4&=-\tfrac{i}{2}\,\frac{\begin{array}{c}(\Delta+\tfrac{S}{2}-R_1-R_2)(\Delta-\tfrac{S}{2}-R_1-R_2-1)\\(\Delta-\tfrac{S}{2}+R_1+R_2+3)(\Delta+\tfrac{S}{2}+R_1+R_2+4)\end{array}}{(R_1+1)(R_1+R_2+2)(R_1+2R_2+3)}\,,\\[3pt]
  A_2A_3&=-\tfrac{i}{2}\,\frac{\begin{array}{c}(\Delta-\tfrac{S}{2}-R_2)(\Delta+\tfrac{S}{2}-R_2+1)\\(\Delta-\tfrac{S}{2}+R_2+2)(\Delta+\tfrac{S}{2}+R_2+3)\end{array}}{(R_1+1)(R_2+1)(R_1+2R_2+3)}\,,\\[3pt]
  B_1B_4&=\tfrac{i}{2}\,\frac{\begin{array}{c}(\Delta+\tfrac{S}{2}-R_1-R_2)(\Delta+\tfrac{S}{2}-R_2+1)\\(\Delta+\tfrac{S}{2}+R_2+3)(\Delta+\tfrac{S}{2}+R_1+R_2+4)\end{array}}{(2\Delta+3)(S+1)(\Delta+\tfrac{S}{2}+2)}\,,\\[3pt]
  B_2B_3&=\tfrac{i}{2}\,\frac{\begin{array}{c}(\Delta-\tfrac{S}{2}-R_2)(\Delta-\tfrac{S}{2}-R_1-R_2-1)\\(\Delta-\tfrac{S}{2}+R_2+2)(\Delta-\tfrac{S}{2}+R_1+R_2+3)\end{array}}{(2\Delta+3)(S+1)(\Delta-\tfrac{S}{2}+1)}\,.
\end{aligned}
\end{equation}%
}}%
We normalise $A_1=A_2=B_3=B_4=1$.}
{The products $A_1A_4$ and $B_2B_3$ contain the factor $\Delta-1-R_1-R_2-\tfrac{S}{2}$, which vanishes at the unitarity bound of long multiplets. For a state that sits at this bound at $g=0$, the coefficients $A_4$ and $B_2$ are therefore of order $g^2$.
{We write $\ell=\Delta_0-1-R_1-R_2-\tfrac S2$; these states have $\ell=0$.}
}

\paragraph{{Gluing conditions.}}\label{sec:gluing}

{Let us now consider the condition that closes the Q-system, which is called the gluing condition. It relates functions on different sheets, and thus ``glues'' them together.}

We denote by $\tilde\bQ_i$ the continuation of $\bQ_i$ through its cut on the real axis. Since $Q^+_{a|i}$ has no cut on the real axis, the second relation of \eqref{eq:QQ}, $\bQ_i=-\bP^aQ^+_{a|i}$,
continues to
\begin{equation}
\tilde\bQ_i=-\tilde\bP^a\,Q^+_{a|i},
\label{eq:Qtilde}
\end{equation}
where $\tilde\bP^a$ is obtained from \eqref{eq:Pexp} with \eqref{eq:PtypeI}, or from \eqref{eq:PupII}, by $x\to1/x$. The gluing
conditions of~\cite{Grabner:2020nis} relate $\tilde\bQ_i(u)$ to $\bQ_i(-u)$. In terms of
\begin{equation}
\mathbf q_i(u)=\frac{\bQ_i(u)}{\sqrt u}=-\frac{\bP^a(u)\,Q^+_{a|i}(u)}{\sqrt u},\qquad
\tilde{\mathbf q}_i(u)=\frac{\tilde\bQ_i(u)}{\sqrt u}=-\frac{\tilde\bP^a(u)\,Q^+_{a|i}(u)}{\sqrt u},
\label{eq:qqtilde}
\end{equation}
they read, for every state,
\begin{equation}
\begin{pmatrix}\tilde{\mathbf q}_1(u)\\ \tilde{\mathbf q}_2(u)\\ \tilde{\mathbf q}_3(u)\\ \tilde{\mathbf q}_4(u)\end{pmatrix}
=\underbrace{\begin{pmatrix}1&0&0&0\\ 0&1&0&0\\ \alpha\sinh(2\pi u)&0&1&0\\ 0&s\,\alpha\sinh(2\pi u)&0&1\end{pmatrix}}_{M(u)}
\begin{pmatrix}\mathbf q_1(-u)\\ \mathbf q_2(-u)\\ \mathbf q_3(-u)\\ \mathbf q_4(-u)\end{pmatrix},
\qquad s=(-1)^{S+1},
\label{eq:gluing}
\end{equation}
where $M(u)$ is the gluing matrix; the constant $\alpha$ is its only parameter. The gluing constant admits the {following} expansion at weak coupling:
\begin{equation}
\label{eq:glualpha}
    \alpha(g)= \frac{\alpha_0}{g^{\nu}}+\frac{\alpha_2}{g^{\nu-2}}+\dots\;,
\end{equation}
where the integer $\nu$ is fixed by the quantum numbers of the state,
\begin{equation}\label{eq:nu}
  \nu=2T+2+2\,\delta_{\ell,0}\,,
\end{equation}
as we explain in section~\ref{sec:typeI}. The degenerating solutions of section~\ref{sec:special} are an exception: they have $\nu=9$, and their expansion contains all powers of $g$.
This constant of the gluing matrix is {solved} for every state perturbatively and numerically. For bosonic states $s=-1$, and \eqref{eq:gluing} is
{that} of~\cite{Grabner:2020nis}; for fermionic states $s=+1$.

\subsubsection{{Types of states.}}\label{sec:types}

There are two classes of QSC solutions on the Wilson line.
{A {\bf Type~I} state is invariant under the LR symmetry and under the parity separately; a {\bf Type~II} state is invariant only under their combination.}
\paragraph{Type I.} The functions $\bP_a$ have a definite parity: only even powers of $1/x$ appear in \eqref{eq:Pexp},
\begin{equation}
\bP_a=A_a\sqrt u\,(g\,x)^{\hat p_a-\frac12}\Big(1+\sum_{n\ge1}\frac{c_{a,2n}}{x^{2n}}\Big),
\label{eq:PtypeI}
\end{equation}
and the functions with upper indices {$\mathbf{P}^a$} follow from those with lower indices through 
\begin{align}\label{eq:PupI}
    \bP^a(u) = \chi^{ab}\bP_b(u)\;,
\end{align}
where the matrix $\chi$ was defined in~\eqref{eq:chi}.

{These are the states that are invariant under both discrete symmetries of the Q-system, \textit{cf.} the Type~I states of local operators~\cite{Gromov:2023hzc}.}
{For reference,} 146 of the 230 states with $\Delta_0\le4$ are of this type, and all of them are bosonic.

\paragraph{Type II.} {All powers of $1/x$ appear in the expansion of the functions $\mathbf{P}_a$, which now reads}
\begin{equation}
\bP_a=A_a\sqrt u\,(g\,x)^{\hat p_a-\frac12}\Big(1+\sum_{n\ge1}\frac{c_{a,n}}{x^{n}}\Big).
\label{eq:PtypeII}
\end{equation}
The functions {$\mathbf{P}^a$} are obtained from those
with lower indices by $\chi$ combined with the reflection,
\begin{equation}
\bP^a=\chi^{ab}\,A_b\sqrt u\,(g\,x)^{\hat p_b-\frac12}\Big(1+\sum_{n\ge1}{(-1)^n}\frac{c_{b,n}}{x^{n}}\Big),
\label{eq:PupII}
\end{equation}
which leaves the leading coefficients \eqref{eq:asym} unchanged.
{We call the function in which every $c_{a,n}$ is replaced by $(-1)^n c_{a,n}$ the mirror image of $\mathbf{P}_a$. In terms of $\mathbf{p}_a=\mathbf{P}_a/\sqrt u$ the mirror image is $(-1)^{\hat p_a-\frac12}\,\mathbf{p}_a(-u)$, that is, up to a sign, the reflection $u\to-u$. When the functions $\mathbf{P}_a$ differ from their mirror images, we call the two sets of functions a mirror pair. With $\mathbf{p}^a=\mathbf{P}^a/\sqrt u$, the relation~\eqref{eq:PupII} reads
\begin{equation}\label{eq:PupIIshort}
  \mathbf{p}^a(u)=(-1)^{\hat p_b-\frac12}\,\chi^{ab}\,\mathbf{p}_b(-u)\,.
\end{equation}
This is the combination of the LR symmetry with the parity. For a Type~I state $\mathbf{p}_b(-u)=(-1)^{\hat p_b-\frac12}\,\mathbf{p}_b(u)$, and~\eqref{eq:PupIIshort} reduces to~\eqref{eq:PupI}.}
For the symmetric Type~I case, the relation $\bP_a\bP^a=0$ holds identically, since
$\chi$ is antisymmetric. However, now for the Type~II  case \eqref{eq:PupII}, the relation $\bP_a\bP^a=0$ becomes non-trivial and produces a set of conditions on the coefficients $c_{a,n}$ with odd
$n$. The Type~II {states} therefore come in pairs{, which we call ``doublets''}: the lower-index functions of a state
are those of one member of a mirror pair, its upper-index functions are $\chi$ times those of the other member, and
exchanging the roles of the two members gives a second state with the same $\Delta(g)$. Of the 230 states, 84 (42
doublets) are of Type~II: all 28 fermionic states, and 56 bosonic ones.

We call a solution of the QSC either a state of Type~I or a doublet of Type~II. For $\Delta_0\leq4$ there are 188 solutions, which describe the 230 states.
Among the solutions with the same $\Delta_0$, $S$, $(R_1,R_2)$ and $T$, the label $\texttt{sol}$ of the State ID~\eqref{eq:stateID} numbers first the states of Type~I and then the doublets of Type~II. The two states of a doublet share one State ID, and a State ID identifies a solution without its type.

\paragraph{Gauge fixing.}\label{sec:gauge}
The coefficients $c_{a,n}$ are not unique: the H-symmetry changes them. Here we fix this freedom; the conditions are used in sections~\ref{sec:pert} and~\ref{sec:num}.
We first describe what holds for every state, and then fix the gauge of the two types of states in turn.

There are some requirements for an $H$-matrix to be an allowed transformation for physical solutions. First, $H$ must not change the asymptotics \eqref{eq:asym}. The exponents \eqref{eq:powers} are ordered, $\hat p_1<\hat p_2<\hat p_3<\hat p_4$, so that $\bP_a$ can receive admixtures only of the $\bP_b$ with $b<a$,
which grow more slowly: $H$ is lower triangular, and the normalisation of the $A_a$ sets its
diagonal entries to one.
Second, $H$ must keep the relation between $\bP^a$ and $\bP_a$, which is \eqref{eq:PupI} for a Type~I state and \eqref{eq:PupII} for a Type~II state.
As in the case of local operators \cite{Gromov:2023hzc}, this leaves four of the ten entries of a lower-triangular matrix free, for which we take $h_{21}$, $h_{31}$, $h_{32}$ and $h_{41}$.

The exponents \eqref{eq:powers} also tell which coefficients of the expansion of $\mathbf{P}_a$ each parameter of $H$ can change. They differ by integers, which are the differences in asymptotic powers:
\begin{equation}
\begin{aligned}
&\hat p_2-\hat p_1=\hat p_4-\hat p_3=1+R_1, &\qquad &\hat p_3-\hat p_2=2+2R_2,\\
&\hat p_3-\hat p_1=\hat p_4-\hat p_2=3+R_1+2R_2, &\qquad &\hat p_4-\hat p_1=4+2R_1+2R_2,
\end{aligned}
\label{eq:pdiff}
\end{equation}
so that the admixture $H_a{}^b\,\bP_b$ contributes to the expansion of $\bP_a$ only from the power
$x^{-(\hat p_a-\hat p_b)}$ on: it leaves the coefficients $c_{a,n}$ with $n<\hat p_a-\hat p_b$ unchanged but adds a term to $c_{a,\hat p_a-\hat p_b}$, which can now vary. Each parameter of $H$ can then be used
to set one coefficient $c_{a,\hat p_a-\hat p_b}$ to zero, and one such condition per parameter fixes $H$
completely \cite{Gromov:2023hzc}.

The functions $\mathbf{Q}_i$ have a further freedom, which the conditions on the $\mathbf{P}_a$ do not fix.
The asymptotics~\eqref{eq:powers} allow the shifts $\mathbf{Q}_1\to\mathbf{Q}_1+\beta\,\mathbf{Q}_2$ and $\mathbf{Q}_3\to\mathbf{Q}_3+\beta'\,\mathbf{Q}_4$ with constants $\beta$ and $\beta'$, since $\hat q_1-\hat q_2=\hat q_3-\hat q_4=1+S$ is a positive integer.

\paragraph{Gauge of Type~I states.}
For a Type~I state the relation \eqref{eq:PupI} requires $H^{\rm T}\chi H=\chi$, and we get
\begin{equation}
H=\begin{pmatrix}1&0&0&0\\ h_{21}&1&0&0\\ h_{31}&h_{32}&1&0\\ h_{41}&h_{21}h_{32}-h_{31}&h_{21}&1\end{pmatrix}.
\label{eq:Hgauge}
\end{equation}
A Type~I state has in addition the parity \eqref{eq:PtypeI}, which an admixture
keeps only if $\hat p_a-\hat p_b$ is even. The Type~I states are bosonic, with $R_1$ even, so that $\hat p_2-\hat p_1$
and $\hat p_3-\hat p_1$ are odd: $h_{21}=h_{31}=0$, and only $h_{32}$ and $h_{41}$ remain. They shift
$c_{3,2+2R_2}$ and $c_{4,4+2R_1+2R_2}$, so we have the freedom to fix the gauge in the following way:
\begin{equation}
c_{3,\,2+2R_2}=c_{4,\,4+2R_1+2R_2}=0 .
\label{eq:gaugeI}
\end{equation}
The parity also excludes both shifts of the functions $\mathbf{Q}_i$, since $S$ is even and $1+S$ is therefore odd.

\paragraph{Gauge of Type~II states.}
For a Type~II state the gauge symmetry is larger, such that we have to impose more gauge conditions. With no parity to preserve, all four parameters of the transformation $H$ \eqref{eq:Hgauge} act on the ansatz,
and $H$ has a contribution to the relation \eqref{eq:PupII}. In the mirror image an admixture $H_a{}^b\,\bP_b$ acquires the factor $(-1)^{\hat p_a-\hat p_b}$. By \eqref{eq:pdiff} this factor is $(-1)^{R_1+1}$ when
exactly one of the two indices is 1 or 4, and 1 otherwise. Furthermore, $(-1)^{R_1+1}=s$ as in the gluing condition \eqref{eq:gluing}, since $R_1$ is odd for the fermionic
and even for the bosonic states.

The condition $H^{\rm T}\chi H=\chi$ is therefore replaced by
\begin{equation}
H^{\rm T}\,\chi D\,H=\chi D,\qquad D=\mathrm{diag}(1,s,s,1),
\label{eq:HcondII}
\end{equation}
and the matrices \eqref{eq:Hgauge} by
\begin{equation}
H=\begin{pmatrix}1&0&0&0\\ h_{21}&1&0&0\\ h_{31}&h_{32}&1&0\\ h_{41}&s\,(h_{21}h_{32}-h_{31})&s\,h_{21}&1\end{pmatrix}.
\label{eq:HgaugeII}
\end{equation}
For the fermionic states this is \eqref{eq:Hgauge} itself; for the bosonic states two entries change sign. The
parameters $h_{21}$ and $h_{31}$, which parity forbids for a Type~I state, shift the coefficients $c_{4,1+R_1}$ and
$c_{4,3+R_1+2R_2}$ of $\bP_4$, together with one coefficient of $\bP_2$ and one of $\bP_3$. We use them to set the two
coefficients of $\bP_4$ to zero, so that a Type~II state has four gauge conditions:
\begin{equation}
c_{3,\,2+2R_2}=c_{4,\,4+2R_1+2R_2}=c_{4,\,1+R_1}=c_{4,\,3+R_1+2R_2}=0.
\label{eq:gaugeII}
\end{equation}

Both shifts of the functions $\mathbf{Q}_i$ are now allowed. They rotate the functions $\mathbf q_i\to R_i{}^j\,\mathbf q_j$, and turn a solution of \eqref{eq:gluing} into a solution of the same
conditions with $M$ replaced by $R\,M\,R^{-1}$, where
\begin{equation}
R=\begin{pmatrix}1&\beta&0&0\\ 0&1&0&0\\ 0&0&1&\beta'\\ 0&0&0&1\end{pmatrix},\qquad
R\,M\,R^{-1}=\begin{pmatrix}1&0&0&0\\ 0&1&0&0\\ \alpha\sinh(2\pi u)&-(\beta-s\beta')\,\alpha\sinh(2\pi u)&1&0\\
0&s\,\alpha\sinh(2\pi u)&0&1\end{pmatrix}.
\label{eq:rotation}
\end{equation}
A shift with $\beta\neq s\beta'$ produces an entry at position $(3,2)$, which the gluing conditions \eqref{eq:gluing} do not have, while a
shift with $\beta=s\beta'$ leaves $M$ unchanged: the latter is a gauge freedom. The combination $\beta-s\beta'$ can be used to remove the entry $(3,2)$. This gives the gluing matrix~\eqref{eq:gluing}, which we use in section~\ref{sec:pert}. Alternatively, the functions $\mathbf{Q}_i$ can be fixed by another condition, and the entry $(3,2)$ then carries a second constant, as in section~\ref{sec:num}.

{This completes the description of the QSC of the Wilson line.
In the next section we will solve it at weak coupling, order by order in $g$.}

\section{Perturbative analytical solution}
\label{sec:pert}
At weak coupling the QSC can be solved analytically, order by order in $g$, which results in finding the scaling dimension of operators perturbatively, together with the functions of the QSC.

The methods of solving the QSC perturbatively have been developed in many contexts, for example, for local operators~\cite{Marboe:2014gma,Gromov:2015vua,Marboe:2017dmb,Marboe:2018ugv} and applied to the Wilson line defect in~\cite{Grabner:2020nis}. The key simplification {at} weak coupling is the fact that {as} $g\to0$ the cut $[-2g,2g]$ collapses to a point{ and} the Q-functions become polynomials and simple special functions. This enables one to write ans\"atze for all functions, and fix the coefficients of those ans\"atze order by order.

In this paper, we use the method developed in \cite{Grabner:2020nis}, which was used to find the first excited state on the supersymmetric Wilson line. The central element of this approach is the Baxter equation: a single fourth-order finite-difference equation whose four solutions are the functions $\bQ_i$, and whose coefficients are built from $\bP_a$ and $\bP^a$ alone. {We solve this equation at the leading order in $g$.} The ansatz for the $\mathbf{P}_a$ can be written in terms of the Zhukovsky variable for a given state, so that these functions are a perfect starting point for the method. The coefficients of the expansion of $\mathbf{P}_a$ are the free parameters of the Baxter equation.
For a given choice of the quantum numbers, the solutions of the Baxter equation {at the leading order} give all possible states with those quantum numbers.

{The parameters of the perturbative iterative procedure are the coefficients $c_{a,n}$ of the expansion~\eqref{eq:Pexp} of the $\mathbf{P}_a$ in the Zhukovsky variable, the scaling dimension $\Delta$ and the gluing constant $\alpha$~\eqref{eq:glualpha}. All three are series in $g$ (for the $c_{a,n}$ see~\eqref{eq:scaling}); for the last two we write}
\begin{equation}
\Delta(g)=\sum_{n\ge0}\Delta_{2n}\,g^{2n},\qquad \alpha(g)=g^{-\nu}\sum_{n\ge0}\alpha_{2n}\,g^{2n},
\label{eq:series}
\end{equation}
where $\Delta_0$ is the bare dimension of the state, and $\alpha_0$ is the gluing constant at the leading tree-level order. The integer $\nu$ was defined in~\eqref{eq:nu}. Only even powers of $g$ appear, and the order $g^{2n}$ corresponds to $n$ loops.

Once the solutions of the Baxter equation are identified at the leading order, they are iterated {to} further orders, to obtain the perturbative solution up to the given number of loops. For the purpose of initialising the numerical algorithm, two- or three-loop orders are usually required.

Section~\ref{sec:typeI} describes the procedure for the more symmetric Type~I states \eqref{eq:PtypeI} step by step. Section~\ref{sec:typeII} goes through
the same steps for Type~II states and explains what changes. Section~\ref{sec:special} treats two cases that need a
modification, two doublets of degenerating solutions and a quadruplet of states with equal dimensions, and
section~\ref{sec:impl} describes the details of the implementation of the method.

\subsection{Method}

\paragraph{{The Baxter equation.}} Eliminating $Q_{a|i}$ from the QQ-relations \eqref{eq:QQ} gives a single finite-difference equation of fourth order for $\bQ_i$, the Baxter equation~\cite{Gromov:2014caa,Alfimov:2014bwa}. Its
independent solutions are the functions $\bQ_i$, and its coefficients depend only on $\bP_a$ and $\bP^a$.

To write the Baxter equation, let $D_{(j)}$, $j=-2,\dots,2$, be the determinant of the $4\times4$ matrix whose columns are the vectors $\bP^a(u+ik)$ for the four values $k\in\{-2,-1,0,1,2\}$ other than $j$, taken in increasing order of $k$. For example,
$D_{(2)}$ is built from $\bP^a(u-2i)$, $\bP^a(u-i)$, $\bP^a(u)$ and $\bP^a(u+i)$.

The Baxter equation then reads
\begin{equation}
\begin{aligned}
&D_{(2)}\,\bQ^{[+4]}_{i}-\Big[D_{(1)}-\bP^{[+2]}_a\bP^{a[+4]}D_{(2)}\Big]\bQ^{[+2]}_{i}
+\Big[D_{(0)}-\bP_a\bP^{a[+2]}D_{(1)}+\bP_a\bP^{a[+4]}D_{(2)}\Big]\bQ_{i}\\
&\qquad-\Big[D_{(-1)}+\bP^{[-2]}_a\bP^{a[-4]}D_{(-2)}\Big]\bQ^{[-2]}_{i}+D_{(-2)}\,\bQ^{[-4]}_{i}=0.
\end{aligned}
\label{eq:baxter}
\end{equation}
The equation follows from contracting a vanishing $5\times5$ determinant built from the five vectors $\bP^a(u+ik)$ and one more copy of a row: expanding it along that row gives a linear relation between the five vectors with the coefficients $D_{(j)}$, and contracting this relation with $Q^-_{a|i}$ and using the QQ-relations to
express $\bP^a(u+ik)Q^-_{a|i}$ through $\bQ_i$ at shifted arguments gives \eqref{eq:baxter} \cite{Grabner:2020nis}.

\paragraph{{The $\eta$-functions.}} {At weak coupling the branch cuts of the functions $\mathbf{Q}_i$ collapse into poles, so that every solution of the Baxter equation has a prescribed pole structure in the lower half-plane: its poles lie at $u=-in$ with $n\ge0$. It was noticed in~\cite{Marboe:2014gma,Gromov:2015dfa} that one can then restrict oneself to a small set of functions: polynomials in $u$, the inverse powers $(u+in)^{-s}$, the $\eta$-functions, and products of these. The $\eta$-functions are defined as~\cite{Marboe:2014gma,Marboe:2017dmb,Marboe:2018ugv}
\begin{equation}\label{eq:eta}
\eta_{s_1,\dots,s_k}(u)=\sum_{0\le n_1<n_2<\dots<n_k}\frac{1}{(u+in_1)^{s_1}\cdots(u+in_k)^{s_k}}\,.
\end{equation}
The simplest of them are $\eta_s(u)=\sum_{n\ge0}(u+in)^{-s}$; the sum for $s=1$ diverges, and it is regularised as in~\cite{Marboe:2014gma,Marboe:2018ugv}, $\eta_1(u)=i\,\psi(-iu)$, with $\psi$ the digamma function.

The $\eta$-functions have an algebraic property that makes them well suited for solving finite-difference equations. A shift of the argument by $i$ gives back the same function and one with fewer indices:
\begin{equation}\label{eq:etashift}
\eta_{s_1,\dots,s_k}(u)-\eta_{s_1,\dots,s_k}(u+i)=\frac{1}{u^{s_1}}\,\eta_{s_2,\dots,s_k}(u+i)\,,
\end{equation}
where for $k=1$ the last factor is one, so that $\eta_s(u)-\eta_s(u+i)=u^{-s}$. This means that we can construct an ansatz out of $\eta$-functions and powers of $u$, insert it into the Baxter equation and eliminate the shifts with~\eqref{eq:etashift}. The remainder must then vanish term by term, which fixes the coefficients of the ansatz.}

The operator $\Sigma$ is the inverse of the
difference operator, $\Sigma[h]^{[+2]}-\Sigma[h]=h$, on the space of functions spanned by powers of $u$ and products of
$\eta$-functions~\cite{Marboe:2017dmb, Marboe:2018ugv}.
{The sign of $\Sigma$ is that of~\cite{Gromov:2015dfa}; the operator $\Psi$ of~\cite{Marboe:2018ugv} is $-\Sigma$. The indices of~\eqref{eq:eta} are ordered as in~\cite{Marboe:2017dmb,Marboe:2018ugv}; \cite{Gromov:2015dfa,Grabner:2020nis} write them in the reverse order.}
The values of the $\eta$-functions at $u=i$ are multiple
zeta values: this is how multiple zeta values enter the results.

\paragraph{The map to local operators of $\mathcal{N}=4$ SYM.} At one loop the QSC for the insertions into the Wilson line coincides with the QSC for the local operators of planar four-dimensional $\mathcal{N}=4$ SYM~\cite{Cavaglia:2021bnz,Cavaglia:2024dkk,Julius:2025dce}. This is because at this order one can use the method of images: it identifies the open spin chain of the insertions, for which the Wilson line provides integrable boundary conditions, with the closed spin chain of the local operators~\cite{Cavaglia:2021bnz,Cavaglia:2024dkk,Julius:2025dce}.

The local operators are identified by a State ID of their own~\cite{Gromov:2023hzc},
\begin{equation}\label{eq:stateID4D}
  {}_{\Delta_0^{(4\text{D})}}[n_{\mathbf{b}_1}\,n_{\mathbf{b}_2}\,n_{\mathbf{f}_1}\,n_{\mathbf{f}_2}\,n_{\mathbf{f}_3}\,n_{\mathbf{f}_4}\,n_{\mathbf{a}_1}\,n_{\mathbf{a}_2}]_{\texttt{sol}^{(4\text{D})}}\,,
\end{equation}
where $n_{\mathbf{b}_i}$, $n_{\mathbf{f}_i}$ and $n_{\mathbf{a}_i}$ are oscillator numbers~\cite{Marboe:2017dmb}, $\Delta_0^{(4\text{D})}$ is the bare dimension in $\mathcal{N}=4$ SYM and $\texttt{sol}^{(4\text{D})}$ is a multiplicity label. The State ID~\eqref{eq:stateID} of a state on the Wilson line fixes all of these labels but the last one~\cite{Cavaglia:2021bnz,Cavaglia:2024dkk,Julius:2025dce}:
\begin{equation}\label{eq:map4D}
\begin{gathered}
  \Delta_0^{(4\text{D})}=2\Delta_0+1\,,\quad
  n_{\mathbf{b}_1}=n_{\mathbf{a}_2}=\Delta_0-T-\tfrac{S}{2}\,,\quad
  n_{\mathbf{b}_2}=n_{\mathbf{a}_1}=\Delta_0-T+\tfrac{S}{2}\,,\\
  n_{\mathbf{f}_1}=T+R_1+R_2+1\,,\quad
  n_{\mathbf{f}_2}=T+R_2+1\,,\\
  n_{\mathbf{f}_3}=T-R_2\,,\quad
  n_{\mathbf{f}_4}=T-R_1-R_2\,.
\end{gathered}
\end{equation}
For example, the lowest state ${}_{1}[0;00;1]_{1}$ is mapped to ${}_{3}[0\,0\,2\,2\,1\,1\,0\,0]$. We give the oscillator numbers of all our solutions in Table~\ref{tab:allStates} of appendix~\ref{app:data}, next to their State ID.

In general several local operators share the oscillator numbers~\eqref{eq:map4D}, and only a subset of them respects the integrable boundary conditions of the Wilson line~\cite{Julius:2025dce}. These are the operators that are invariant under the combination of the LR symmetry and the parity~\cite{Cavaglia:2021bnz,Cavaglia:2024dkk}, which we introduced in section~\ref{sec:qsc}. The map also tells us that at one loop the states with given quantum numbers and given twist $T$ mix only among themselves, as their counterparts in $\mathcal{N}=4$ SYM do~\cite{Julius:2025dce}. This is why the twist is an input of the procedure below.

\subsubsection[{Type I states}]{Type I states\footnote{We thank Nikolay Gromov for collaboration on the development of this method for Type I states, which was used to generate the perturbative spectra used in \cite{Cavaglia:2021bnz, Cavaglia:2024dkk}. }}\label{sec:typeI}

{At the leading order $\mathbf{Q}_1$ and $\mathbf{Q}_2$, which grow at large $u$, are polynomials in $u$ up to the factor $\sqrt u$, and $\mathbf{Q}_3$ and $\mathbf{Q}_4$, which decay, are built from the $\eta$-functions~\eqref{eq:eta}.}
The procedure to obtain the perturbative solution of Type I states consists of seven steps. Steps~1 to~5 are carried out once and give the leading-order solution. Every
higher order then takes one turn of a cycle: iterate (step~6), purify (step~7), and glue again (step~5).
\begin{enumerate}
\item \textbf{Ansatz.} We fix how the coefficients of $\bP_a$ scale with $g$, in the gauge of section~\ref{sec:types}.
\item \textbf{Baxter equation.} From the ansatz for $\bP_a$ we construct the fourth-order finite-difference equation for
$\bQ_i$ and expand it at leading order in $g$.
\item \textbf{Solving the Baxter equation.} Firstly, we find its polynomial solutions $\mathbf{Q}_1$ and $\mathbf{Q}_2$, which gives all candidate states with the given quantum numbers at once. Then we find {the decaying solutions $\mathbf{Q}_3$ and $\mathbf{Q}_4$}, which are combinations of $\eta$-functions and polynomials in $u$.
\item \textbf{Leading-order Q-system.} From the initial $\mathbf{P}_a$ ansatz and the four solutions $\mathbf{Q}_i$ we construct the matrix $Q_{a|i}$, which is used later in the final step of gluing.
\item \textbf{Gluing.} We impose the gluing conditions \eqref{eq:gluing}, which fix what the previous steps leave open: at
leading order the amplitude and the remaining leading coefficients of $\bP_a$.
\item \textbf{Iterate.} We compute the correction to $Q_{a|i}$ at the next order from the QQ-relations.
\item \textbf{Purify.} We remove from this correction the parts that violate the large-$u$ asymptotics of $\bQ_i$. The
gluing of step~5 then completes the order: it fixes the correction to the dimension and all other unknowns of the order.
\end{enumerate}
This cycle continues order by order in $g$, until the desired number of loops (orders of $g^n$) is obtained.

\paragraph{Step 1: Ansatz.} The unknowns of the problem are the scaling dimension $\Delta$, the gluing amplitude $\alpha$ and the coefficients $c_{a,2n}$ of the expansion \eqref{eq:PtypeI} of $\bP_a$,
which in practice is truncated at a large $n$. At weak coupling we take the coefficients to
scale with $g$ as
\begin{equation}
c_{a,n}(g)=g^{\rho_a}\sum_{m\ge m_{a,n}}c_{a,n,m}\,g^{m},\qquad m_{a,n}=n-2(T+\sigma_a),\qquad m-m_{a,n}\in2\mathbb Z,
\label{eq:scaling}
\end{equation}
with
\begin{equation}
\sigma=(-2,-1,1,2),\qquad \rho=\big(2R_1+2R_2-2\delta_{\ell,0},\ 2R_2,\ -2R_2,\ -2R_1-2R_2\big),
\label{eq:rhosigma}
\end{equation}
and $\ell=\Delta_0-1-R_1-R_2-\frac{S}{2}$. The numbers $c_{a,n,m}$ are the unknowns of the perturbative problem. For a Type~I state only even $n$ occur, so that the unknowns are the numbers $c_{a,2n,m}$ with even $m$. This scaling generalises the one found for $\Delta_0=1$ from the numerical solution~\cite{Grabner:2020nis}. The R-charges $R_1$ and $R_2$ and the twist $T$ are an input of the ansatz: the solutions found with \eqref{eq:scaling} for a given $T$, $R_1$, $R_2$ are the states of these quantum numbers. The value $\ell=0$ belongs to the multiplets that sit at the unitarity bound at $g=0$ and recombine for $g\neq0$. The few points at which these semi-short states differ from the others are {collected at the end of this subsection}.

Two consequences of \eqref{eq:scaling} are used below. On the first sheet, where $x\simeq u/g$, the coefficient
$c_{a,n,m}$ contributes to $\bP_a$ at order $g^{\rho_a+n+m}$. This order grows with $n$, so that at each order in $g$
only finitely many coefficients appear in $\bP_a$. For the first few $n$ it would be negative; since $\bP_a$ is finite
as $g\to0$, the corresponding coefficients are fixed, most of them to zero. On the second sheet, where $x$ is replaced
by $1/x$, every power of $1/x$ contributes from the same order on, and all second-sheet functions start at a common
negative power of $g$,
\begin{equation}
\tilde\bP_a,\ \tilde\bP^a=O\big(g^{-2T-2-2\delta_{\ell,0}}\big).
\label{eq:glueord}
\end{equation}
The amplitude $\alpha$ starts at the same power, which explains the value~\eqref{eq:nu} of $\nu$. For the state with $\Delta_0=1$ ($T=1$,
$\ell=0$) we have $\nu=6$, the leading power of $\alpha$ in~\cite{Grabner:2020nis}.

{We work in the gauge~\eqref{eq:gaugeI} of section~\ref{sec:types}.}

\paragraph{Step 2: The Baxter equation.} Since step~1
gives $\bP_a$ and $\bP^a$ in terms of the coefficients $c_{a,2n,m}$, we can write the {Baxter} equation \eqref{eq:baxter} down with those coefficients staying unknown, before anything else is known about the states. In this way we will find the states and fix the coefficients at the same time. This is the key step of the method.

We insert the ansatz of Step~1 for $\bP_a$ and $\bP^a=\chi^{ab}\bP_b$, write the equation for $\mathbf q=\bQ/\sqrt u$, and expand it at leading order in $g$ at fixed $u$.
After multiplication by a common factor, the coefficients in \eqref{eq:baxter} are rational functions of $u$. They depend on the charges and on $\Delta_0$, and polynomially on the leading coefficients $c_{a,2n,m}$ left free by Step~1. At this point nothing is known about the solutions: the same equation describes all states with the same quantum numbers, and the next step selects them.

\paragraph{Step 3: Solving the Baxter equation.} The two solutions that grow at large $u$, $\bQ_1$ and $\bQ_2$, have no poles at leading
order: up to the factor $\sqrt u$ they are polynomials. 

Let us define $\bQ_i=B_i\sqrt u\,q_i(u)$ for $i=1,2$, where $q_i$ has unit leading coefficient and a leading power fixed by the asymptotics \eqref{eq:powers} at $\Delta=\Delta_0$,
\begin{equation}
\label{eq:Qpolynom}
q_1=u^{n_1}+\sum_{m=T}^{n_1-1}b_{1,m}\,u^m,\qquad
q_2=u^{n_2}+\sum_{m=T}^{n_2-1}b_{2,m}\,u^m,\qquad n_1=\Delta_0+\tfrac{S}2+1,\quad n_2=\Delta_0-\tfrac{S}2.
\end{equation}
For a Type~I state {each of these polynomials contains only even or only odd powers of $u$}. Let us also notice that the lowest power of the polynomials \eqref{eq:Qpolynom} is defined by the twist.

We insert $q_1$ and $q_2$ into the Baxter equation of Step~2 and require that it holds identically in $u$. This gives a system of polynomial equations for the coefficients
$b_{1,m}$, $b_{2,m}$ and for the leading $c_{a,2n,m}$, with finitely many solutions. {We call the list of these solutions the census of the quantum numbers $(\Delta_0,S,R_1,R_2,T)$.}

The two solutions that decay at large $u$, $\bQ_3$ and $\bQ_4$, do have poles at $u=-in$ at leading order. We write them
as $\bQ_{3,4}=\sqrt u\,q_{3,4}$ with the $\eta$-functions~\eqref{eq:eta}, which have exactly these poles,
\begin{equation}
q_{3,4}=q_1(u)\sum_{s=1}^{K}\kappa_s\,\eta_s(u)+q_2(u)\sum_{s=1}^{K}\mu_s\,\eta_s(u)+\sum_{p=-K}^{n_1-1}d_p\,u^p.
\label{eq:q34}
\end{equation}
By~\eqref{eq:etashift} the shifts in the Baxter equation turn the ansatz \eqref{eq:q34} into functions of the same kind. In the end, the Baxter equation is reduced to a linear
system for $\kappa_s$, $\mu_s$ and $d_p$. 

For a state its solutions form a two-dimensional space, spanned by $\bQ_3$ and
$\bQ_4$. We normalise them by their asymptotics \eqref{eq:powers}, and fix the remaining freedom of mixing between $\bQ_4$ and
$\bQ_3$ by requiring that $\bQ_3\,u^{-\hat q_3}$ expands in even powers of $1/u$. The existence of the two decaying solutions is a genuine condition: there could be solutions for the first two functions $\mathbf{Q}_1$ and $\mathbf{Q}_2$ {at} the previous step, but only the existence of two more functions will complete the state. With this step the four functions $\bQ_i$ of each state are known at leading order.
\paragraph{Step 4: The Q-system at leading order.} With the four $\bQ_i$ and the leading $\bP_a$ known, $Q_{a|i}$ follows
from the first QQ-relation \eqref{eq:QQ}:
\begin{equation}
  Q^{-[+2]}_{a|i}-Q^-_{a|i}=\bP_a\bQ_i.  
\end{equation}
This is a first-order finite-difference equation for each of the components $a=\{1,\dots,4\}$, $i=\{1,\dots,4\}$. 
{Denoting the leading order by $Q_{a|i}^{(0)}$}, the solution reads
\begin{equation}
Q^{(0)-}_{a|i}=C_{a|i}+\Sigma\big[\bP_a\bQ_i\big],
\label{eq:Qai0}
\end{equation}
with integration constants $C_{a|i}$. The constants are fixed by the second relation $\bQ_i=-\bP^aQ^-_{a|i}$,
expanded around $u=0$ power by power in $u$, and by the normalisation $Q_{a|i}Q^{a|j}=-\delta_i^j$, where for a Type~I
state $Q^{a|i}$ is obtained from $Q_{a|i}$ with $\chi$.
A few constants may remain free at this stage and are fixed at the next order.

\paragraph{Step 5: Glue.} Everything so far follows from the QQ-relations and the large-$u$ asymptotics, which involve
the functions on the first sheet only. What they leave open is fixed by the gluing conditions \eqref{eq:gluing}, the equation which connects the two sides of the cut. We build the continuation $\tilde{\mathbf q}_i$ of
\eqref{eq:qqtilde} from $Q_{a|i}$ and $\tilde\bP^a$, impose the gluing conditions \eqref{eq:gluing}, and solve them for the unknowns that are left. These equations are linear, and there are more of them than unknowns, so that the existence
of a solution is a strong check of the previous steps. 

At leading order the gluing conditions fix the first coefficient of the gluing amplitude $\alpha_0$ \eqref{eq:series} and the
leading coefficients of the higher powers of $1/x$ in $\bP_a$, which do not enter the Baxter equation. This gluing step completes
the leading order. 

For more loop orders, the procedure then repeats in cycles with two more steps, and then returns to gluing, which is the closing step at every order.

\paragraph{Step 6: Iterate.} Let $Q^{(n-2)}_{a|i}$ be the solution with all orders below $g^n$ installed. This step
computes its correction $Q^{(n)}_{a|i}$ at order $g^n$.

{We use the closed equation~\eqref{eq:QQclosed} with $Q^-_{b|i}$.}
Inserting $Q^{(n-2)}_{a|i}$, with $\bP_a$ and $\bP^a$ expanded through order
$g^n$, leaves at order $g^n$ the mismatch
\begin{equation}
dS_{a|i}=\Big[Q^{(n-2)+}_{a|i}-Q^{(n-2)-}_{a|i}+\bP_a\bP^bQ^{(n-2)-}_{b|i}\Big]_{g^n},
\label{eq:mismatch}
\end{equation}
which the correction has to cancel. The tree-level columns $Q^{(0)}_{a|j}$ solve the equation at leading order, so, as
in~\cite{Gromov:2015vua,Grabner:2020nis}, we look for the correction as their combination with coefficients that depend on $u$:
\begin{equation}
Q^{(n)}_{a|i}=b_i{}^{j+}\,Q^{(0)}_{a|j},\qquad b_i{}^{j[+2]}-b_i{}^{j}=dS_{a|i}\,Q^{(0)a|j+}.
\label{eq:iteration}
\end{equation}
The equation for $b_i{}^j$ follows with the normalisation $Q_{a|i}Q^{a|j}=-\delta_i^j$. We solve it with the operator
$\Sigma$ of Step~4,
\begin{equation}
b_i{}^j=\Sigma\big[dS_{a|i}\,Q^{(0)a|j+}\big]+\beta_i{}^j .
\label{eq:bsol}
\end{equation}
The sixteen integration constants $\beta_i{}^j$ are not determined at this step. The constant $\beta_i{}^j$ adds a
multiple of the tree-level column $Q^{(0)}_{a|j}$ to $Q_{a|i}$, and hence of $\bQ_j$ to $\bQ_i$. Most of them are fixed
by the asymptotics in Step~7, the remaining ones by the gluing in Step~5.

\paragraph{Step 7: Purify.} The correction of Step~6 solves the QQ-relations, but those updated $Q_{a|i}$ do not yet give the right
behaviour at large $u$ for $\mathbf{Q}_i$. This step removes from it the parts that violate the asymptotics, which is called purification.

The function $\bQ_i=-\bP^aQ^-_{a|i}$ built from the corrected $Q_{a|i}$ must behave at large $u$ as
$\bQ_i\simeq B_i\,u^{\hat q_i}\big(1+O(u^{-2})\big)$, where $B_i$ and $\hat q_i$ depend on $\Delta$ through \eqref{eq:powers} and
\eqref{eq:AABB}. The $\eta$-functions, on the other hand, have large-$u$ expansions with logarithms: $\eta_1(u)$ grows like
$i\log u$, and products of $\eta$-functions produce higher powers of $\log u$. Therefore, one has to match the asymptotic behaviour with the expected one. 

There are some logarithms expected, which come from the expansions of the dimensions. Since $\hat q_i$ depends on $\Delta$, the expansion of $u^{\hat q_i}=u^{\hat q_i(\Delta_0)}e^{\pm(\Delta-\Delta_0)\log u}$ in
$g$ contains logarithms too, for example $\pm\Delta_2\,g^2\log u$. We expand $\bQ_i$ at large $u$, order by order in $g$, and require at order $g^n$:
\begin{itemize}
\item no power of $u$ above $u^{\hat q_i}$, and the coefficient $B_i$ of $u^{\hat q_i}$;
\item the same coefficients of $\log^ku$ as in the expansion of $B_i\,u^{\hat q_i}$;
\item only even powers of $1/u$ in $\bQ_i\,u^{-\hat q_i}$ (Type~I).
\end{itemize}
These conditions are linear in the constants $\beta_i{}^j$ of Step~6. They fix most of them, together with constants
$C_{a|i}$ left free at tree level, in terms of $\Delta_n$ and of the new coefficients of $\bP_a$ that enter the first
sheet at this order.

Two things are not fixed by this step. The first is the admixture {of a $\mathbf{Q}_i$ with weaker growth in one with stronger growth} when the ratio of the two is an even power of $1/u$: it changes neither the leading behaviour nor the parity. For
a Type~I state, where $\Delta_0$ is an integer and $S$ is even, the exponents \eqref{eq:powers} show that this is the case for
$\bQ_4/\bQ_1$ and $\bQ_3/\bQ_2$ only. The two constants $\beta_1{}^4$ and $\beta_2{}^3$, which add $Q_{a|4}$ to
$Q_{a|1}$ and $Q_{a|3}$ to $Q_{a|2}$, are therefore left to gluing. The second is the correction $\Delta_n$ \eqref{eq:series} itself: for long states the asymptotic conditions can be satisfied for any value of it.

\paragraph{Closing the cycle.} The order is completed by the gluing: with the corrected functions we return to Step~5
and impose \eqref{eq:gluing} again. This fixes the correction $\Delta_n$ to the dimension, the amplitude coefficient
$\alpha_n$ \eqref{eq:series}, the coefficients of $\bP_a$ \eqref{eq:PtypeI} that are new at this order, and the constants that Steps~4 and~7 have left
free. Steps~6, 7 and~5 are then repeated at the next order.

\paragraph{{Semi-short states.}} {The semi-short states, with $\ell=0$, differ from the others at four points of the procedure. In Step~1,} for $\ell=0$ the coefficients $A_4$ and $B_2$ of \eqref{eq:AABB} vanish at $\Delta=\Delta_0$ and are of order
$g^2$, proportional to $\Delta_2$, so that $\bP_4$ and $\bQ_2$ start at order $g^2$. Accordingly the ansatz contains the
term $-2\delta_{\ell,0}$ in $\rho_1$, which makes $\tilde\bP_1$ the most singular function on the second sheet and
raises the power of $1/g$ in \eqref{eq:glueord}, and with it $\nu$ in \eqref{eq:nu}, by two. In Step~2, for $\ell=0$ the equation starts at order $g^2$, with $\Delta_2$ as an overall factor: the census of step~3 uses this term and does
not determine $\Delta_2$. In Step~4, for semi-short states one admixture remains free. Since
$\bQ_2$ vanishes at leading order, the column $Q^{(0)}_{a|2}$ is constant, and adding a multiple of it to
$Q^{(0)}_{a|3}$, which has the same parity, changes none of the $\bQ_i$. It is fixed at one loop, by the asymptotics
of Step~7. In Step~6, for
$\ell=0$ the four constants $\beta_i{}^2$ are an exception. They multiply the column $Q^{(0)}_{a|2}$, which drops out
of the $\bQ_i$ and of the gluing at this order, since $\bQ_2$ vanishes at leading order; they are fixed one order
later.

\subsubsection{Type II states}\label{sec:typeII}
For a Type~I state the parity leads to the steps described in the previous subsection. It removes half of the coefficients of $\bP_a$, it gives the upper-index functions at no cost through \eqref{eq:PupI}, and it makes $\bP_a\bP^a=0$ trivial. Furthermore, it forbids most admixtures of one function in another, in the gauge transformations of $\bP_a$ as well as among the $\bQ_i$, at leading order and in every correction. A Type~II state does not have these simplifications, which leads to some subtleties in the algorithms described below. Its functions $\bP_a$ contain all powers of $1/x$, and its upper-index functions are $\chi$ times the functions of a different solution \eqref{eq:PupII}, the mirror image of \eqref{eq:PtypeII}. This single change is felt in the algorithmic steps.

The seven steps remain. We go through them again and describe only what is different. The fermionic and
the bosonic Type~II states are treated together. They differ by a single sign, $s=(-1)^{S+1}$, which is $+1$ for the
fermionic and $-1$ for the bosonic states and appears in the gauge transformations~\eqref{eq:HgaugeII} and in the gluing matrix
\eqref{eq:gluing}.

\paragraph{Step 1: Ansatz.} The expansion of the $\mathbf{P}_a$ functions \eqref{eq:PtypeII} contains all powers
of $1/x$, and the scaling \eqref{eq:scaling} for the coefficients $c_{a,n}$ is used for both even and odd $n$, so that there are about twice as many unknowns as for a Type~I state.

The relation $\bP_a\bP^a=0$ is no longer trivially satisfied. Let $\bP^{\rm e}_a$ and $\bP^{\rm o}_a$ be the parts of the
expansion~\eqref{eq:PtypeII} of $\bP_a$ with even and with odd $n$. The mirror image of $\bP_a$ is $\bP^{\rm e}_a-\bP^{\rm o}_a$, and \eqref{eq:PupII} with the antisymmetry of $\chi$ gives
\begin{equation}
\bP_a\bP^a=\chi^{ab}\big(\bP^{\rm e}_a+\bP^{\rm o}_a\big)\big(\bP^{\rm e}_b-\bP^{\rm o}_b\big)
=2\,\chi^{ab}\,\bP^{\rm o}_a\,\bP^{\rm e}_b .
\label{eq:PPodd}
\end{equation}
For a Type~I state there is no odd part, and the right-hand side vanishes. For a Type~II state its vanishing is a set of
equations that tie the odd coefficients to the even ones. We impose them order by order: at leading order they are part
of the census of solutions of the Baxter equation at Step~3, and at higher orders they are linear equations for the new coefficients and $\Delta_n$.

The gauge is fixed by the four conditions~\eqref{eq:gaugeII}.

\paragraph{Step 2: The Baxter equation.} Its form
\eqref{eq:baxter} does not change, but $\bP_a$ and $\bP^a$ in it are no longer the same functions up to $\chi$: the
determinants $D_{(j)}$ are built from the $\bP^a$ of \eqref{eq:PupII}, that is from $\chi$ times the mirror image, and the products
of $\bP_a$ and $\bP^a$ at shifted arguments pair the two solutions. Since \eqref{eq:PupII} is written with the same
coefficients $c_{a,n}$, this is still a single equation for the functions $\bQ_i$.

\paragraph{Step 3: Solving the Baxter equation.} The polynomials of $\mathbf{Q}_1$ and $\mathbf{Q}_2$ \eqref{eq:Qpolynom} now contain all powers of mixed parity from $u^T$ to $u^{n_i}$. Since
parity no longer separates $\bQ_1$ from $\bQ_2$, they can now mix. We remove this freedom
by omitting the power $u^{n_2}$ from $q_1$.

The set of solutions of the Baxter equation that also satisfy the condition $\bP_a\bP^a=0$ is invariant under the mirror map
\begin{equation}
c_{a,n,m}\to(-1)^n\,c_{a,n,m},\qquad b_{i,p}\to(-1)^{n_i-p}\,b_{i,p},
\label{eq:mirror}
\end{equation}
which exchanges the $\bP_a$ with their mirror images and implements, up to a sign, the reflection $u\to-u$ on the $\bP_a$ and on the polynomials~\eqref{eq:Qpolynom}. A solution that is mapped to itself has $\bP_a$ of definite parity: it is
a solution of Type~I, found again by the general ansatz. All other solutions come in mirror pairs, which are exchanged
by \eqref{eq:mirror}, and a mirror pair whose two members both have the two decaying solutions \eqref{eq:q34} gives a doublet of Type~II.
These mirror pairs are invisible to an ansatz of definite parity. A mirror pair also provides the two solutions that
\eqref{eq:PupII} requires: the lower-index functions are those of one member, which we call the down member, and the
upper-index functions are $\chi$ times those of the other, the up member. Exchanging the roles of the two members gives
a second state. The two states are related by the reflection $u\to-u$ and have the same $\Delta(g)$, so that they
form a doublet.

\paragraph{Step 4: The Q-system at leading order.} The
iteration needs, besides $Q_{a|i}$, the matrix with upper indices $Q^{a|i}$, which is its inverse up to a sign and a
transposition. For a Type~I state it is obtained from $Q_{a|i}$ with $\chi$ \eqref{eq:chi}. For a Type~II state the second matrix, with upper indices, has to be constructed separately. Besides
$Q^{(0)}_{a|i}$ of \eqref{eq:Qai0}, built from the functions $\mathbf{P}_a$ and $\mathbf{Q}_i$ with the lower indices, we solve the first relation of~\eqref{eq:QQup}:
\begin{equation}
Q^{(0)\,a|i\,-}=C^{a|i}+\Sigma\big[\bP^a\bQ^i\big],\qquad \bQ^i=\chi^{ij}\,\bQ'_j ,
\label{eq:QaiUp}
\end{equation}
where $\bQ'_j$ are the functions $\bQ_j$ of the up member. For the system at the leading order to be complete, two sets of constants $C_{a|i}$ and $C^{a|i}$ have to be found. They are fixed by the relations~\eqref{eq:QQ} and~\eqref{eq:QQup},
\begin{equation}
\bQ_i=-\bP^a\,Q^-_{a|i},\qquad \bQ^i=\bP_a\,Q^{a|i\,-},\qquad \det Q_{a|i}=\det Q^{a|i}=1,\qquad
Q_{a|i}\,Q^{a|j}=-\delta_i^j ,
\label{eq:Qconds}
\end{equation}
the first two expanded around $u=0$, and by the large-$u$ behaviour of $Q_{a|i}$ and $Q^{a|i}$. The last relation, which for a
Type~I state normalises a single matrix, here ties the two matrices to each other. 

One more freedom has to be fixed. The admixture of $\bQ_4$ in $\bQ_3$, which for a Type~I state is removed by parity in Step~3, is open for both members
of the pair. The relation $\bQ_i\bQ^i=0$ at leading order fixes both.

\paragraph{Step 5: Glue.} The gluing conditions are the same, up to the sign $s$. They are \eqref{eq:gluing},
imposed as for a Type~I state, with $\tilde\bP^a$ the continuation of \eqref{eq:PupII}, so that both members of the pair
enter. For the bosonic states $s=-1$, as for every Type~I state; for the fermionic states $s=+1$.

\paragraph{Step 6: Iterate.} Only the inverse matrix changes. The iteration
\eqref{eq:mismatch}--\eqref{eq:bsol} is the same, with $\bP^a$ of \eqref{eq:PupII} in \eqref{eq:mismatch}, and with
$Q^{(0)a|j+}$ in \eqref{eq:iteration} and \eqref{eq:bsol} taken from the second matrix \eqref{eq:QaiUp} rather than
from $\chi$ times $Q^{(0)}_{a|i}$.

\paragraph{Step 7: Purify.} The asymptotic
conditions are those of Type~I without the last one, which requires only even powers of $u$. For a Type~I state these conditions leave two of the constants $\beta_i{}^j$ to
the gluing. However, for a Type~II state, without parity, they leave six: one for every admixture of a solution in another one that grows faster, that is, all $\beta_i{}^j$ with $i<j$.

The gluing matrix does not change: it is \eqref{eq:gluing}, with no further entries. But one combination of the six
constants is not determined by any equation. Consider $\beta_1{}^2$ and $\beta_3{}^4$, which add $Q_{a|2}$ to $Q_{a|1}$
and $Q_{a|4}$ to $Q_{a|3}$. Parity excludes both for a Type~I state. They are the shifts $\beta$ and $\beta'$ of~\eqref{eq:rotation}. The gluing conditions therefore fix the combination
$\beta_1{}^2-s\,\beta_3{}^4$ and leave the other one free: it is a gauge freedom, which we fix by setting
$\beta_3{}^4=0$ at every order. The constant $\beta_1{}^2$ is then determined by the gluing like the other constants.

\paragraph{Closing the cycle.} The order is again completed by the gluing of Step~5. It fixes the same quantities as
for a Type~I state, now with coefficients $c_{a,n,m}$ of both parities, and the five constants $\beta_i{}^j$ that remain
after the gauge fixing, in place of two.

\paragraph{Semi-short states.} The semi-short states of Type~II differ from the others at two further points. In Step~4, where the relation $\bQ_i\bQ^i=0$ fixes the admixture of $\bQ_4$ in $\bQ_3$, for $\ell=0$ this relation
holds for any admixture, since $\bQ_2=0$ at leading order; the lower-index admixture is then a gauge and is set to
zero, and the upper-index one is fixed by the second relation of \eqref{eq:Qconds}. As for a Type~I state, one
admixture of the constant column $Q^{(0)}_{a|2}$ remains free, now the one in $Q^{(0)}_{a|1}$, which no parity
excludes; it is fixed by the gluing at one loop. In the closing of the cycle, for $\ell=0$ the constant $\beta_1{}^2$ is fixed one order late, like
the other $\beta_i{}^2$ (section~\ref{sec:typeI}): the gluing at order $n$ fixes the one of order $n-2$, and at one loop
the admixture left free in step~4.

\subsubsection{Two special cases}\label{sec:special}

\paragraph{Degenerating solutions.} There are 28 long multiplets $[0]^{(0,1)}$ with $\Delta_0=4$:
9 Type~I states of twist~3,
15 of twist~4 and two Type~II doublets. At $T=3$ and at $T=4$ the census contains the same single mirror pair, and on it the
procedure fails already at leading order: two of the gluing equations contain no unknown and do not vanish. The pair describes degenerating solutions in the sense of~\cite{Marboe:2018ugv}. In these solutions a zero
of $\bP_1$ sits at $u\simeq g\Lambda$, at a distance of order $g$ from the origin, and moves into the origin together
with the cut as $g\to0$. The solution is then a series in all powers of $g$ rather than in $g^2$, and the ansatz
\eqref{eq:scaling}, graded by a single twist and expanded in $g^2$, has no solution on this pair.

We therefore modify step~1. The expansion is graded half-way between the two twists: we use \eqref{eq:scaling} with $T$
replaced by $T+\frac12=\frac72$ and with $m$ running over all integers $m\ge n-2(T+\frac12+\sigma_a)$. With the same replacement of $T$, \eqref{eq:nu} gives $\nu=9$, and
$\Delta$ and $\alpha$ are series in $g$ and not in $g^2$, so that \eqref{eq:series} is replaced by
\begin{equation}
\Delta_{\text{Degenerate}}(g)=\sum_{n\ge0}\Delta_n\,g^n,\qquad \alpha_{\text{Degenerate}}(g)=g^{-\nu}\sum_{n\ge0}\alpha_n\,g^n.
\label{eq:seriesdeg}
\end{equation}
Steps~2 to~4 are carried out as before, and
the gluing, the iteration and the purification at every order $n=0,1,2,\dots$ in $g$; but the orders play new roles. At $n=0$
the gluing equations are homogeneous: they fix the leading coefficients up to a common scale and leave $\alpha_0$ free.
At $n=1$ every term of the gluing is the product of $\alpha_0$ with an unknown of order $g$, so that the equations are
bilinear. We treat each such product as a new unknown, solve the resulting linear system together with $\bP_a\bP^a=0$ at
order $g^2$, and impose the definitions of the products afterwards. This gives $\Delta_1=0$ for the coefficient of $g$ in~\eqref{eq:seriesdeg} and one quadratic condition,
\begin{equation}
\alpha_0^2=-\frac{605^2}{2\cdot1008^2\,\pi^2}.
\label{eq:degalpha}
\end{equation}
From then on the gluing at order $n$ fixes $\Delta_n$ and $\alpha_{n-1}$: the amplitude is always determined one order
later than for the other states.

The two roots $\alpha_0=\pm\frac{605\,i}{1008\sqrt2\,\pi}$ are the two doublets with these quantum numbers (branches~1 and~2). They
are exchanged by $g\to-g$, which multiplies every coefficient by $(-1)^p$, with $p$ the power of $g$ it
multiplies; in particular the zero of $\bP_1$ is at $x=\pm\sqrt2$, that is at $u\simeq\pm\frac{3}{\sqrt2}\,g$. Both branches then have the same dimension:
\begin{gather}
\Delta=4+12\,g^2-48\,g^4+O(g^6),\qquad \Delta_1=\Delta_3=\Delta_5=0,
\label{eq:degDelta}
\end{gather}
so that their dimensions agree at least through $g^6$. They are not attached to $T=3$ or to $T=4$: both live on the same
mirror pair in the grading $\frac72$, and the count of the states at zero coupling (section~\ref{sec:count}) requires two doublets with these quantum numbers, but not their twists. As a
control, an ordinary state run through the same chain in all powers of $g$ gives odd orders that vanish exactly, and its
known $\Delta_2$ and amplitudes.

\paragraph{A quadruplet.} For the multiplets $[2]^{(2,0)}$ with $\Delta_0=4$, the census at $T=3$ has, besides five Type~I states, four
mirror pairs, two of which lack the decaying solutions \eqref{eq:q34} and are not states. The remaining two,
${}_{4}[2;20;3]_{6}$ and ${}_{4}[2;20;3]_{7}$, are conjugate under $\sqrt2\to-\sqrt2$. 

Each of them is an ordinary solution of the procedure, and they have the same dimension through three loops,
\begin{equation}
\Delta=4+12\,g^2-48\,g^4+\Big(340-\frac{16}{3}\pi^2\Big)g^6+O(g^8),
\label{eq:quad}
\end{equation}
but opposite amplitudes, $\alpha_0=\mp\frac{77\sqrt2}{240 \pi}\,i$. The four multiplets of the two doublets thus form a
quadruplet with equal dimensions through three loops. Unlike the degenerating solutions, the degeneracy is between two
different tree-level solutions. For these quantum numbers $\Delta_2$ therefore does not identify a state, while the sign of
$\alpha_0$ does. The two doublets do not remain degenerate at finite coupling: the numerical solution of section~\ref{sec:num} gives $\Delta=6.94948$ for ${}_{4}[2;20;3]_{6}$ and $\Delta=6.95793$ for ${}_{4}[2;20;3]_{7}$ at $g=1$.

\subsection{Implementation}
\label{sec:impl}

The procedure is implemented in \texttt{Mathematica}.
The input is the set of labels
$(\Delta_0,\allowbreak S,\allowbreak R_1,\allowbreak R_2,\allowbreak T)$ together with the number of the solution in the census of step~3, which for Type~II counts the mirror pairs.
The output is the solution with every order installed, together with $\Delta(g)$, $\alpha(g)$ and the gauge
choice \eqref{eq:gaugeI}, \eqref{eq:gaugeII}; it provides the initial data for the numerical solution of section~\ref{sec:num}. The
$\eta$-functions, the operator $\Sigma$ and their expansions are taken from a package for perturbative QSC
computations~\cite{Marboe:2017dmb,Gromov:2015dfa}. A run through one loop takes a few minutes on a laptop, a run through two loops well
under an hour.

The census of step~3 is solved exactly. All later steps are numerical, with 500 digits. Rounding errors are amplified
when the linear systems are solved, mostly at the leading order, so that the results are correct to fewer digits. To
how many, we find at the end, by comparing them with exact numbers.

These exact numbers are the closed forms, which are recovered from the numerical results one at a time.
For $\Delta_2$
we look for a polynomial with integer coefficients, of degree at most eight ($\Delta_2$ is an eigenvalue of the one-loop mixing matrix of the states with the same quantum numbers, and for $\Delta_0\le4$ the irreducible factors of its characteristic polynomial have degree at most eight), that has it as a root. For every other number we prepare a list of constants that may appear in it at the given order,
namely the powers of $\Delta_2$ times products of $\pi^2$, $\zeta_3$ and $\zeta_5$, and for $\alpha$ also $\gamma_E$ and
$1/\pi$, and look for a combination of them with rational coefficients that equals the number. Both searches
(\texttt{Mathematica}'s \texttt{RootApproximant} and \texttt{FindIntegerNullVector}) use only the first $D$ digits of the number,
with $D=20,40,80,\dots$, and a result is accepted only if it reproduces at least 30 further digits. In fact a closed
form then agrees with the number far beyond the digits used to find it, to between 300 and 440 digits depending on the
state, and differs from it from there on. Digits that were not used in the search cannot agree by accident: the
agreement confirms the closed form, and the digit at which it ends is the one at which the rounding errors of the
number set in. We checked the relation~\eqref{eq:phaserule} below, which involves no fit, for four doublets of Type~II: exactly for ${}_{5/2}[1;10;2]_{1}$, and for three bosonic ones to at least 150 digits at the first order at which it is non-trivial. 

Two properties of the solution are not imposed and serve as checks. First, there are more gluing equations than
unknowns (step~5), and all of them are satisfied. Second, complex conjugation is never used: \eqref{eq:gluing}
relates the functions at $u$ and at $-u$, and all equations are solved over the complex numbers. Nevertheless
$\Delta_n$ and all coefficients of $\bP_a$ come out real, and the amplitude comes out as
\begin{equation}\label{eq:phaserule}
\alpha=e^{-i\pi(\Delta-\Delta_0)}\,b{\,,\quad b\in i\,\mathbb{R}}
\end{equation}
at every order that we checked. For Type~II
states, in addition, the Q-functions with upper indices come out proportional to the complex conjugates of the
reflected ones with lower indices, $\bQ^i(u)\propto\chi^{ij}\,\overline{\bQ_j(-\bar u)}$.

\section{Non-perturbative numerical solution}
\label{sec:num}
This section presents the numerical algorithm that we use to solve the QSC equations of the Wilson line defect CFT. Apart from a few subtleties that are specific to the QSC problem of the defect CFT, the algorithm essentially coincides with the one developed in the original work~\cite{Gromov:2015wca} and subsequently improved in \cite{Gromov:2023hzc}.

As a first step, following \cite{Gromov:2015wca} and \cite{Gromov:2023hzc}, we review in the next subsections the main steps of the numerical algorithm, and afterwards we discuss the subtleties that appear when the problem is specialized to the Wilson line defect CFT.

\subsection{General Framework}
\label{sec:numBasic}

In the original paper \cite{Gromov:2015wca}, the numerical solution of the QSC equations was reformulated as an optimization problem for the gluing equations (\ref{eq:gluing}), which were imposed on a suitably chosen discrete set of points lying on the real line between the two branch points. Later, in \cite{Gromov:2023hzc}, the original method of \cite{Gromov:2015wca} was modified, and the resulting so-called Newton--Fourier method improved the convergence of the numerical procedure. In this method the gluing equations are not imposed as they stand; instead, with the help of (\ref{eq:QQ}), they are pulled back to the level of the coefficients $c_{a,n}$ of the series representation (\ref{eq:Pexp}) of the functions $\mathbf{P}_a(u)$, and imposed there. In the present paper we use this improved algorithm to solve the QSC equations of the defect CFT.

\paragraph{Step 1: Unknowns of the numerical problem.}

Our starting point is the series representation~\eqref{eq:Pexp}, whose infinite sum we truncate at a fixed value of $n$, denoted by $\mathtt{cutP}$:
\begin{align}\label{Prepcut}
    {\bf P}_a(u) = \sqrt{u}\,x(u)^{\hat{p}_a-\tfrac{1}{2}}\,
    \sum_{n = 0}^\mathtt{cutP}
    \frac{\mathsf{c}_{a,n}}{x(u)^{n}}
    \;,
\end{align}
\begin{align}\label{Prepcut1}
    {\bf P}^a (u)= \sqrt{u} \,x(u)^{-\hat{p}_a + \tfrac{1}{2}} \,
    \sum_{n = 0}^\mathtt{cutP}
    \frac{\mathsf{c}^{a,n}}{x(u)^{n}}
\;.
\end{align}
Here $\hat{p}_a$ is defined in (\ref{eq:powers}). In order to simplify the ansatz used for the numerical solution, the coefficients of the series (\ref{Prepcut}) are related to those of the expansion (\ref{eq:Pexp}), 
{introduced in section~\ref{sec:asymptotics},} by
$$  \mathsf{c}_{a,n}=A_a \,g^{\hat{p}_a-\tfrac12}\,c_{a,n}, $$
where (\ref{eq:Pexp}) is supplemented by the definition $c_{a,0}=1$.

Just as for LR-symmetric states in the original $AdS_5 / CFT_4$ spectral problem, in the defect CFT the coefficients $\mathsf{c}^{a,n}$ carrying upper indices are fully determined by the coefficients $\mathsf{c}_{a,n}$ carrying lower indices. {For the Wilson line this relation is~\eqref{eq:PupI} for Type~I states and~\eqref{eq:PupII} for Type~II states.} It is therefore sufficient to take the coefficients $\mathsf{c}_{a,n}$ as the parameters of the numerical problem. Moreover, by (\ref{eq:AABB}) the coefficients $\mathsf{c}_{a,0}=A_a \,g^{\hat{p}_a-\tfrac12}$ are entirely fixed by $\Delta$ and the quantum numbers of the state, so the numerical problem can be parameterized by the set
$\{ \Delta, \mathsf{c}_{a,n} \}$, with $a = 1,\dots,4,\; n = 1,\,\dots\,\mathtt{cutP}$.

There are, however, three further constraints that may reduce the number of independent parameters of the numerical problem.

The first of them follows from the QQ-relations:
\begin{equation}\label{eqn:PaPa}
    \mathbf{P}_{a} \mathbf{P}^{a} = 0+{\cal O}(1/x^{\mathtt{cutP}})\;.
\end{equation}
The second one originates from the $H$-symmetry fixing conditions:
\begin{align}\label{eqn:gengauge}
    c_{3, 2+2 \, R_2}=0\;,
\quad  c_{4, 1+R_1}=0\;,
\quad  c_{4, 3+R_1+2\, R_2}=0\;,
\quad  c_{4, 4+2\, R_1+2\, R_2}=0\;.
\end{align}
For Type~II states these are the four gauge conditions~\eqref{eq:gaugeII}. For Type~I states, which have even $R_1$, the second and the third condition concern coefficients with odd index, which are absent, and the two conditions~\eqref{eq:gaugeI} remain.

For Type II states, a further constraint on the parameters arises from an ambiguity in the definition of the functions $\mathbf{Q}_i$. This point is explained in detail in subsection~\ref{LRgen}.

Table~\ref{table:numberparameters} summarizes the number of independent parameters for the two types of states.

\begin{table}[h!]
\centering
 \begin{tabular}{c|c|c|c}
 \hline
 State type & $\#$ gauge conditions & $\#$ conditions from (\ref{eqn:PaPa})  & $\#$ independent parameters \\
 \hline\hline
 I & $2$ & 0 & $2 \,\texttt{cutP}-1$\\
 II & $4$ & $\left[\frac{\texttt{cutP}+1}{2}\right]$ & $4 \texttt{cutP}-\left[\frac{\texttt{cutP}+1}{2}\right] - 3 $\\
 \hline
 \end{tabular}
 \caption{\small\it    The number of independent parameters for the two types of states. Here $[...]$ stands for the integer part. }
 \label{table:numberparameters}
\end{table}

The above parameterization allows one to compute the functions $\mathbf{P}_a$ in the whole complex plane, and
the functions $\tilde{\mathbf{P}}_a$ in an oval-shaped region that contains the segment connecting the two real branch points $\pm 2 \, g$~\cite{Gromov:2015wca}.
With the help of the $QQ$-relations, one can then compute the functions
$\mathbf{q}_i$ and $\tilde{\mathbf{q}}_i$ in the vicinity of the real branch cut as
complicated nonlinear functions of the parameters of the numerical algorithm.
This makes it possible to set up a closed set of equations for the
parameters by imposing the gluing condition (\ref{eq:gluing}) along the real cut.

We now review, step by step, how the unknowns of the numerical problem determine the functions $\mathbf{q}_i$ and $\tilde{\mathbf{q}}_i,$ and how a discrete set of equations for these unknowns can be set up and solved.

\subsubsection{Computing $\mathbf{q}_{i}$ and $\tilde{\mathbf{q}}_i$ at the real branch cut}

The numerical computation of $\mathbf{q}_{i}$ and $\tilde{\mathbf{q}}_i$ on the real branch cut consists of two main steps. In the first step, the functions $Q_{a|i}(u)$ are determined at large $u$ by means of the set
of homogeneous linear equations that they satisfy:
\begin{equation} \label{Qai_rec}
Q_{a|i}^{+}-Q_{a|i}^{-}=\mathbf{P}_a\, \mathbf{P}^b\, {Q}_{b|i}^+ \, \qquad a,i=1,2,3,4.
\end{equation}
This set of equations is a consequence of the first $QQ-$relation, $Q_{a|i}^{+}-Q_{a|i}^{-}=\mathbf{P}_a\mathbf{Q}_i\,$, given in (\ref{eq:QQ}).

In the second step, this large $u$ series is evaluated at a suitably chosen discrete set of points with large imaginary parts, which yields high-precision numerical values of $Q_{a|i}(u)$ far above the real branch cut. 
Then, using (\ref{Qai_rec}) as a recurrence relation that shifts the argument of $Q_{a|i}$ down by one
imaginary unit, one can approach the real axis step by step from large $u$ and obtain
$Q_{a|i}^+(u)$ on the real branch cut. Finally, the relations (\ref{eq:qqtilde}) provide the desired expressions for the functions $\mathbf{q}_{i}$ and $\tilde{\mathbf{q}}_i$ on the real branch cut in terms of the parameters of the numerical algorithm. Below we describe these steps in somewhat more detail.

\paragraph{Step 2: Large $u$ expansion of $Q_{a|i}(u)$.}

Using the explicit form (\ref{eq:zhukovsky}), the series representations (\ref{Prepcut}) and (\ref{Prepcut1}) make it possible to compute the large $u$ series of the functions $\mathbf{P}_a(u)$ and $\mathbf{P}^a(u).$ Combining this with the leading large $u-$behaviour of the functions $\mathbf{Q}_i(u)$, one can write the large $u-$series of the functions $Q_{a|i}(u)$ in the following form~\cite{Gromov:2015wca}:
\begin{equation}
\label{eqn:QaiLarge}
    Q_{a|i}(u) \simeq u^{\hat{p}_{a} + \hat{q}_{i} + 1} \,  \sum_{n = 0}^{\texttt{cutQai}} \frac{B_{a|i,n}}{u^{n}}\;,  \qquad a,i=1,..,4,
\end{equation}
where the integer cutoff $\texttt{cutQai}$ is a further integer parameter of the numerical algorithm, $\hat{p}_a$ and $\hat{q}_i$ are given in (\ref{eq:powers}), and the leading coefficient $B_{a|i,0}$ reads
\begin{align} \label{Bai}
    B_{a|i,0} = -i\, \frac{{A}_a\, {B}_i}{\hat{p}_a + \hat{q}_i + 1}\;, \qquad a,i=1,..,4.
\end{align}
Substituting the large $u$-series (\ref{eqn:QaiLarge}), together with the large $u$-series of 
$\mathbf{P}_a(u)$ and 
$\mathbf{P}^a(u)$, into the recurrence equation (\ref{Qai_rec}) for $Q_{a|i},$
one finds that the coefficients $B_{a|i,n}$ of (\ref{eqn:QaiLarge}) satisfy a system of linear equations, through which they can be expressed in terms of the parameters of the numerical algorithm.

An important observation is that this linear system for $B_{a|i,n}$ has a recursive structure in the index $n.$ In other words, the equations can be cast in the form
\begin{align}\label{eqn:LinSys}
    \sum\limits_{b=1}^4 \,T^{b}_{a|i,n}\,B_{b|i,n} = F_{a|i,n}
    \;,\qquad n = 1,\dots,\,{\tt cutQai}
    \;,
\end{align}
where
\begin{align}
\label{eqn:Tmatrix}
    T^{b}_{a|j,n} = i\,\delta^{b}_a\, ({\hat{p}}_a + {\hat{q}}_j + 1 - n) +
    {A}_{a} {A}^{b}\;,
\end{align}
and the source term $F_{a|j,n}$ involves the coefficients $B_{a|j,k}$ only with $\; k \leq n-1.$
Consequently, the whole set of linear equations can be solved recursively in the index $n$, starting from $n=1$, which determines the coefficients $B_{a|i,n},$ order by order.
It is also important to note that, regarded as a function of the coefficients $\mathsf{c}_{a,m}$ and $\mathsf{c}^{a,m},$ the source term $F_{a|j,n}$ depends only on the subset
$\{
\mathsf{c}_{a,m}\;,\mathsf{c}^{a,m}:\;m = 1,\dots,\,n
\}$,
i.e.\ the largest value of the second index in this subset is $n.$
This observation becomes relevant for Type II states, for which, at certain values of $n,$ the matrix (\ref{eqn:Tmatrix}) may possess a zero mode, giving rise to an additional constraint among the parameters $\mathsf{c}_{a,n}$ of the numerical algorithm. This subtlety is discussed later in the corresponding subsection \ref{LRgen}.

Solving the linear system~\eqref{eqn:LinSys}, we obtain the large $u$-series of $Q_{a|i}(u)$ up to order $\texttt{cutQai}$ in $1/u$.
In the following steps, $Q_{a|i}^+(u)$ has to be computed along the real branch cut.

\paragraph{Step 3: From large $u$ to the branch cut.} The gluing conditions have to be imposed on the real branch cut, and in a numerical treatment this can only be done at a finite set of points. The aim of this step is therefore to compute the values of the $\mathbf{Q}$-functions just above the cut at a discrete set of sampling points, using the large $u$-series of $Q_{a|i}$ obtained in Step 2.

As sampling points we choose $\mathtt{nPoints}$ Chebyshev nodes in the interval $[-2g,2g]$, i.e.\ the zeros of the Chebyshev polynomial of degree $\mathtt{nPoints}$, rescaled from $[-1,1]$ to $[-2g,2g]$:
\begin{equation}\label{ChebNodes}
u_{k}=2g \cos\left(\frac{2k-1}{2\;\mathtt{nPoints}}\pi\right), \qquad k=1,\dots,\mathtt{nPoints}.
\end{equation}
Chebyshev nodes are particularly convenient for two reasons: first, they are denser near the branch points, where the $\mathbf{Q}$-functions behave in the least predictable way; second, under the Zhukovsky map~\eqref{eq:zhukovsky} they are mapped to equally spaced points on the unit circle, which is
useful when the series representation in $x$ of the $\mathbf{P}-$functions is reconstructed from the data points
on the real cut.

The values of $Q_{a|i}^+(u)$ at these nodes cannot be read off directly from the large $u$-series~\eqref{eqn:QaiLarge} obtained in Step 2, since this expansion is only asymptotic and approximates $Q_{a|i}$ well only for sufficiently large ${\rm Im}(u)$. For each node $u_k$ we therefore start from the point $u = u_k + i\,\mathtt{QaiShift} - i/2$, lying high above $u_k$ in the upper half-plane, where $\mathtt{QaiShift}$ is a large positive integer chosen such that the expansion~\eqref{eqn:QaiLarge} is reliable there, and evaluate~\eqref{eqn:QaiLarge} at this point.
From there we descend to the cut with the help of~\eqref{Qai_rec}, rewritten as
\begin{equation}
\label{ShiftingToCut}
    Q_{a|j}\left(u - \frac{i}{2}\right) = \left[ \delta_{a}^{b} + \mathbf{P}_{a} (u) \mathbf{P}^{b} (u) \right] Q_{b|j}\left(u + \frac{i}{2}\right) \equiv U_{a}^{b}(u)\  Q_{b|j}\left(u + \frac{i}{2}\right) \;.
\end{equation}
Each application of this relation lowers the imaginary part of the argument of $Q_{a|i}(u)$ by one unit.  Repeating it until we arrive just above the real axis, we obtain (with matrix multiplication understood inside the square brackets)
\begin{align}
    Q_{a|j}\left(u_k + \frac{i}{2}\right) &= \Bigg[ U(u_k + i) \dots U(u_k + (\texttt{QaiShift}-1)\ i) \Bigg]_{a}^{b}\nonumber\\
    &\qquad\,Q_{b|j}\left(u_k + \mathtt{QaiShift}\  i - \frac{i}{2}\right)\;, 
\label{QaiAtNodes}
\end{align}
for $ k=1,\dots,\mathtt{nPoints}.$ 
This descent is possible because the series~\eqref{Prepcut} for ${\bf P}_a(u)$ is convergent, so that the product ${\bf P}_a(u)\,{\bf P}^b(u)$ entering these matrices can be evaluated at any value of $u$ in the upper half-plane.

Carrying out this procedure for every Chebyshev node yields $Q_{a|i}^+(u_k)=Q_{a|i}\left(u_k + \frac{i}{2}\right)$ and $Q^{a|i,+}(u_k)$ at all sampling points, the latter being obtained from
$Q_{a|i}^+(u_k)$ by taking minus the inverse of its transpose.
From these, since $Q_{a|i}(u)$ is analytic
in the upper half-plane, both ${\mathbf{q}}_i(u)$ and its analytic continuation through the cut on the real axis, $\tilde{\mathbf{q}}_i$, are readily obtained at the nodes by means of~\eqref{eq:QQ}:
\begin{equation}\label{Qdn_fromP}
    {\mathbf{q}}_{i}(u_k) = -\frac{Q_{a|i}^{+}(u_k)\, {\mathbf{P}}^{a}(u_k)}{\sqrt{u_k}}\;\;,\;\;
    \tilde{\mathbf{q}}_{i}(u_k) = -\frac{Q_{a|i}^{+}(u_k)\, \tilde{\mathbf{P}}^{a}(u_k)}{\sqrt{u_k}}\;, \qquad k=1,\dots,\mathtt{nPoints},
\end{equation}
where, in the arguments of the functions with a cut on the real axis, $u_k \to u_k+i\,0$ is understood, and we recall that $\tilde{\bf P}_a$ is obtained from ${\bf P}_a$ in (\ref{Prepcut}) through the replacement $x\to \tilde x= 1/x$. 

In this way we obtain the values of the $\mathbf{q}$-functions $\mathbf{q}_{i}(u)$ and
$\tilde{\mathbf{q}}_{i}(u)$ just above the cut
at the $\mathtt{nPoints}$ Chebyshev nodes $u_k$. 
These are precisely the data needed to impose the gluing conditions (\ref{eq:gluing}) in the numerical 
framework. 

\subsection{Closing the equations: Newton iteration for the Fourier modes on the cut}\label{sec:Newt}

The gluing condition (\ref{eq:gluing}) is the key relation for obtaining a closed set of equations for the parameters, i.e.\ the unknowns, of the numerical problem. In \cite{Gromov:2015wca} the unknowns of the numerical problem were determined by imposing this condition directly. More precisely, with the methods described in the previous paragraphs, the functions $\mathbf{q}_i(u)$ and $\tilde{\mathbf{q}}_i(u)$ are computed at the sampling points $u_k$ on the real cut, and the norm of the discrepancy between the two sides of the gluing condition is minimized, which amounts to an optimization problem. Concretely, if the gluing conditions (\ref{eq:gluing}) are written in the form
\begin{equation}\label{gluing_again}
\begin{split}
\tilde{\mathbf{q}}_i(u)=\tilde{\mathbf{q}}^G_i(u), \qquad \text{with} \quad
\tilde{\mathbf{q}}^G_i(u):=M_{ij}(u)\, \mathbf{q}_j(-u), \\
\mathbf{q}_i(u)={\mathbf{q}}^G_i(u), \qquad \text{with} \quad
{\mathbf{q}}^G_i(u):=M_{ij}(u)\, \tilde{\mathbf{q}}_j(-u),
\end{split}
\end{equation}
then the following expression is minimized with respect to the unknowns of the numerical problem:
\begin{equation}\label{min_condition}
\begin{split}
\text{min}\,\, \sum\limits_{i,k}\,\left\{|\mathbf{q}_i(u_k)-{\mathbf{q}}^G_i(u_k)|+|\tilde{\mathbf{q}}_i(u_k)-\tilde{\mathbf{q}}^G_i(u_k)|\right\}.
\end{split}
\end{equation}
This defines the optimization problem mentioned above.

The original method of \cite{Gromov:2015wca} was later developed further in \cite{Gromov:2023hzc} in order to achieve better convergence in the weak coupling regime. In this approach the gluing conditions are not imposed directly; instead, they are pulled back to the level of the initial functions $\mathbf{P}_a(u)$ and $\mathbf{P}^a(u),$ and imposed on the coefficients $\mathsf{c}_{a,n}, \mathsf{c}^{a,n}$ of their $1/x$ expansions.

Using the relations
\begin{equation}\label{PfromQ}
\begin{split}
\mathbf{P}_a=-\mathbf{Q}^i\, Q_{a|i}^+, \qquad \mathbf{P}^a=\mathbf{Q}_i\, Q^{a|i,+},
\end{split}
\end{equation}
together with the right-hand sides of the gluing conditions (\ref{gluing_again}),
one can define a new set of functions:
\begin{equation}\label{PGdef}
\begin{split}
\mathbf{P}_a^G(u)=-\sqrt{u} \, \mathbf{q}_G^i(u)\, Q_{a|i}^+(u), \qquad
\mathbf{P}^a_G(u)=\sqrt{u} \, \mathbf{q}^G_i(u)\, Q^{a|i,+}(u), \\
\tilde{\mathbf{P}}_a^G(u)=-\sqrt{u} \, \tilde{\mathbf{q}}_G^i(u)\, Q_{a|i}^+(u), \qquad
\tilde{\mathbf{P}}^a_G(u)=\sqrt{u} \,  \tilde{\mathbf{q}}^G_i(u)\, Q^{a|i,+}(u),
\end{split}
\end{equation}
which coincide with the original $\mathbf{P}-$functions at the exact solution of the QSC equations:
\begin{equation}\label{PPG}
\begin{split}
\mathbf{P}_a(u)=\mathbf{P}_a^G(u), \qquad \mathbf{P}^a(u)=\mathbf{P}^a_G(u), \qquad
\tilde{\mathbf{P}}_a(u)=\tilde{\mathbf{P}}_a^G(u), \qquad \tilde{\mathbf{P}}^a(u)=\tilde{\mathbf{P}}^a_G(u).
\end{split}
\end{equation}
This can equivalently be formulated in terms of the coefficients $\mathsf{c}_{a,n}, \, \mathsf{c}^{a,n},$ as
\begin{equation}\label{ccG}
\begin{split}
\mathsf{c}_{a,n}=\mathsf{c}_{a,n}^G, \qquad \mathsf{c}^{a,n}=\mathsf{c}^{a,n}_G,
\end{split}
\end{equation}
where $\mathsf{c}_{a,n}^G$ and $\mathsf{c}^{a,n}_G$ are the coefficients of the series representation in $x$
of the new functions.
In this way, the gluing conditions are imposed at the level of the coefficients of the series representations
(\ref{Prepcut}) and (\ref{Prepcut1}).
In~\eqref{PGdef} the functions $\mathbf{q}_G^i$ and $\tilde{\mathbf{q}}_G^i$ with an upper index are needed only for Type~I states, where $\mathbf{q}_G^i=\chi^{ij}\,\mathbf{q}^G_j$ and $\tilde{\mathbf{q}}_G^i=\chi^{ij}\,\tilde{\mathbf{q}}^G_j$ by the left-right symmetry. For Type~II states we use the relations for $\mathbf{P}^a_G$ and $\tilde{\mathbf{P}}^a_G$, which contain the functions~\eqref{gluing_again} with lower indices only.

In the actual numerical implementation, the functions $\mathbf{P}_a^G(u)$ and
$\mathbf{P}^a_G(u)$ can only be computed approximately; as a consequence, $\mathbf{P}_a^G$ and $\mathbf{P}^a_G$
do not share the single-real-cut analytic structure of the original functions $\mathbf{P}_a$ and $\mathbf{P}^a$.
Nevertheless, the cut on the real axis can be resolved by the Zhukovsky map, which yields an annulus of analyticity containing the unit circle, in which the Laurent expansion
\begin{align}
\mathbf{P}^{G}_a(u) =\sqrt{u}
\,x(u)^{\hat{p}_a-\tfrac12}
    \sum_{n=-\infty}^{+\infty}
    \frac{\mathsf{c}_{a,n}^G}{x(u)^n},
\end{align}
can be defined without loss of generality.
At the exact solution of the problem the coefficients with negative index $n$ must vanish
($\mathsf{c}_{a,n}^G=0,\;n<0$).
As a result of the algorithm described in the previous paragraphs,
the coefficients $\mathsf{c}_{a,n}^G$ and $\mathsf{c}^{a,n}_G$ are complicated nonlinear
functions of the unknowns of the problem ($\{\mathsf{c},\Delta\}$), which gives rise to a
finite discrete set of nonlinear equations
for these unknowns\footnote{In the index $n$ we have restricted the equations to the largest range
used in our numerical algorithm, bearing in mind that in principle they must hold for every $n \in \mathbb{Z}$.}:
\begin{equation}\label{c_eqs}
\begin{split}
\mathsf{c}_{a,n}-\mathsf{c}_{a,n}^G(\{\mathsf{c}\},\Delta)=0, \qquad \mathsf{c}^{a,n}-\mathsf{c}^{a,n}_G(\{\mathsf{c}\},\Delta)=0, \quad a=1,..,4, \quad
n=-2,...,\mathtt{cutP}.
\end{split}
\end{equation}

In practice, the coefficients $\mathsf{c}_{a,n}^G$ are obtained from the data set 
$\frac{\mathbf{P}_a^G(u_k)}{\sqrt{u_k}}$ by a discrete Fourier-transformation, 
since the  data set  $\{x(u_k)\}$ 
forms a uniformly distributed set of points along the unit-circle \cite{Gromov:2023hzc}. 

By construction, one can impose more equations than there are unknowns, which makes several different
strategies available for solving them.
In \cite{Gromov:2023hzc} the problem was solved by Newton's method: as many equations were
selected as there are unknowns, these were solved with the Newton method, and the remaining equations
served to assess the reliability of the numerical solution.
 Analogously to the approach that works directly at the level of the gluing equations, one can also minimize the
mismatch of the equations (\ref{c_eqs}) over an index range that contains more equations than unknowns. 
Again, the omitted equations can be used to measure the accuracy of the numerical solution.

The specific choice of the method and of the set of equations is given in the next subsections, where the
algorithm is specified further for the concrete types of states.
 The main steps of the numerical method are summarized in Table~\ref{tab:algorithm}.

\begin{table}[ht]
\centering
\begin{tabular}{  m{4cm} | m{10cm}  }
  \hline\hline
  \textbf{Step 1: Unknowns of the numerical problem} & Start from initial values of the parameters $\Delta$, $\mathsf{c}_{a,n}, $ $a=1\dots4$, $n=1\dots \texttt{cutP}$, and set some of the $\mathsf{c}_{a, n}$ to zero according to the $H-$symmetry fixing gauge choice. \\
  \hline
  \textbf{Step 2: Large $u$ expansion of $Q_{a|i}(u)$} & Go to the regime of large $\text{Im}\; u$. Solve the linear system for the coefficients $B_{a|i,n}$ of $Q_{a|i}$, $a=1\dots4$, $i=1\dots4$, $n=1 \dots \texttt{cutQai}$.  \\
  \hline
  \textbf{Step 3: From large $u$ to the branch cut} & Starting from the large $\text{Im}\,u$ regime, shift $Q_{a|i}$ down to the branch cut. Obtain $Q_{a | i}$ just above the branch cut and compute $\mathbf{q}_{i}$ and $\tilde{\mathbf{q}}_{i}$. \\
  \hline
  \textbf{Newton-Fourier method} & \begin{itemize}
      \item Using Steps 1--3, determine $\mathsf{c}_{a, n}^G$ and $\mathsf{c}^{a, n}_G$ as functions of the initial parameters by performing a Fourier transformation on the unit circle in $x$.
      \item Apply Newton's method to find the parameter values for which
$\mathsf{c}_{a,n}^G=\mathsf{c}_{a,n}$ and $\mathsf{c}^{a,n}_G=\mathsf{c}^{a,n}$.
\item
Read off the value of $\Delta$, together with the other unknowns, at the solution of the equations $\mathsf{c}_{a,n}^G=\mathsf{c}_{a,n}$ and $\mathsf{c}^{a,n}_G=\mathsf{c}^{a,n}$.
  \end{itemize} \\
  \hline
\end{tabular}
\caption{\small\it    The main steps of the numerical algorithm.}
\label{tab:algorithm}
\end{table}

\subsection{Implementation for the different types of states}
\label{SectionTypesOfStates}

According to their behaviour under the discrete left-right and parity symmetries of the system,
we have divided the operators into two types. Each type calls for a slightly different implementation of the
numerical algorithm; these implementations are described in this section. The two symmetries and the two types are defined in section~\ref{sec:qsc}.

\subsubsection{Type I states}
\label{LReven}

Being the most symmetric case, this is also the simplest one. The algorithm for this type closely
parallels the one used for Type I states in the usual $AdS_5 / CFT_4 $ spectral problem \cite{Gromov:2023hzc},
and accordingly the algorithm outlined below is also very similar to it.

 As a consequence of the left-right symmetry $\mathbf{P}^{a} = \chi^{ab} \mathbf{P}_{b}$, only
the coefficients $\mathsf{c}_{a,n}$ appear in the chosen set of unknowns. Furthermore, because of the
parity symmetry, only the coefficients with even index enter the series representation of $\mathbf{P}_{a}$ in $\textbf{Step 1}$:
\begin{equation}
\label{PLReven}
    \mathbf{P}_{a}(u) =  \sqrt{u}\, x(u)^{\hat{p}_{a}-\tfrac12} \sum_{n=0}^{\texttt{cutP}/2} \frac{\mathsf{c}_{a,2 n}}{x(u)^{2 n}} \;.
\end{equation}

 In addition, we impose the two gauge conditions~\eqref{eq:gaugeI} that fix the $H-$symmetry, which reduces the number of independent unknowns of the
numerical setup accordingly. Altogether, the number of unknowns is
$2 \, \mathtt{cutP}-1$
 ({\it cf.}~Table~\ref{table:numberparameters}).
With the normalisation $A_1=A_2=1$, the coefficients $\mathsf{c}_{a,2n}$ come out real for
$a=1,2$ and purely imaginary for $a=3,4.$

The numerical algorithm described in the previous sections can be applied here without any complications.

In particular, the implementation of \textbf{Step 2} of the algorithm, i.e.\ the determination of $Q_{a|i}$ at large $u$,
is straightforward. In this case, only the coefficients of even powers enter the series (\ref{eqn:QaiLarge}), and 
during the successive solution of the
linear equations~\eqref{eqn:LinSys} the matrices of the problem never have zero modes; therefore, the
coefficients $B_{a|i,2 n}$ with $a = 1\dots4, i=1\dots4, n=1\dots \texttt{cutQai/2},$ can be determined directly as functions of the unknowns $\mathsf{c}_{a, 2 n},$ and $\Delta.$

The computation of $Q_{a|i}^+(u), \, \mathbf{q}_i(u)$ and $\tilde{\mathbf{q}}_i(u)$ at the sampling points $u_k$ on the real cut likewise proceeds as described in $\textbf{Step 3}.$

The gluing condition (\ref{eq:gluing}) contains only one independent parameter, which in our algorithm
is determined by averaging over the sampling points:
\begin{equation}\label{gluing_const_I}
\begin{split}
\alpha=\frac{1}{4 \mathtt{nPoints}} \,\sum\limits_{k=1}^{\mathtt{nPoints}}  \frac{1}{\sinh(2 \pi u_k)} \,
 \sum\limits_{j=3}^4 (-1)^{j+1} \left\{ \frac{\mathbf{q}_j(u_k)-\mathbf{q}_j(-u_k)}{\mathbf{q}_{j-2}(-u_k)}
+\frac{\tilde{\mathbf{q}}_j(u_k)-\tilde{\mathbf{q}}_j(-u_k)}{\tilde{\mathbf{q}}_{j-2}(-u_k)}
\right\},
\end{split}
\end{equation}
where $u_k \to u_k+i \, 0$ is understood in all arguments.\footnote{For nine states, those of ${}_{4}[0;03;4]$ and ${}_{4}[0;21;4]$, we replace this average by the value of $\alpha$ that solves the equation $\mathsf{c}_{2,0}=\mathsf{c}^{G}_{2,0}$ exactly, with which the iteration converges from the perturbative starting point. This is possible since the coefficients $\mathsf{c}^{G}_{a,2n}$ are linear in $\alpha$. The two prescriptions agree within the truncation error.}
The remainder of the algorithm proceeds as described in section \ref{sec:Newt}, with two remarks.
First, the set of independent unknowns consists of $\Delta$ and those coefficients $\mathsf{c}_{a,2n}$ that are not fixed by the gauge conditions (\ref{eqn:gengauge}). 
Second, the Newton method determines the independent unknowns of the numerical problem by imposing
the equations $\mathsf{c}_{a,2n}-\mathsf{c}_{a,2n}^G=0,$ for those index pairs $(a,2n)$
that label the independent coefficients $\mathsf{c}_{a,2n}$, together with the additional equation $\mathsf{c}_{1,0}-\mathsf{c}_{1,0}^G=0,$ which is needed because $\Delta$ is also among the unknowns,
so that the number of equations equals the number of unknowns.

\subsubsection{Type II states}
\label{LRgen}

In this case only the combination of the parity and left-right symmetry transformations is preserved.
Therefore the series for $\mathbf{P}_{a}$
and $\mathbf{P}^{a}$ must contain both even and odd powers in the expansions (\ref{Prepcut}) and (\ref{Prepcut1}). Nevertheless, by (\ref{eq:PupII}) the coefficients with lower and upper indices
are related in a simple way:
\begin{equation}\label{ccup}
\begin{split}
\mathsf{c}^{a,n}=(-1)^{a+n}\, \mathsf{c}_{5-a,n}.
\end{split}
\end{equation}
Hence the independent unknowns of the numerical problem can be chosen from the set $\{\mathsf{c}_{a,n}\}$.
This choice is further restricted by the four conditions (\ref{eqn:gengauge}) fixing the $H-$symmetry
and by $\left[\tfrac{\mathtt{cutP}+1}{2} \right]$ additional conditions coming from the relations $\mathbf{P}_a \, \mathbf{P}^a=0$. For every odd value of $n,$ the latter make it possible to express $\mathsf{c}_{a,n}$, with a suitably chosen $a$, in terms of the remaining independent coefficients, since the condition on
the coefficients can be written as follows:

\begin{equation}\label{PPc}
\begin{split}
\sum\limits_{a=1}^4 2\, \mathsf{c}_{a,n}\, (-1)^a \, \mathsf{c}_{5-a,0}=
\sum\limits_{m=1}^{n-1} \sum\limits_{a'=1}^4 \mathsf{c}_{a',m} \, (-1)^{a'+n-m}\, \mathsf{c}_{5-a',n-m},
\qquad \text{for } \, n \, \text{ odd.}
\end{split}
\end{equation}

A further restriction originates from the zero-mode
problem of the linear system for the coefficients $B_{a|i,n}$ in \textbf{Step 2} of the numerical algorithm.

We now describe in more detail the rule by which we select the independent variables and eliminate the remaining ones
from the numerical algorithm. The coefficients $\mathsf{c}_{3, 2+2 \, R_2},
\quad  \mathsf{c}_{4, 1+R_1},
\quad  \mathsf{c}_{4, 3+R_1+2\, R_2},
\quad  \mathsf{c}_{4, 4+2\, R_1+2\, R_2}\,$
are set to zero and are eliminated by the $H$-symmetry fixing conditions. 
The coefficient $\mathsf{c}_{2,1+S}$ is eliminated through the zero-mode problem
that arises when determining the coefficients $B_{a|i,n}$ of the large $u$ expansion of $Q_{a|i}(u).$ Finally, the condition $\mathbf{P}_a \, \mathbf{P}^a=0$ is used to eliminate coefficients
with odd values of $n$, according to the following rules:
 \begin{itemize}
\item In each case, the eliminated coefficient is either $\mathsf{c}_{3,n}$ or $\mathsf{c}_{4,n}.$

\item By default, the eliminated coefficient is $\mathsf{c}_{4,n},$ provided that, for the given $n$, this does not
conflict with the $H-$symmetry fixing conditions. Such a conflict can occur for $n=1+R_1$ or
$n=3+R_1+2 \, R_2.$ In these cases $\mathsf{c}_{3,n}$ is eliminated instead.
\item For semi-short states, i.e.\ those with $\Delta_0-R_1-R_2-S/2-1=0,$ it is
$\mathsf{c}_{3,1}$ that is eliminated for $n=1$.

\end{itemize}

For this type of states, a subtle but important point emerges in the implementation of the numerical algorithm. When
the linear equations (\ref{eqn:LinSys}) are solved in order to obtain the large $u$ asymptotic expansion of $Q_{a|i}(u)$,
at certain special values of $n,$ the matrices (\ref{eqn:Tmatrix}) possess null vectors.
This is a consequence of an ambiguity in the definition of the functions $\mathbf{Q}_i$ that has not been fixed so far. Indeed, our conditions fixing the $H-$symmetry
completely remove the ambiguities of the functions $\mathbf{P}_a$ and $\mathbf{P}^a$,
whereas for the functions $\mathbf{Q}_i$ and $\mathbf{Q}^i$ some freedom still remains. Taking into account the restrictions
imposed by the large $u$ asymptotics (\ref{eq:asym}) together with (\ref{eq:powers}), this remaining freedom can be written as
\begin{equation}\label{Qi_ambiguity}
\begin{split}
\mathbf{Q}_1 \rightarrow \mathbf{Q}_1+\beta \, \mathbf{Q}_2, \\
\mathbf{Q}_3 \rightarrow \mathbf{Q}_3+\beta' \, \mathbf{Q}_4.
\end{split}
\end{equation}
where $\beta$ and $\beta'$ are arbitrary constants.
This is the rotation~\eqref{eq:rotation}. In the perturbative solution one combination of the two constants is fixed by the gluing conditions and the other by a choice of gauge; here we fix both by a condition on the large $u$-expansion.
This leads to an analogous ambiguity for the functions $Q_{a|i}$:
\begin{equation}\label{Qai_ambiguity}
\begin{split}
{Q}_{a|1} \rightarrow {Q}_{a|1}+\beta \, {Q}_{a|2}, \\
{Q}_{a|3} \rightarrow {Q}_{a|3}+\beta' \, {Q}_{a|4}.
\end{split}
\end{equation}
A careful analysis of the large $u$ asymptotics (\ref{eqn:QaiLarge}) of the functions $Q_{a|i}$ shows that this
ambiguity manifests itself in the linear problem (\ref{eqn:LinSys}) as null vectors for $i=1,3,$ at the level  
$n_0=\hat{q}_1-\hat{q}_2=\hat{q}_3-\hat{q}_4=1+S:$
\begin{equation}\label{QnullR}
\begin{split}
 \sum\limits_{b=1}^4 \,T^{b}_{a|i,n_0}\,B_{b|i+1,0} = 0, \qquad n_0=1+S, \qquad i=1,3.
\end{split}
\end{equation}
One can see that the right null vector is given by the leading coefficient (\ref{Bai}) of the $Q_{a|i}$ function that generates the ambiguity. This coefficient
depends only on $\Delta$ and the quantum numbers characterizing the state, and is independent of the coefficients $\mathsf{c}_{a,n}.$
Hence the right null vector can be computed analytically as a function of $\Delta$ and the quantum numbers of the state.
We do not give its explicit form here.
To fix the ambiguities in the large $u$-expansion of $Q_{a|i},$ we therefore set one component
of the solution of the ambiguous linear problems to zero:
\begin{equation}\label{Qfix}
\begin{split}
B_{a_i|i,n_0}=0, \qquad i=1,3,
\end{split}
\end{equation}
where $a_i$ is the component in which the right null vector is largest.
This prescription determines the values of the ambiguity parameters $\beta$ and $\beta'$ in (\ref{Qi_ambiguity}) and (\ref{Qai_ambiguity}).
In the basis fixed in this way the gluing matrix is $R\,M\,R^{-1}$ of~\eqref{eq:rotation}: its entry $(3,2)$ is $\vartheta\sinh(2\pi u)$ with a second constant $\vartheta=-(\beta-s\beta')\,\alpha$, and its other entries are those of~\eqref{eq:gluing}.\footnote{For the doublets ${}_{4}[0;00;3]_{7}$ and ${}_{4}[0;00;3]_{8}$ we imposed no such condition and took the solution of the singular problem as the elimination returns it. The two choices differ by a rotation~\eqref{Qi_ambiguity}, which changes $\vartheta$ and leaves $\Delta$ and the coefficients $\mathsf{c}_{a,n}$ unchanged.}
The conditions~\eqref{gluing_again} are imposed with this matrix.
Naturally, the critical matrices also have left null vectors. Their existence imposes a constraint on the coefficients $\mathsf{c}_{a,n},$
which further reduces the number of independent unknowns of the problem. Below we describe how this constraint is used in our numerical algorithm.

Let ${\cal Z}^{a|i}$ denote the left null vector of the matrices $T^{b}_{a|i,n_0},$ for $i=1,3$:
\begin{equation}\label{QnullL}
\begin{split}
 \sum\limits_{a=1}^4 {\cal Z}^{a|i} \,T^{b}_{a|i,n_0} = 0, \qquad i=1,3.
\end{split}
\end{equation}
Because of the linear problem (\ref{eqn:LinSys}), this leads to a constraint on the source vector $F_{a|i,n_0}$:
\begin{equation}\label{Z.F}
\begin{split}
\sum\limits_{a=1}^4 {\cal Z}^{a|i} \,F_{a|i,n_0} = 0, \qquad i=1,3.
\end{split}
\end{equation}
Since the matrices $T^{b}_{a|i,n}$ defined in (\ref{eqn:Tmatrix}) depend only on $\Delta$ and the quantum numbers
characterizing the state, their left and right null vectors also depend only on these variables and do not depend on the
coefficients $\mathsf{c}_{a,n}$. The source vector $F_{a|i,n_0}$, on the other hand, does depend on the $\mathsf{c}_{a,n}$, and therefore
the equations (\ref{Z.F}) impose two constraints on these coefficients. A careful analysis of the vector
$F_{a|i,n}$ yields the following information:
\begin{itemize}
\item the coefficients that may appear in $F_{a|i,n}$ are the $\mathsf{c}_{a,n'}$ with $0\leq n' \leq n$;
\item in general, the dependence on these coefficients is nonlinear, but those with the largest possible
index, $n'=n,$ enter linearly{\footnote{Here, linearly means that they are not even multiplied by other $\mathsf{c}s.$}} in $F_{a|i,n}.$
 \end{itemize}
Consequently, the zero-mode equations (\ref{Z.F}) yield the following equations for the coefficients $\mathsf{c}_{a,n_0}$:
\begin{equation}\label{RcJ}
\begin{split}
\sum\limits_{a=1}^4 \mathsf{R}^{a|i}\, \mathsf{c}_{a,n_0}=J^i, \qquad i=1,3,
\end{split}
\end{equation}
where the source terms $J^i$ involve only the coefficients $\mathsf{c}_{a,n'}$ with $0\leq n' \leq n_0-1$; their
form is complicated, but it plays no role in what follows.
The matrix of this problem can be expressed through the basic quantities of the large $u$ expansion procedure,
and takes the form
\begin{equation}\label{Rcan0}
\begin{split}
\mathsf{R}^{a|i}=g^{n_0-\hat{p}_a+\tfrac12}
\left\{
{\cal Z}^{a|i} \left( \sum\limits_{b=1}^4 (-1)^b \, A_{5-b} B_{b|i,0}\right)+
(-1)^{n_0+a+1}\, B_{5-a|i,0} \,\sum\limits_{b=1}^4  {\cal Z}^{b|i}\, A_b
\right\}
\end{split}
\end{equation}
Naively, one might expect that the two equations (\ref{RcJ}) allow two of the coefficients $\{\mathsf{c}_{a,n_0}\}$
to be expressed in terms of the remaining ones. However,
by computing $\mathsf{R}^{a|i}$ explicitly as an analytic function of $\Delta$ and the quantum numbers of the model,
one can show that they satisfy the relations:
\begin{equation}\label{detRR}
\mathsf{R}^{a|1}\, \mathsf{R}^{b|3}-\mathsf{R}^{b|1}\, \mathsf{R}^{a|3}=0, \qquad \text{for any } 
\qquad a,b\in\{1,2,3,4\}. 
\end{equation}
This implies that, whichever two of the four $\mathsf{c}_{a,n_0}$ coefficients on the left-hand side of
(\ref{RcJ}) are selected, the corresponding two equations are linearly dependent with respect to them.
 As a result, only one additional coefficient becomes dependent on the others. 
One can also show that $\mathsf{R}^{2|i}$ never vanishes for physical values of $\Delta$ and the quantum numbers 
for $i=1,3$. Therefore, using (\ref{RcJ}), we express $\mathsf{c}_{2,1+S}$ in terms of the other coefficients, 
and thereby eliminate it from the set of independent variables of the problem.

It remains to specify the equations. By~\eqref{PGdef} the coefficients $\mathsf{c}^{a,n}_G$ are linear in the two constants $\alpha$ and $\vartheta$. At every evaluation we determine them from the two equations $\mathsf{c}^{3,0}=\mathsf{c}^{3,0}_G$ and $\mathsf{c}^{4,0}=\mathsf{c}^{4,0}_G$, which they solve exactly. The independent unknowns then follow from the equations $\mathsf{c}^{a,n}=\mathsf{c}^{a,n}_G$ with $a=1,\dots,4$ and $n=1,\dots,\mathtt{cutP}$. There are more equations than unknowns, and we solve them in the least-squares sense with the Gauss--Newton method.\footnote{For the two degenerating doublets of section~\ref{sec:special} we fix the basis in the same way and impose $\vartheta=0$ as a further condition, so that $\alpha$ follows from the equation $\mathsf{c}^{4,0}=\mathsf{c}^{4,0}_G$ alone. As a check, we solved again with both constants free: $\Delta$ changes by less than $10^{-29}$.}

\subsection{The sketch of a run}

In this subsection we sketch a typical run, on the example of the lowest state ${}_{1}[0;00;1]_{1}$, a state of Type~I.
Our program implements the algorithm in C++, with the CLN library\footnote{\url{https://www.ginac.de/CLN}} for arithmetic at arbitrary precision. The program is available at \url{https://github.com/julius-julius/qsc}.
The working precision is 186 decimal digits, and $\texttt{cutQai}=50$ and $\mathtt{QaiShift}=51$ throughout the run. The doublets of Type~II are run in the same way, starting from the perturbative solution at $g\leq1/400$.

The run starts at $g=1/400$, where $\Delta$ and the coefficients $\mathsf{c}_{a,2n}$ are taken from the perturbative solution of section~\ref{sec:pert}.
The coupling is then increased in steps between $1/1600$ and $1/100$, and a step is halved when the iteration at the new coupling fails.
Once six solutions are known, the starting point at each new coupling is extrapolated from them: each coefficient is divided by its leading power of $g$ and interpolated in $g^2$ through the six nearest solutions.
At $g=1$ and $g=2$ the starting value of $\Delta$ obtained in this way differs from the solution by $6.8\times10^{-12}$ and $3.5\times10^{-13}$.

At each coupling we iterate Newton's method until the squared norm of the mismatch of the equations~\eqref{c_eqs} is below $10^{-64}$ and $\Delta$ changes by less than $10^{-36}$, which takes four or five iterations.
We measure the convergence by the relative spread, over the sampling points, of the values of the gluing constant whose average is $\alpha$ in~\eqref{gluing_const_I}.
At $g=2$ this spread falls quickly, from $10^{-8}$ at the starting point to $10^{-13}$ and $10^{-20}$ after the first two iterations, and then it stays at this value, which is limited by the truncation.

The truncation is checked at regular intervals by solving again at the same coupling with \texttt{cutP} raised by two.
When $\Delta$ changes by more than $10^{-24}$, the run continues with the larger \texttt{cutP}, so that \texttt{cutP} grows from 22 at weak coupling to 108 at $g=2$, with $\mathtt{nPoints}=\texttt{cutP}+4$.
At the four couplings of table~\ref{tab:modelrun} the two values of $\Delta$ differ by at most $1.4\times10^{-22}$.

Most of the time of an iteration goes into the Jacobian, which we compute by finite differences, with one evaluation of the equations for each of the $2\,\texttt{cutP}-1$ unknowns.
These evaluations are independent, and we compute them in parallel with OpenMP.
The program also keeps, from one evaluation to the next, the parts of Steps~2 and~3 that do not depend on the varied unknown.
Table~\ref{tab:modelrun} gives the time of one iteration: at $g=2$ it takes 167 seconds on one thread and 43 seconds on eight.

\begin{table}[htbp]
\centering
\begin{tabular}{c|c|c|c|c|c|c|c}
\hline
 & & & & & \multicolumn{3}{c}{time of one iteration (s)} \\
$g$ & \texttt{cutP} & $\mathtt{nPoints}$ & unknowns & iterations & 1 thread & 4 threads & 8 threads \\
\hline\hline
$1/10$ & 22 & 26 & 43 & 4 & 11.4 & 7.2 & 5.4 \\
$1/2$ & 44 & 48 & 87 & 5 & 30.3 & 12.6 & 10.3 \\
$1$ & 70 & 74 & 139 & 4 & 68.3 & 23.6 & 18.7 \\
$2$ & 108 & 112 & 215 & 4 & 166.9 & 52.9 & 43.0 \\
\hline
\end{tabular}
\caption{The model run of the state ${}_{1}[0;00;1]_{1}$ at four couplings.
For each coupling the table gives the truncation \texttt{cutP}, the number $\mathtt{nPoints}$ of sampling points, the number $2\,\texttt{cutP}-1$ of unknowns, the number of Newton iterations and the time of one iteration, without the set-up of the program, on 1, 4 and 8 threads.
The times were measured on a node with two AMD EPYC 7282 processors (2.8 GHz, with frequency boost) and 126 GiB of memory, on four cores with two hardware threads each, so that 8 threads use the four cores fully.
Repeated runs of the same call on this node differ by up to about 10\% on one thread and by at most 4\% on four and eight threads.}
\label{tab:modelrun}
\end{table}

This completes the description of the numerical method.
In section~\ref{sec:results} we will present the spectrum that we obtain with it and with the perturbative solution for the states with $\Delta_0\leq4$.

\section{Results}
\label{sec:results}
{In this section we present our results for the long multiplets with $\Delta_0\leq4$.
In section~\ref{sec:count} we compare against the count of these multiplets at zero and at infinite coupling, and show that we have found all of them.
In section~\ref{sec:strong} we will compare their dimensions at strong coupling with the prediction of Ferrero and Meneghelli~\cite{Ferrero:2021bsb,Ferrero:2023gnu}, again finding agreement.}

\subsection{Matching the Count}
\label{sec:count}

{We count the long multiplets at zero and at infinite coupling as in~\cite{Ferrero:2023znz}.
At zero coupling a state is a word built from the fundamental fields of $\mathcal{N}=4$ SYM and their covariant derivatives, inserted into the Wilson line.
At infinite coupling it is a word built from the fluctuations of the string (section~\ref{sec:model}) and their derivatives along the Wilson line.}

{In both cases, we expand the partition function of the words in characters of $\mathrm{OSp}(4^*|4)$, remove the descendants and subtract the protected multiplets, following the prescription of~\cite{Ferrero:2023znz}.
At zero coupling the semi-short multiplets at the unitarity bound can combine in pairs into long multiplets once $g\neq0$, and they are expected to do so~\cite{Ferrero:2023znz}; we count the long multiplets after this recombination.}

{Let us first look at zero coupling.
Table~\ref{tab:countweak} gives the long multiplets with $\Delta_0\leq4$ by their quantum numbers $[S]^{(R_1,R_2)}$.
There are 230 of them, with 16 different values of $[S]^{(R_1,R_2)}$.
Our numbers agree with the tables of~\cite{Ferrero:2023znz} for the multiplets with $S=0$.}

\begin{table}[htbp]
\centering
\footnotesize
\begin{tabular}{C|CCCCCC|C|C}
 & \multicolumn{6}{c|}{$\Delta_0$} & & \\
{[S]}^{(R_1,R_2)} & 1 & 2 & \tfrac52 & 3 & \tfrac72 & 4 & \text{total} & \text{colour} \\
\midrule\midrule
{[0]}^{(0,0)} & 1 & 2 & 0 & 6 & 0 & 25 & 34 & \text{\textcolor{multSzeroRzerozero}{\rule{1.2em}{0.6em}}} \\
{[2]}^{(0,0)} & 0 & 1 & 0 & 5 & 0 & 28 & 34 & \text{\textcolor{multStwoRzerozero}{\rule{1.2em}{0.6em}}} \\
{[4]}^{(0,0)} & 0 & 0 & 0 & 1 & 0 & 8 & 9 & \text{\textcolor{multSfourRzerozero}{\rule{1.2em}{0.6em}}} \\
{[6]}^{(0,0)} & 0 & 0 & 0 & 0 & 0 & 1 & 1 & \text{\textcolor{multSsixRzerozero}{\rule{1.2em}{0.6em}}} \\
{[0]}^{(0,1)} & 0 & 2 & 0 & 6 & 0 & 28 & 36 & \text{\textcolor{multSzeroRzeroone}{\rule{1.2em}{0.6em}}} \\
{[2]}^{(0,1)} & 0 & 0 & 0 & 3 & 0 & 24 & 27 & \text{\textcolor{multStwoRzeroone}{\rule{1.2em}{0.6em}}} \\
{[4]}^{(0,1)} & 0 & 0 & 0 & 0 & 0 & 4 & 4 & \text{\textcolor{multSfourRzeroone}{\rule{1.2em}{0.6em}}} \\
{[0]}^{(0,2)} & 0 & 0 & 0 & 3 & 0 & 12 & 15 & \text{\textcolor{multSzeroRzerotwo}{\rule{1.2em}{0.6em}}} \\
{[2]}^{(0,2)} & 0 & 0 & 0 & 0 & 0 & 6 & 6 & \text{\textcolor{multStwoRzerotwo}{\rule{1.2em}{0.6em}}} \\
{[0]}^{(0,3)} & 0 & 0 & 0 & 0 & 0 & 4 & 4 & \text{\textcolor{multSzeroRzerothree}{\rule{1.2em}{0.6em}}} \\
{[0]}^{(2,0)} & 0 & 0 & 0 & 2 & 0 & 16 & 18 & \text{\textcolor{multSzeroRtwozero}{\rule{1.2em}{0.6em}}} \\
{[2]}^{(2,0)} & 0 & 0 & 0 & 0 & 0 & 9 & 9 & \text{\textcolor{multStwoRtwozero}{\rule{1.2em}{0.6em}}} \\
{[0]}^{(2,1)} & 0 & 0 & 0 & 0 & 0 & 5 & 5 & \text{\textcolor{multSzeroRtwoone}{\rule{1.2em}{0.6em}}} \\
{[1]}^{(1,0)} & 0 & 0 & 2 & 0 & 16 & 0 & 18 & \text{\textcolor{multSoneRonezero}{\rule{1.2em}{0.6em}}} \\
{[3]}^{(1,0)} & 0 & 0 & 0 & 0 & 4 & 0 & 4 & \text{\textcolor{multSthreeRonezero}{\rule{1.2em}{0.6em}}} \\
{[1]}^{(1,1)} & 0 & 0 & 0 & 0 & 6 & 0 & 6 & \text{\textcolor{multSoneRoneone}{\rule{1.2em}{0.6em}}} \\
\midrule
\text{total} & 1 & 5 & 2 & 26 & 26 & 170 & 230 &  \\
\end{tabular}
\caption{{Long multiplets at zero coupling with $\Delta_0\leq4$, counted after recombination, by quantum numbers $[S]^{(R_1,R_2)}$ and bare dimension $\Delta_0$.
The last column gives the colour of each multiplet $[S]^{(R_1,R_2)}$ in figures~\ref{fig:spectrum}, \ref{fig:singlets}, \ref{fig:fermions} and~\ref{fig:fmfit}.}}
\label{tab:countweak}
\end{table}

\begin{sloppypar}
{Our solutions account for every entry of table~\ref{tab:countweak}: we have identified all 230 long multiplets with $\Delta_0\leq4$ as solutions of the QSC: 146 states of Type~I and 42 doublets of Type~II, each doublet holding two multiplets with the same dimension.
Appendix~\ref{app:data} lists them with their quantum numbers, their dimensions at weak coupling and their data at strong coupling. All the data, with $\Delta(g)$ at every coupling that we computed, are available at \url{https://github.com/julius-julius/qsc}.}
\end{sloppypar}

\begin{table}[tbp]
\centering
\scriptsize
\setlength{\tabcolsep}{2.5pt}
\begin{tabular}{C|CCCCCCCCCCC}
 & \multicolumn{11}{c}{$\Delta_\infty$} \\
{[S]}^{(R_1,R_2)} & 2 & 3 & 4 & 5 & 6 & 7 & 8 & 9 & 10 & 11 & 12 \\
\midrule\midrule
{[0]}^{(0,0)} & 1\text{ of }1 & \cdot & 2\text{ of }2 & \cdot & 4\text{ of }4 & 1\text{ of }1 & 9\text{ of }9 & 5\text{ of }5 & 7\text{ of }21 & 3\text{ of }20 & 2\text{ of }55 \\
{[2]}^{(0,0)} & \cdot & \cdot & 1\text{ of }1 & \cdot & 2\text{ of }2 & 3\text{ of }3 & 5\text{ of }5 & 10\text{ of }10 & 8\text{ of }19 & 4\text{ of }33 & 1\text{ of }59 \\
{[4]}^{(0,0)} & \cdot & \cdot & \cdot & \cdot & 1\text{ of }1 & \cdot & 2\text{ of }2 & 3\text{ of }3 & 3\text{ of }8 & 0\text{ of }11 & 0\text{ of }29 \\
{[6]}^{(0,0)} & \cdot & \cdot & \cdot & \cdot & \cdot & \cdot & 1\text{ of }1 & \cdot & 0\text{ of }2 & 0\text{ of }3 & 0\text{ of }8 \\
{[0]}^{(0,1)} & \cdot & 1\text{ of }1 & 1\text{ of }1 & 2\text{ of }2 & 2\text{ of }2 & 6\text{ of }6 & 6\text{ of }6 & 7\text{ of }15 & 8\text{ of }24 & 2\text{ of }43 & 1\text{ of }75 \\
{[2]}^{(0,1)} & \cdot & \cdot & \cdot & 1\text{ of }1 & 1\text{ of }1 & 3\text{ of }3 & 5\text{ of }5 & 8\text{ of }13 & 6\text{ of }22 & 3\text{ of }48 & 0\text{ of }86 \\
{[4]}^{(0,1)} & \cdot & \cdot & \cdot & \cdot & \cdot & 1\text{ of }1 & 1\text{ of }1 & 1\text{ of }3 & 1\text{ of }6 & 0\text{ of }16 & 0\text{ of }29 \\
{[0]}^{(0,2)} & \cdot & \cdot & 1\text{ of }1 & 1\text{ of }1 & 3\text{ of }3 & 2\text{ of }2 & 4\text{ of }8 & 2\text{ of }8 & 2\text{ of }22 & 0\text{ of }31 & 0\text{ of }68 \\
{[2]}^{(0,2)} & \cdot & \cdot & \cdot & \cdot & 1\text{ of }1 & 1\text{ of }1 & 2\text{ of }4 & 1\text{ of }6 & 1\text{ of }16 & 0\text{ of }30 & 0\text{ of }65 \\
{[0]}^{(0,3)} & \cdot & \cdot & \cdot & 1\text{ of }1 & 1\text{ of }1 & 1\text{ of }3 & 1\text{ of }3 & 0\text{ of }8 & 0\text{ of }10 & 0\text{ of }24 & 0\text{ of }38 \\
{[0]}^{(2,0)} & \cdot & \cdot & \cdot & 1\text{ of }1 & \cdot & 3\text{ of }3 & 3\text{ of }3 & 5\text{ of }10 & 3\text{ of }14 & 3\text{ of }37 & 0\text{ of }57 \\
{[2]}^{(2,0)} & \cdot & \cdot & \cdot & \cdot & \cdot & 1\text{ of }1 & 1\text{ of }1 & 2\text{ of }4 & 4\text{ of }14 & 1\text{ of }25 & 0\text{ of }63 \\
{[0]}^{(2,1)} & \cdot & \cdot & \cdot & \cdot & 1\text{ of }1 & 1\text{ of }1 & 1\text{ of }3 & 1\text{ of }6 & 1\text{ of }14 & 0\text{ of }27 & 0\text{ of }57 \\
\text{all others} & \cdot & \cdot & \cdot & \cdot & 0\text{ of }1 & 0\text{ of }4 & 0\text{ of }12 & 0\text{ of }28 & 0\text{ of }67 & 0\text{ of }155 & 0\text{ of }363 \\
\midrule
\text{total} & 1\text{ of }1 & 1\text{ of }1 & 5\text{ of }5 & 6\text{ of }6 & 16\text{ of }17 & 23\text{ of }29 & 41\text{ of }63 & 45\text{ of }119 & 44\text{ of }259 & 16\text{ of }503 & 4\text{ of }1052 \\
\end{tabular}

\vspace{1.5ex}

\begin{tabular}{C|CCCCCCC}
 & \multicolumn{7}{c}{$\Delta_\infty$} \\
{[S]}^{(R_1,R_2)} & \tfrac{11}{2} & \tfrac{13}{2} & \tfrac{15}{2} & \tfrac{17}{2} & \tfrac{19}{2} & \tfrac{21}{2} & \tfrac{23}{2} \\
\midrule\midrule
{[1]}^{(1,0)} & 2\text{ of }2 & 2\text{ of }2 & 6\text{ of }6 & 6\text{ of }12 & 2\text{ of }22 & 0\text{ of }42 & 0\text{ of }82 \\
{[3]}^{(1,0)} & \cdot & \cdot & 2\text{ of }2 & 2\text{ of }4 & 0\text{ of }8 & 0\text{ of }20 & 0\text{ of }42 \\
{[1]}^{(1,1)} & \cdot & 2\text{ of }2 & 2\text{ of }4 & 2\text{ of }10 & 0\text{ of }20 & 0\text{ of }42 & 0\text{ of }84 \\
\text{all others} & \cdot & \cdot & 0\text{ of }2 & 0\text{ of }10 & 0\text{ of }34 & 0\text{ of }90 & 0\text{ of }230 \\
\midrule
\text{total} & 2\text{ of }2 & 4\text{ of }4 & 10\text{ of }14 & 10\text{ of }36 & 2\text{ of }84 & 0\text{ of }194 & 0\text{ of }438 \\
\end{tabular}
\caption{{Long multiplets at infinite coupling with $\Delta_\infty\leq12$, by quantum numbers $[S]^{(R_1,R_2)}$ and $\Delta_\infty$: above, the multiplets with even $S$, which occur at integer $\Delta_\infty$; below, those with odd $S$, which occur at half-integer $\Delta_\infty$.
An entry ``$k$ of $N$'' gives the number $N$ of long multiplets and the number $k$ of our multiplets with $\Delta_0\leq4$ whose $\Delta_\infty$ the fits of section~\ref{sec:strong} place there; a dot marks $N=0$.
}}
\label{tab:countstrong}
\end{table}
{Table~\ref{tab:countstrong} gives the long multiplets at infinite coupling by their dimension $\Delta_\infty$ there, up to $\Delta_\infty=12$.
}
{Each entry also gives how many of our multiplets reach that $\Delta_\infty$.
We take the values of $\Delta_\infty$ of our states from the fits of section~\ref{sec:strong}.
At the lowest $\Delta_\infty$ our states fill the count completely: all 15 long multiplets with $\Delta_\infty\leq\frac{11}{2}$ are reached by states with $\Delta_0\leq4$.}

{Each multiplet $[S]^{(R_1,R_2)}$ carries a colour, given in the last column of table~\ref{tab:countweak}.
With these colours, figure~\ref{fig:spectrum} in the introduction shows the dimensions of all our states as functions of the coupling.
In the next subsection, we will use the strong-coupling end of these curves to test the prediction of Ferrero and Meneghelli for the first correction to the dimensions.}

\subsection{Validation at Strong Coupling}
\label{sec:strong}

{In this subsection we will first state the prediction of Ferrero and Meneghelli~\cite{Ferrero:2021bsb,Ferrero:2023gnu}, then describe how we fit our data in order to see the match between the two.}

\paragraph{The prediction.}
{At strong coupling the dimension of a state approaches a value $\Delta_\infty$, and the first correction is of order $1/\sqrt{\lambda}$.
Ferrero and Meneghelli showed that this correction is fixed by the representation of the state at $\lambda=\infty$ alone~\cite{Ferrero:2021bsb,Ferrero:2023gnu}.
It reads
\begin{equation}\label{eq:FM}
\begin{aligned}
  &\Delta=\Delta_\infty+\frac{c_1}{\sqrt{\lambda}}+O\Big(\frac{1}{\lambda}\Big)\,,\\
  &c_1=-\frac{1}{2}\Big[\Delta_\infty(\Delta_\infty+3)+\frac{S(S+2)}{4}-\frac{R_1^2}{2}-R_1(R_2+2)-R_2(R_2+3)\Big]\,,
\end{aligned}
\end{equation}
where the bracket is the quadratic Casimir of $\mathrm{OSp}(4^*|4)$~\cite{Ferrero:2023znz} on the multiplet with dimension $\Delta_\infty$, spin label $S$ and R-symmetry labels $(R_1,R_2)$.
}
{The formula holds for every long multiplet, and a degeneracy at $\lambda=\infty$ is not lifted at this order~\cite{Ferrero:2023gnu}.
Importantly, the formula takes $\Delta_\infty$ as an input, and we determine $\Delta_\infty$ of each state from our data.}

\paragraph{{The fits.}}
{We test~\eqref{eq:FM} on each of our 188 numerical solutions, the 146 states of Type~I and the 42 doublets of Type~II.
We proceed as follows:
\begin{enumerate}
\item At every coupling with $g\leq2$ we take the dimension, and we fit it with a polynomial in $x=1/\sqrt{\lambda}=1/(4\pi g)$, see~\eqref{eq:g}.
\item We use three windows, $g\geq1$, $g\geq\frac98$ and $g\geq\frac54$, and polynomials of degrees 9, 10 and 11, so that a state gives up to nine fits.
\item In a first set of fits, which we call the free fits, all coefficients are free, and $\Delta_\infty$ is determined when all its constant terms lie within 0.05 of the same allowed value, an integer for even $S$ and a half-integer for odd $S$.
\item In a second set of fits the constant term is fixed to this $\Delta_\infty$ and $c_1$ is free, and we say that the solution agrees with~\eqref{eq:FM} when all its estimates of $c_1$ lie within 1\% of the prediction.
\end{enumerate}}

\paragraph{The result.}
We have fitted all 188 solutions, the 146 states of Type~I and the 42 doublets of Type~II.\footnote{The fits of nine solutions, two states of Type~I and seven doublets of Type~II, are not yet final, since their numerical solution has not reached $g=2$; they use the data available, which end between $g=1.64$ and $g=1.995$.}
For every solution the free fits determine $\Delta_\infty$, and all of them agree with~\eqref{eq:FM}.

\begin{table}[htbp]
\centering
\scriptsize
\setlength{\tabcolsep}{3pt}
\begin{tabular}[t]{C|C|C|C|C|C}
\text{State ID} & \text{Type} & \Delta_\infty & c_1 & c_1^{\text{fit}} & |\delta c_1|/|c_1| \\
\midrule\midrule
{}_{1}[0;00;1]_{1} & \text{I} & 2 & -5 & -5.000001 & 1.3\times 10^{-7} \\
{}_{2}[0;01;2]_{2} & \text{I} & 3 & -7 & -7.00000 & 3.8\times 10^{-7} \\
{}_{2}[0;01;2]_{1} & \text{I} & 4 & -12 & -12.00001 & 5.3\times 10^{-7} \\
{}_{3}[0;02;3]_{2} & \text{I} & 6 & -22 & -22.0000 & 5.8\times 10^{-7} \\
{}_{2}[0;00;2]_{2} & \text{I} & 4 & -14 & -14.0000 & 7.7\times 10^{-7} \\
\midrule
{}_{4}[0;00;4]_{10} & \text{I} & 8 & -44 & -44.0 & 4.3\times 10^{-4} \\
{}_{4}[0;01;4]_{6} & \text{I} & 8 & -42 & -42.0 & 3.7\times 10^{-4} \\
{}_{4}[0;00;2]_{1} & \text{I} & 8 & -44 & -44.01 & 2.0\times 10^{-4} \\
{}_{4}[2;00;2]_{1} & \text{I} & 8 & -45 & -45.01 & 1.9\times 10^{-4} \\
{}_{4}[4;00;2]_{4} & \text{I} & 8 & -47 & -47.01 & 1.6\times 10^{-4} \\
\midrule
\multicolumn{5}{c|}{\text{median over the 188 solutions}} & 2.4\times 10^{-5} \\
\end{tabular}
\hspace{0.8em}
\begin{tabular}[t]{C|C|C|C}
\Delta_\infty & \text{solutions} & \text{median} & \text{largest} \\
\midrule\midrule
2 & 1 & 1.3\times 10^{-7} & 1.3\times 10^{-7} \\
3 & 1 & 3.8\times 10^{-7} & 3.8\times 10^{-7} \\
4 & 5 & 1.6\times 10^{-6} & 1.7\times 10^{-6} \\
5 & 6 & 3.3\times 10^{-6} & 6.5\times 10^{-6} \\
\tfrac{11}{2} & 1 & 4.1\times 10^{-6} & 4.1\times 10^{-6} \\
6 & 16 & 9.7\times 10^{-6} & 7.5\times 10^{-5} \\
\tfrac{13}{2} & 2 & 6.6\times 10^{-6} & 7.7\times 10^{-6} \\
7 & 22 & 1.3\times 10^{-5} & 6.4\times 10^{-5} \\
\tfrac{15}{2} & 5 & 1.3\times 10^{-5} & 2.1\times 10^{-5} \\
8 & 39 & 2.3\times 10^{-5} & 4.3\times 10^{-4} \\
\tfrac{17}{2} & 5 & 1.7\times 10^{-5} & 2.4\times 10^{-5} \\
9 & 36 & 2.9\times 10^{-5} & 1.2\times 10^{-4} \\
\tfrac{19}{2} & 1 & 2.7\times 10^{-5} & 2.7\times 10^{-5} \\
10 & 33 & 3.5\times 10^{-5} & 9.8\times 10^{-5} \\
11 & 11 & 5.4\times 10^{-5} & 6.8\times 10^{-5} \\
12 & 4 & 6.1\times 10^{-5} & 7.2\times 10^{-5} \\
\end{tabular}
\caption{The agreement of the fitted $c_1$ with the prediction~\eqref{eq:FM}, measured by the relative deviation $|\delta c_1|/|c_1|=|c_1^{\text{fit}}-c_1|/|c_1|$.
Left: the five best and the five worst of the 188 solutions, and the median over all of them; $c_1^{\text{fit}}$ is the centre of its estimates, given to the digits that their spread supports.
Right: the number of solutions at each $\Delta_\infty$, with the median and the largest relative deviation.}
\label{tab:fitstats}
\end{table}

Table~\ref{tab:fitstats} shows how closely the fitted $c_1$ follows the prediction.
The median relative deviation over the 188 solutions is $2.4\times10^{-5}$.
The best fit is that of the lowest state, with $1.3\times10^{-7}$, and the worst deviates by $4.3\times10^{-4}$.

The deviation grows with $\Delta_\infty$, from $1.3\times10^{-7}$ at $\Delta_\infty=2$ to medians of $5.4\times10^{-5}$ at $\Delta_\infty=11$ and $6.1\times10^{-5}$ at $\Delta_\infty=12$.
The next coefficient grows with $\Delta_\infty$ as well, from $12.29$ at $\Delta_\infty=2$ to a median of $738.2$ at $\Delta_\infty=12$, so that at high $\Delta_\infty$ the terms beyond $c_1$ weigh more in the range $g\leq2$.

The five worst fits are all states of Type~I at $\Delta_\infty=8$.
For the worst of them, ${}_{4}[0;00;4]_{10}$, the nine estimates of $c_1$ spread over 0.45 around $-43.98$, against the predicted $-44$.

The free fits of this state on the window $g\geq1$ leave residuals of $10^{-11}$ to $10^{-9}$, far above the accuracy of the data, while those for $g\geq\frac54$ leave $10^{-14}$ to $10^{-12}$.
Thus, polynomials of these degrees in $x$ follow the dimension of this state less closely once the window reaches down to $g=1$.
Even so, all nine estimates lie within 0.6\% of the prediction.

\begin{figure}[!htbp]
\centering
\IfFileExists{fig_fmfit.pdf}{\includegraphics[width=0.8\linewidth]{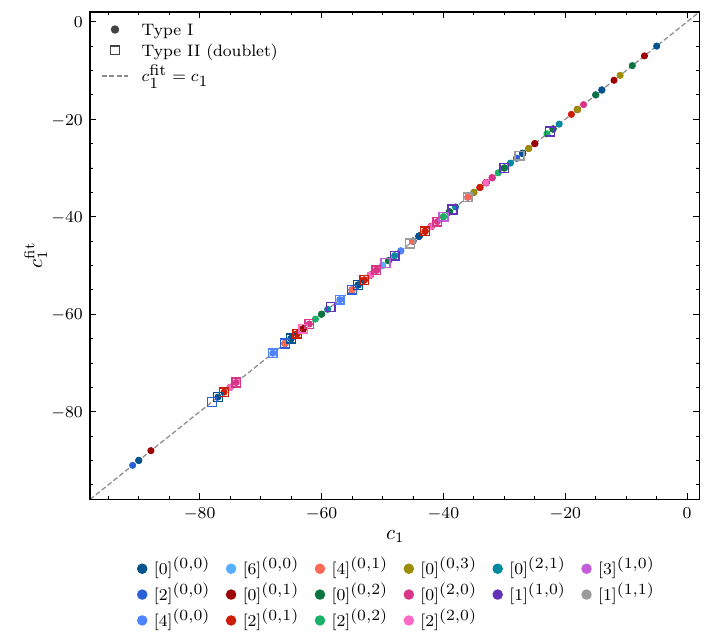}}{\fbox{fig\_fmfit.pdf}}
\caption{The fitted coefficient $c_1^{\text{fit}}$ of $1/\sqrt{\lambda}$ against the prediction $c_1$ of~\eqref{eq:FM}, for the 188 solutions: 146 states of Type~I (filled circles) and 42 doublets of Type~II (open squares), in the colours of table~\ref{tab:countweak}.
The dashed line is $c_1^{\text{fit}}=c_1$.}
\label{fig:fmfit}
\end{figure}

The highest value, $\Delta_\infty=12$, is reached by four states of Type~I, which agree with the prediction to $7.2\times10^{-5}$ or better.
Figure~\ref{fig:fmfit} shows the fitted $c_1$ against the prediction for all 188 solutions, and all of them lie on the diagonal.

Our fits also reproduce the next order where it is known.
For the two states $[0]^{(0,0)}$ with $\Delta_\infty=4$, ${}_{2}[0;00;2]_{1}$ and ${}_{2}[0;00;2]_{2}$, the fitted coefficients of $1/\lambda$ are 74.8449 and 45.6642.
Ferrero and Meneghelli obtain $7(1033\pm\sqrt{62569})/120=74.8497$ and $45.6670$~\cite[eq.~(1.8)]{Ferrero:2023gnu}, and each agrees with our value to a relative $6\times10^{-5}$.

Put together, all 188 solutions reproduce the prediction of Ferrero and Meneghelli at order $1/\sqrt{\lambda}$.
Appendix~\ref{app:data} lists $\Delta_\infty$ and the predicted and fitted $c_1$ of every solution.
In section~\ref{sec:conclusion} we summarise these results and give an outlook.

\section{Conclusion}
\label{sec:conclusion}
In this paper, we have found a new class of solutions of the QSC of the supersymmetric Wilson line defect in planar $\mathcal{N}=4$ SYM, which had not been considered before.
We have solved the QSC perturbatively to three loops and numerically up to $\lambda\sim600$ for all 230 long multiplets with $\Delta_0\leq4$. \footnote{As mentioned in the introduction, nine of the 188 solutions end between $g=1.64$ and $g=1.995$.}

Firstly, the solutions are of two types: 146 states of Type~I, which are invariant under the LR symmetry and under the parity separately, and 42 doublets of Type~II, which are invariant only under their combination, each doublet holding two multiplets with the same dimension.
Together, they account for all 230 long multiplets of the count at zero coupling.
Secondly, we have tested the prediction of~\cite{Ferrero:2021bsb,Ferrero:2023gnu} for the correction of order $1/\sqrt{\lambda}$ to the dimensions at strong coupling, and all our solutions reproduce it.

It would be interesting to use the states obtained here in the bootstrability programme~\cite{Cavaglia:2021bnz,Cavaglia:2022qpg,Cavaglia:2022yvv,Cavaglia:2023mmu,Cavaglia:2024dkk}, which takes the spectrum as an input. For instance, one can consider the correlator of external operators built from long multiplets, which exchange more states in various quantum number sectors.
Another interesting direction is to compare the higher orders of the strong-coupling expansion of the numerical spectrum with analytic results beyond the first correction~\cite{Ferrero:2021bsb,Ferrero:2023gnu}.
Finally, since our data follow each state from weak to strong coupling, they can be used to test the map between the degrees of freedom at weak and at strong coupling proposed in~\cite{Julius:2025dce} beyond the sectors considered there. Moreover, these newly obtained states can be used in the $S$-matrix bootstrap~\cite{Alday:2025pmg}, and in testing more parallels between this defect and the AdS flux tubes \cite{Gabai:2025hwf, Gabai:2026myo, Gorbenko:2026zcu}. Since our setup can be thought of as an integrable QFT in AdS at strong coupling, it would be interesting to understand its integrable description in the context of~\cite{Antunes:2025iaw}.

\paragraph{Statement on the use of Artificial Intelligence.}
All the conceptual content of this paper is due solely to the authors. The initial C++ code used to generate the spectral data was written without AI-assistance. AI models by Anthropic were extensively used to implement various technical aspects of this work, including code-review and some optimisation, the perturbative computations, the counting of states, running the numerics, doing the fits and for assistance in writing the manuscript.
The contents of this manuscript represent the authors’ own understanding.

\acknowledgments
We express gratitude to the Bootstrability collaboration: Andrea Cavagli\`a, Nikolay Gromov and Michelangelo Preti, for numerous discussions on this topic and collaboration on related ones. 
AH was supported by the NKKP Advanced Grant No. 152467, funded by the Hungarian National Research, Development and Innovation Office (NKFIH). 
The work of JJ is supported by the European Union (ERC, FUNBOOTS, project number 101043588).
JJ expresses gratitude to the people of India for their continuing support towards the study of basic sciences.
The work of NS is funded by the German Research Foundation DFG – SFB 1624 – ``Higher structures, moduli spaces and integrability'' – 506632645. Part of the work of NS was supported by the European Research Council (ERC) under the European Union’s Horizon 2020 research and innovation program – 60 – (grant agreement No. 865075) EXACTC.

\appendix

\section{Spectral data for all states with $\Delta_0 \leq 4$}
\label{app:data}

\begin{sloppypar}
In this appendix we list all the states with $\Delta_0\leq4$ that we have studied: the 146 states of Type~I and the 42 doublets of Type~II, which hold the 230 long multiplets of section~\ref{sec:count}.
A doublet of Type~II takes one row, since its two multiplets have the same dimension.
A row is identified by its State ID ${}_{\Delta_0}[S;R_1R_2;T]_{\texttt{sol}}$; here $T$ is the twist, and $\texttt{sol}$ numbers first the states of Type~I and then the doublets of Type~II with the same quantum numbers.
To help with the identification we also give the 4D State ID~\eqref{eq:stateID4D} of the $\mathcal{N}=4$ SYM multiplet that the map~\eqref{eq:map4D} assigns to the state. We leave out its multiplicity label $\texttt{sol}^{(4\text{D})}$, which the map does not determine.
The other columns give the dimension at weak coupling to three loops and the data at strong coupling of section~\ref{sec:strong}.
For the two doublets of degenerating solutions with the quantum numbers $[0]^{(0,1)}$ and $\Delta_0=4$ the loop coefficients are those of~\eqref{eq:degDelta}, and the third one is given in appendix~\ref{app:exact}. These two doublets are not attached to a twist (section~\ref{sec:special}); we list one with $T=3$ and one with $T=4$.
\end{sloppypar}

{
\scriptsize
\setlength{\tabcolsep}{2.4pt}
\begin{xltabular}[c]{\textwidth}{C|C|C|C|C|C|C|C|C|C}
\caption{Spectral data of the 188 solutions with $\Delta_0\leq4$, in the notation of the text of this appendix. The first four columns are the State ID, the 4D State ID~\eqref{eq:stateID4D} without its multiplicity label, the Type and $\Delta_0$. The column Type reads I for a single state and II for a doublet of two multiplets with the same dimension. The columns $\gamma_1$, $\gamma_2$, $\gamma_3$ are the coefficients of $\Delta=\Delta_0+\gamma_1g^2+\gamma_2g^4+\gamma_3g^6+O(g^8)$: an exact expression where we have identified one and it is shorter than its decimal with ten significant digits, otherwise that decimal. $\Delta_\infty$ is the value at strong coupling found by the fit of section~\ref{sec:strong}, $c_1$ the coefficient of $1/\sqrt{\lambda}$ predicted there, and $c_1^{\text{fit}}$ the fitted one, to the digits the spread of the fit supports.}
\label{tab:allStates}\\
\text{State ID} & \text{4D State ID} & \text{Type} & \Delta_0 & \gamma_1 & \gamma_2 & \gamma_3 & \Delta_\infty & c_1 & c_1^{\text{fit}} \\
\midrule\midrule
\endfirsthead
\caption[]{(continued)}\\
\text{State ID} & \text{4D State ID} & \text{Type} & \Delta_0 & \gamma_1 & \gamma_2 & \gamma_3 & \Delta_\infty & c_1 & c_1^{\text{fit}} \\
\midrule\midrule
\endhead
{}_{1}[0;00;1]_{1} & {}_{3}[0\,0\,2\,2\,1\,1\,0\,0] & \text{I} & 1 & 4 & -16 & 6.779797824 & 2 & -5 & -5.000001 \\ \hline
{}_{2}[0;00;2]_{1} & {}_{5}[0\,0\,3\,3\,2\,2\,0\,0] & \text{I} & 2 & 5+\sqrt{5} & -18-8\sqrt{5} & 184.7148886 & 4 & -14 & -13.99998 \\ \hline
{}_{2}[0;00;2]_{2} & {}_{5}[0\,0\,3\,3\,2\,2\,0\,0] & \text{I} & 2 & 5-\sqrt{5} & -18+8\sqrt{5} & 53.30774892 & 4 & -14 & -14.0000 \\ \hline
{}_{2}[0;01;2]_{1} & {}_{5}[0\,0\,4\,4\,1\,1\,0\,0] & \text{I} & 2 & 6 & -24 & 168-4\pi^{2} & 4 & -12 & -12.00001 \\ \hline
{}_{2}[0;01;2]_{2} & {}_{5}[0\,0\,4\,4\,1\,1\,0\,0] & \text{I} & 2 & 2 & -4 & 16-4\pi^{2}/3 & 3 & -7 & -7.00000 \\ \hline
{}_{2}[2;00;1]_{1} & {}_{5}[0\,2\,2\,2\,1\,1\,2\,0] & \text{I} & 2 & 6 & -24 & 61.64811434 & 4 & -15 & -14.99998 \\ \hline
{}_{5/2}[1;10;2]_{1} & {}_{6}[0\,1\,4\,3\,2\,1\,1\,0] & \text{II} & 5/2 & 8 & -32 & 224-16\pi^{2}/3 & 11/2 & -45/2 & -22.4999 \\ \hline
{}_{3}[0;00;2]_{1} & {}_{7}[1\,1\,3\,3\,2\,2\,1\,1] & \text{I} & 3 & 5.639079157 & -0.9736903809 & -613.5833896 & 6 & -27 & -26.9999 \\ \hline
{}_{3}[0;00;2]_{2} & {}_{7}[1\,1\,3\,3\,2\,2\,1\,1] & \text{I} & 3 & 9.694254177 & -49.55829615 & 307.5967139 & 6 & -27 & -27.001 \\ \hline
{}_{3}[0;00;3]_{1} & {}_{7}[0\,0\,4\,4\,3\,3\,0\,0] & \text{I} & 3 & 9 & -69/2 & 215.9563846 & 7 & -35 & -34.9995 \\ \hline
{}_{3}[0;00;3]_{2} & {}_{7}[0\,0\,4\,4\,3\,3\,0\,0] & \text{I} & 3 & 5.103083705 & -25.92637581 & 649.8039632 & 6 & -27 & -27.000 \\ \hline
{}_{3}[0;00;3]_{3} & {}_{7}[0\,0\,4\,4\,3\,3\,0\,0] & \text{I} & 3 & 11.76490889 & -49.78879552 & 325.1403438 & 8 & -44 & -43.9995 \\ \hline
{}_{3}[0;00;3]_{4} & {}_{7}[0\,0\,4\,4\,3\,3\,0\,0] & \text{I} & 3 & 2.132007408 & -0.01210139299 & 1.455099213 & 6 & -27 & -27.00 \\ \hline
{}_{3}[0;01;3]_{1} & {}_{7}[0\,0\,5\,5\,2\,2\,0\,0] & \text{I} & 3 & 4 & -12 & 43.18105493 & 5 & -18 & -17.99994 \\ \hline
{}_{3}[0;01;3]_{2} & {}_{7}[0\,0\,5\,5\,2\,2\,0\,0] & \text{I} & 3 & 3.438447187 & -4.107371092 & 10.66169694 & 6 & -25 & -25.000 \\ \hline
{}_{3}[0;01;3]_{3} & {}_{7}[0\,0\,5\,5\,2\,2\,0\,0] & \text{I} & 3 & 7.561552813 & -31.39262891 & 195.2149514 & 6 & -25 & -24.9998 \\ \hline
{}_{3}[0;01;3]_{4} & {}_{7}[0\,0\,5\,5\,2\,2\,0\,0] & \text{I} & 3 & 1.857542640 & -0.7187653435 & -1.400070585 & 5 & -18 & -18.000 \\ \hline
{}_{3}[0;01;3]_{5} & {}_{7}[0\,0\,5\,5\,2\,2\,0\,0] & \text{I} & 3 & 10.65120517 & -48.35772381 & 322.0219373 & 7 & -33 & -32.9996 \\ \hline
{}_{3}[0;01;3]_{6} & {}_{7}[0\,0\,5\,5\,2\,2\,0\,0] & \text{I} & 3 & 8.491252189 & -28.92351084 & 139.5770233 & 7 & -33 & -33.000 \\ \hline
{}_{3}[0;02;3]_{1} & {}_{7}[0\,0\,6\,6\,1\,1\,0\,0] & \text{I} & 3 & 4 & -12 & 68-8\pi^{2}/3 & 5 & -15 & -15.0000 \\ \hline
{}_{3}[0;02;3]_{2} & {}_{7}[0\,0\,6\,6\,1\,1\,0\,0] & \text{I} & 3 & 4+2\sqrt{2} & -14-9\sqrt{2} & 170.6412373 & 6 & -22 & -22.0000 \\ \hline
{}_{3}[0;02;3]_{3} & {}_{7}[0\,0\,6\,6\,1\,1\,0\,0] & \text{I} & 3 & 4-2\sqrt{2} & -14+9\sqrt{2} & -0.9601823382 & 4 & -9 & -9.0000 \\ \hline
{}_{3}[0;20;3]_{1} & {}_{7}[0\,0\,6\,4\,3\,1\,0\,0] & \text{I} & 3 & 6+2\sqrt{3} & -20-10\sqrt{3} & 211.6372899 & 7 & -32 & -31.9997 \\ \hline
{}_{3}[0;20;3]_{2} & {}_{7}[0\,0\,6\,4\,3\,1\,0\,0] & \text{I} & 3 & 6-2\sqrt{3} & -20+10\sqrt{3} & -0.2751800678 & 5 & -17 & -16.9999 \\ \hline
{}_{3}[2;00;2]_{1} & {}_{7}[0\,2\,3\,3\,2\,2\,2\,0] & \text{I} & 3 & 9 & -447/10 & 270.8426560 & 6 & -28 & -28.001 \\ \hline
{}_{3}[2;00;2]_{2} & {}_{7}[0\,2\,3\,3\,2\,2\,2\,0] & \text{I} & 3 & 4 & -24/5 & 52.38554138 & 6 & -28 & -27.9998 \\ \hline
{}_{3}[2;00;2]_{3} & {}_{7}[0\,2\,3\,3\,2\,2\,2\,0] & \text{I} & 3 & 25/3 & -790/27 & 162.6365109 & 7 & -36 & -35.9996 \\ \hline
{}_{3}[2;00;2]_{4} & {}_{7}[0\,2\,3\,3\,2\,2\,2\,0] & \text{II} & 3 & 10 & -42 & 238.3689523 & 7 & -36 & -35.9999 \\ \hline
{}_{3}[2;01;2]_{1} & {}_{7}[0\,2\,4\,4\,1\,1\,2\,0] & \text{I} & 3 & 7 & -27 & 150.4165165 & 6 & -26 & -25.9998 \\ \hline
{}_{3}[2;01;2]_{2} & {}_{7}[0\,2\,4\,4\,1\,1\,2\,0] & \text{I} & 3 & 9.701562119 & -39.21876715 & 222.1619132 & 7 & -34 & -33.9996 \\ \hline
{}_{3}[2;01;2]_{3} & {}_{7}[0\,2\,4\,4\,1\,1\,2\,0] & \text{I} & 3 & 3.298437881 & -7.281232847 & 13.31605381 & 5 & -19 & -18.9999 \\ \hline
{}_{3}[4;00;1]_{1} & {}_{7}[0\,4\,2\,2\,1\,1\,4\,0] & \text{I} & 3 & 22/3 & -790/27 & 103.5476392 & 6 & -30 & -30.000 \\ \hline
{}_{7/2}[1;10;3]_{1} & {}_{8}[0\,1\,5\,4\,3\,2\,1\,0] & \text{II} & 7/2 & 10.81978844 & -42.97218878 & 248.7005177 & 17/2 & -48 & -47.9992 \\ \hline
{}_{7/2}[1;10;3]_{2} & {}_{8}[0\,1\,5\,4\,3\,2\,1\,0] & \text{II} & 7/2 & 4.039736140 & -6.997303205 & 12.04043575 & 13/2 & -30 & -29.9998 \\ \hline
{}_{7/2}[1;10;3]_{3} & {}_{8}[0\,1\,5\,4\,3\,2\,1\,0] & \text{II} & 7/2 & 12.79128785 & -52.12911240 & 319.9598380 & 19/2 & -117/2 & -58.498 \\ \hline
{}_{7/2}[1;10;3]_{4} & {}_{8}[0\,1\,5\,4\,3\,2\,1\,0] & \text{II} & 7/2 & 8.208712153 & -29.87088760 & 159.3223854 & 15/2 & -77/2 & -38.4995 \\ \hline
{}_{7/2}[1;10;3]_{5} & {}_{8}[0\,1\,5\,4\,3\,2\,1\,0] & \text{II} & 7/2 & 9.791287847 & -42.38436126 & 256.8639613 & 15/2 & -77/2 & -38.501 \\ \hline
{}_{7/2}[1;10;3]_{6} & {}_{8}[0\,1\,5\,4\,3\,2\,1\,0] & \text{II} & 7/2 & 8.965111618 & -29.59101465 & 166.2741705 & 17/2 & -48 & -47.999 \\ \hline
{}_{7/2}[1;10;3]_{7} & {}_{8}[0\,1\,5\,4\,3\,2\,1\,0] & \text{II} & 7/2 & 5.208712153 & -11.61563874 & 44.99080421 & 15/2 & -77/2 & -38.499 \\ \hline
{}_{7/2}[1;10;3]_{8} & {}_{8}[0\,1\,5\,4\,3\,2\,1\,0] & \text{II} & 7/2 & 12.17536380 & -55.43949337 & 374.3610737 & 17/2 & -48 & -48.000 \\ \hline
{}_{7/2}[1;11;3]_{1} & {}_{8}[0\,1\,6\,5\,2\,1\,1\,0] & \text{II} & 7/2 & 10.82842712 & -43.14213562 & 255.7018647 & 17/2 & -91/2 & -45.499 \\ \hline
{}_{7/2}[1;11;3]_{2} & {}_{8}[0\,1\,6\,5\,2\,1\,1\,0] & \text{II} & 7/2 & 8 & -30 & 212-8\pi^{2}/3 & 15/2 & -36 & -36.000 \\ \hline
{}_{7/2}[1;11;3]_{3} & {}_{8}[0\,1\,6\,5\,2\,1\,1\,0] & \text{II} & 7/2 & 5.171572875 & -14.85786438 & 53.34130010 & 13/2 & -55/2 & -27.4998 \\ \hline
{}_{7/2}[3;10;2]_{1} & {}_{8}[0\,3\,4\,3\,2\,1\,3\,0] & \text{II} & 7/2 & 9 & -36 & 199.5921758 & 15/2 & -40 & -40.000 \\ \hline
{}_{7/2}[3;10;2]_{2} & {}_{8}[0\,3\,4\,3\,2\,1\,3\,0] & \text{II} & 7/2 & 11 & -89/2 & 257.8023077 & 17/2 & -99/2 & -49.499 \\ \hline
{}_{4}[0;00;2]_{1} & {}_{9}[2\,2\,3\,3\,2\,2\,2\,2] & \text{I} & 4 & 11.59133510 & -57.67232845 & 355.0262717 & 8 & -44 & -44.01 \\ \hline
{}_{4}[0;00;2]_{2} & {}_{9}[2\,2\,3\,3\,2\,2\,2\,2] & \text{I} & 4 & 8.359231442 & -34.27009128 & 158.8740751 & 8 & -44 & -44.001 \\ \hline
{}_{4}[0;00;2]_{3} & {}_{9}[2\,2\,3\,3\,2\,2\,2\,2] & \text{I} & 4 & 4.382766792 & -0.8919146055 & 54.07960653 & 8 & -44 & -43.999 \\ \hline
{}_{4}[0;00;3]_{1} & {}_{9}[1\,1\,4\,4\,3\,3\,1\,1] & \text{I} & 4 & 9-2\sqrt{3}/3 & -19.48822898 & -5.462997323 & 9 & -54 & -53.999 \\ \hline
{}_{4}[0;00;3]_{2} & {}_{9}[1\,1\,4\,4\,3\,3\,1\,1] & \text{I} & 4 & 9+2\sqrt{3}/3 & -39.22894273 & 250.1262053 & 9 & -54 & -54.00 \\ \hline
{}_{4}[0;00;3]_{3} & {}_{9}[1\,1\,4\,4\,3\,3\,1\,1] & \text{I} & 4 & 3.584911649 & -11.64643518 & 347.0021599 & 8 & -44 & -44.00 \\ \hline
{}_{4}[0;00;3]_{4} & {}_{9}[1\,1\,4\,4\,3\,3\,1\,1] & \text{I} & 4 & 13.16488027 & -57.26657857 & 365.4072971 & 10 & -65 & -65.00 \\ \hline
{}_{4}[0;00;3]_{5} & {}_{9}[1\,1\,4\,4\,3\,3\,1\,1] & \text{I} & 4 & 6.646502099 & -24.35428569 & 162.2652301 & 8 & -44 & -44.004 \\ \hline
{}_{4}[0;00;3]_{6} & {}_{9}[1\,1\,4\,4\,3\,3\,1\,1] & \text{I} & 4 & 13.27037265 & -62.11688474 & 465.7007250 & 10 & -65 & -65.00 \\ \hline
{}_{4}[0;00;3]_{7} & {}_{9}[1\,1\,4\,4\,3\,3\,1\,1] & \text{II} & 4 & 11 & -41 & 282-31\pi^{2}/6 & 10 & -65 & -64.998 \\ \hline
{}_{4}[0;00;3]_{8} & {}_{9}[1\,1\,4\,4\,3\,3\,1\,1] & \text{II} & 4 & 10.43844719 & -42.00286984 & 243.5443137 & 9 & -54 & -54.000 \\ \hline
{}_{4}[0;00;3]_{9} & {}_{9}[1\,1\,4\,4\,3\,3\,1\,1] & \text{II} & 4 & 14.56155281 & -62.49713016 & 404.7052357 & 11 & -77 & -77.01 \\ \hline
{}_{4}[0;00;4]_{1} & {}_{9}[0\,0\,5\,5\,4\,4\,0\,0] & \text{I} & 4 & 9+\sqrt{5} & -38.01888861 & 236.7382283 & 11 & -77 & -76.996 \\ \hline
{}_{4}[0;00;4]_{2} & {}_{9}[0\,0\,5\,5\,4\,4\,0\,0] & \text{I} & 4 & 9-\sqrt{5} & -26.20838411 & 230.4992087 & 9 & -54 & -54.00 \\ \hline
{}_{4}[0;00;4]_{3} & {}_{9}[0\,0\,5\,5\,4\,4\,0\,0] & \text{I} & 4 & 16.18946677 & -71.47800321 & 495.0301704 & 12 & -90 & -89.996 \\ \hline
{}_{4}[0;00;4]_{4} & {}_{9}[0\,0\,5\,5\,4\,4\,0\,0] & \text{I} & 4 & 11.58974611 & -41.26020900 & 192.5611687 & 10 & -65 & -64.999 \\ \hline
{}_{4}[0;00;4]_{5} & {}_{9}[0\,0\,5\,5\,4\,4\,0\,0] & \text{I} & 4 & 8.395777004 & -25.39599086 & 123.5276396 & 10 & -65 & -65.00 \\ \hline
{}_{4}[0;00;4]_{6} & {}_{9}[0\,0\,5\,5\,4\,4\,0\,0] & \text{I} & 4 & 4.768112055 & -5.330907578 & -0.6498385539 & 8 & -44 & -43.999 \\ \hline
{}_{4}[0;00;4]_{7} & {}_{9}[0\,0\,5\,5\,4\,4\,0\,0] & \text{I} & 4 & 14.26986380 & -55.89472741 & 367.8889705 & 12 & -90 & -89.994 \\ \hline
{}_{4}[0;00;4]_{8} & {}_{9}[0\,0\,5\,5\,4\,4\,0\,0] & \text{I} & 4 & 3.820779809 & 3.397025463 & -347.5360464 & 8 & -44 & -43.999 \\ \hline
{}_{4}[0;00;4]_{9} & {}_{9}[0\,0\,5\,5\,4\,4\,0\,0] & \text{I} & 4 & 9.224667489 & -31.31987632 & 221.7625557 & 10 & -65 & -65.00 \\ \hline
{}_{4}[0;00;4]_{10} & {}_{9}[0\,0\,5\,5\,4\,4\,0\,0] & \text{I} & 4 & 1.741586959 & -0.01731108716 & 0.6172150871 & 8 & -44 & -44.0 \\ \hline
{}_{4}[0;01;3]_{1} & {}_{9}[1\,1\,5\,5\,2\,2\,1\,1] & \text{I} & 4 & 9 & -537/14 & 252.7741689 & 8 & -42 & -42.003 \\ \hline
{}_{4}[0;01;3]_{2} & {}_{9}[1\,1\,5\,5\,2\,2\,1\,1] & \text{I} & 4 & 7.443891596 & -25.53145121 & 115.4092928 & 8 & -42 & -41.9995 \\ \hline
{}_{4}[0;01;3]_{3} & {}_{9}[1\,1\,5\,5\,2\,2\,1\,1] & \text{I} & 4 & 14.09593228 & -64.62567772 & 422.0003134 & 10 & -63 & -63.002 \\ \hline
{}_{4}[0;01;3]_{4} & {}_{9}[1\,1\,5\,5\,2\,2\,1\,1] & \text{I} & 4 & 4.460176123 & -9.065093296 & 179.5443243 & 8 & -42 & -41.998 \\ \hline
{}_{4}[0;01;3]_{5} & {}_{9}[1\,1\,5\,5\,2\,2\,1\,1] & \text{I} & 4 & 8.852156101 & -25.30847576 & 40.49899074 & 9 & -52 & -51.999 \\ \hline
{}_{4}[0;01;3]_{6} & {}_{9}[1\,1\,5\,5\,2\,2\,1\,1] & \text{I} & 4 & 11.88148788 & -53.72286337 & 356.7446229 & 9 & -52 & -52.00 \\ \hline
{}_{4}[0;01;3]_{7} & {}_{9}[1\,1\,5\,5\,2\,2\,1\,1] & \text{I} & 4 & 9.707757064 & -34.34352084 & 160.5138457 & 9 & -52 & -52.001 \\ \hline
{}_{4}[0;01;3]_{8} & {}_{9}[1\,1\,5\,5\,2\,2\,1\,1] & \text{I} & 4 & 5.861775010 & -21.34800307 & 107.8725423 & 7 & -33 & -33.002 \\ \hline
{}_{4}[0;01;3]_{9} & {}_{9}[1\,1\,5\,5\,2\,2\,1\,1] & \text{I} & 4 & 3.363490612 & 0.8884403754 & -319.0223105 & 7 & -33 & -32.9996 \\ \hline
{}_{4}[0;01;3]_{10} & {}_{9}[1\,1\,5\,5\,2\,2\,1\,1] & \text{II} & 4 & 12 & -48 & 340-16\pi^{2}/3 & 10 & -63 & -62.998 \\ \hline
{}_{4}[0;01;4]_{1} & {}_{9}[0\,0\,6\,6\,3\,3\,0\,0] & \text{I} & 4 & 10.35432030 & -37.83745651 & 242.1477770 & 10 & -63 & -62.998 \\ \hline
{}_{4}[0;01;4]_{2} & {}_{9}[0\,0\,6\,6\,3\,3\,0\,0] & \text{I} & 4 & 15.36180310 & -65.01507741 & 453.9417575 & 12 & -88 & -87.994 \\ \hline
{}_{4}[0;01;4]_{3} & {}_{9}[0\,0\,6\,6\,3\,3\,0\,0] & \text{I} & 4 & 4.551407569 & -2.018992702 & -174.5938370 & 8 & -42 & -41.999 \\ \hline
{}_{4}[0;01;4]_{4} & {}_{9}[0\,0\,6\,6\,3\,3\,0\,0] & \text{I} & 4 & 10.19994897 & -35.92162155 & 240.0862821 & 10 & -63 & -62.996 \\ \hline
{}_{4}[0;01;4]_{5} & {}_{9}[0\,0\,6\,6\,3\,3\,0\,0] & \text{I} & 4 & 6.219744944 & -20.60378036 & 117.8252114 & 8 & -42 & -41.999 \\ \hline
{}_{4}[0;01;4]_{6} & {}_{9}[0\,0\,6\,6\,3\,3\,0\,0] & \text{I} & 4 & 2.387280707 & -1.078902737 & 1.376890331 & 8 & -42 & -42.0 \\ \hline
{}_{4}[0;01;4]_{7} & {}_{9}[0\,0\,6\,6\,3\,3\,0\,0] & \text{I} & 4 & 8.925494417 & -27.66702588 & 166.5922276 & 10 & -63 & -63.00 \\ \hline
{}_{4}[0;01;4]_{8} & {}_{9}[0\,0\,6\,6\,3\,3\,0\,0] & \text{I} & 4 & 8.228735905 & -27.48472467 & 142.2315223 & 9 & -52 & -51.999 \\ \hline
{}_{4}[0;01;4]_{9} & {}_{9}[0\,0\,6\,6\,3\,3\,0\,0] & \text{I} & 4 & 13.05922678 & -51.97993385 & 339.9940075 & 11 & -75 & -74.997 \\ \hline
{}_{4}[0;01;4]_{10} & {}_{9}[0\,0\,6\,6\,3\,3\,0\,0] & \text{I} & 4 & 7.579542021 & -29.01363137 & 225.3578489 & 9 & -52 & -51.998 \\ \hline
{}_{4}[0;01;4]_{11} & {}_{9}[0\,0\,6\,6\,3\,3\,0\,0] & \text{I} & 4 & 3.234520596 & -10.13742696 & 324.3294953 & 7 & -33 & -32.999 \\ \hline
{}_{4}[0;01;4]_{12} & {}_{9}[0\,0\,6\,6\,3\,3\,0\,0] & \text{I} & 4 & 13.78284970 & -56.54498280 & 366.8424957 & 11 & -75 & -74.995 \\ \hline
{}_{4}[0;01;4]_{13} & {}_{9}[0\,0\,6\,6\,3\,3\,0\,0] & \text{I} & 4 & 8.684720638 & -31.58729607 & 212.3355157 & 9 & -52 & -51.998 \\ \hline
{}_{4}[0;01;4]_{14} & {}_{9}[0\,0\,6\,6\,3\,3\,0\,0] & \text{I} & 4 & 5.817123655 & -13.67361619 & 48.59078526 & 9 & -52 & -52.00 \\ \hline
{}_{4}[0;01;4]_{15} & {}_{9}[0\,0\,6\,6\,3\,3\,0\,0] & \text{I} & 4 & 1.613280709 & -0.2254469051 & -0.02737313687 & 7 & -33 & -33.00 \\ \hline
{}_{4}[0;01;4]_{16} & {}_{9}[0\,0\,6\,6\,3\,3\,0\,0] & \text{II} & 4 & 12 & -48 & 340-16\pi^{2}/3 & 10 & -63 & -62.998 \\ \hline
{}_{4}[0;02;4]_{1} & {}_{9}[0\,0\,7\,7\,2\,2\,0\,0] & \text{I} & 4 & 6 & -33/2 & 62.59952013 & 8 & -39 & -38.999 \\ \hline
{}_{4}[0;02;4]_{2} & {}_{9}[0\,0\,7\,7\,2\,2\,0\,0] & \text{I} & 4 & 8.285110287 & -28.85958191 & 183.0416159 & 9 & -49 & -48.999 \\ \hline
{}_{4}[0;02;4]_{3} & {}_{9}[0\,0\,7\,7\,2\,2\,0\,0] & \text{I} & 4 & 5.187053219 & -16.75323668 & 74.90789642 & 7 & -30 & -29.9996 \\ \hline
{}_{4}[0;02;4]_{4} & {}_{9}[0\,0\,7\,7\,2\,2\,0\,0] & \text{I} & 4 & 9.867949520 & -40.15228694 & 271.2341560 & 9 & -49 & -48.998 \\ \hline
{}_{4}[0;02;4]_{5} & {}_{9}[0\,0\,7\,7\,2\,2\,0\,0] & \text{I} & 4 & 2.659886975 & -2.734894470 & 2.944628299 & 7 & -30 & -30.00 \\ \hline
{}_{4}[0;02;4]_{6} & {}_{9}[0\,0\,7\,7\,2\,2\,0\,0] & \text{I} & 4 & 3.617091590 & -3.459873387 & 3.510967202 & 8 & -39 & -38.99 \\ \hline
{}_{4}[0;02;4]_{7} & {}_{9}[0\,0\,7\,7\,2\,2\,0\,0] & \text{I} & 4 & 12.41337205 & -52.74044560 & 360.1124972 & 10 & -60 & -59.997 \\ \hline
{}_{4}[0;02;4]_{8} & {}_{9}[0\,0\,7\,7\,2\,2\,0\,0] & \text{I} & 4 & 7.551864944 & -28.38434589 & 156.8144686 & 8 & -39 & -38.999 \\ \hline
{}_{4}[0;02;4]_{9} & {}_{9}[0\,0\,7\,7\,2\,2\,0\,0] & \text{I} & 4 & 10.97558921 & -38.66165666 & 197.7453399 & 10 & -60 & -59.997 \\ \hline
{}_{4}[0;02;4]_{10} & {}_{9}[0\,0\,7\,7\,2\,2\,0\,0] & \text{I} & 4 & 7.735092832 & -30.20300174 & 200.7709946 & 8 & -39 & -38.999 \\ \hline
{}_{4}[0;02;4]_{11} & {}_{9}[0\,0\,7\,7\,2\,2\,0\,0] & \text{I} & 4 & 2.413884610 & -4.105904476 & 5.505100552 & 6 & -22 & -21.9997 \\ \hline
{}_{4}[0;02;4]_{12} & {}_{9}[0\,0\,7\,7\,2\,2\,0\,0] & \text{I} & 4 & 1.293104755 & -0.4447722475 & -0.7063718134 & 6 & -22 & -22.000 \\ \hline
{}_{4}[0;03;4]_{1} & {}_{9}[0\,0\,8\,8\,1\,1\,0\,0] & \text{I} & 4 & 3+\sqrt{5} & -9-19\sqrt{5}/5 & 84.36206790 & 7 & -26 & -26.0000 \\ \hline
{}_{4}[0;03;4]_{2} & {}_{9}[0\,0\,8\,8\,1\,1\,0\,0] & \text{I} & 4 & 3-\sqrt{5} & -9+19\sqrt{5}/5 & -0.6810129742 & 5 & -11 & -11.0001 \\ \hline
{}_{4}[0;03;4]_{3} & {}_{9}[0\,0\,8\,8\,1\,1\,0\,0] & \text{I} & 4 & 5+\sqrt{5} & -17-5\sqrt{5} & 196.4137417 & 8 & -35 & -35.000 \\ \hline
{}_{4}[0;03;4]_{4} & {}_{9}[0\,0\,8\,8\,1\,1\,0\,0] & \text{I} & 4 & 5-\sqrt{5} & -17+5\sqrt{5} & 11.26731320 & 6 & -18 & -17.9999 \\ \hline
{}_{4}[0;20;4]_{1} & {}_{9}[0\,0\,7\,5\,4\,2\,0\,0] & \text{I} & 4 & 8+\sqrt{2} & -29.66941738 & 172.5907027 & 10 & -62 & -61.997 \\ \hline
{}_{4}[0;20;4]_{2} & {}_{9}[0\,0\,7\,5\,4\,2\,0\,0] & \text{I} & 4 & 8-\sqrt{2} & -20.83058262 & 98.85653898 & 8 & -41 & -40.9993 \\ \hline
{}_{4}[0;20;4]_{3} & {}_{9}[0\,0\,7\,5\,4\,2\,0\,0] & \text{I} & 4 & 9+\sqrt{29} & -61.89958849 & 416.1865943 & 11 & -74 & -73.995 \\ \hline
{}_{4}[0;20;4]_{4} & {}_{9}[0\,0\,7\,5\,4\,2\,0\,0] & \text{I} & 4 & 9-\sqrt{29} & -5.369642276 & 8.211101421 & 7 & -32 & -31.9994 \\ \hline
{}_{4}[0;20;4]_{5} & {}_{9}[0\,0\,7\,5\,4\,2\,0\,0] & \text{I} & 4 & 1.939356306 & -0.7138533171 & 0.04872959843 & 7 & -32 & -32.00 \\ \hline
{}_{4}[0;20;4]_{6} & {}_{9}[0\,0\,7\,5\,4\,2\,0\,0] & \text{I} & 4 & 6.269263759 & -15.46474377 & 56.86409847 & 9 & -51 & -51.00 \\ \hline
{}_{4}[0;20;4]_{7} & {}_{9}[0\,0\,7\,5\,4\,2\,0\,0] & \text{I} & 4 & 9.158849020 & -33.55047653 & 213.7468251 & 9 & -51 & -50.998 \\ \hline
{}_{4}[0;20;4]_{8} & {}_{9}[0\,0\,7\,5\,4\,2\,0\,0] & \text{I} & 4 & 10.63253092 & -43.50169561 & 260.6141125 & 9 & -51 & -51.000 \\ \hline
{}_{4}[0;20;4]_{9} & {}_{9}[0\,0\,7\,5\,4\,2\,0\,0] & \text{II} & 4 & 12.60555128 & -53.24655716 & 338.1536585 & 10 & -62 & -61.998 \\ \hline
{}_{4}[0;20;4]_{10} & {}_{9}[0\,0\,7\,5\,4\,2\,0\,0] & \text{II} & 4 & 13.23606798 & -51.28591270 & 305.3627502 & 11 & -74 & -73.996 \\ \hline
{}_{4}[0;20;4]_{11} & {}_{9}[0\,0\,7\,5\,4\,2\,0\,0] & \text{II} & 4 & 5.394448725 & -12.75344284 & 40.88950634 & 8 & -41 & -40.999 \\ \hline
{}_{4}[0;20;4]_{12} & {}_{9}[0\,0\,7\,5\,4\,2\,0\,0] & \text{II} & 4 & 8.763932023 & -30.71408730 & 181.6804146 & 9 & -51 & -50.999 \\ \hline
{}_{4}[0;21;4]_{1} & {}_{9}[0\,0\,8\,6\,3\,1\,0\,0] & \text{I} & 4 & 6+2\sqrt{2} & -18-10\sqrt{2} & 204.4298195 & 9 & -48 & -47.999 \\ \hline
{}_{4}[0;21;4]_{2} & {}_{9}[0\,0\,8\,6\,3\,1\,0\,0] & \text{I} & 4 & 6-2\sqrt{2} & -18+10\sqrt{2} & 5.251235429 & 7 & -29 & -29.000 \\ \hline
{}_{4}[0;21;4]_{3} & {}_{9}[0\,0\,8\,6\,3\,1\,0\,0] & \text{I} & 4 & 1.645180638 & -1.139421211 & -0.5809753812 & 6 & -21 & -21.000 \\ \hline
{}_{4}[0;21;4]_{4} & {}_{9}[0\,0\,8\,6\,3\,1\,0\,0] & \text{I} & 4 & 6.643274349 & -20.70040034 & 90.75562123 & 8 & -38 & -37.999 \\ \hline
{}_{4}[0;21;4]_{5} & {}_{9}[0\,0\,8\,6\,3\,1\,0\,0] & \text{I} & 4 & 11.71154501 & -46.16017844 & 282.8685189 & 10 & -59 & -58.997 \\ \hline
{}_{4}[2;00;2]_{1} & {}_{9}[1\,3\,3\,3\,2\,2\,3\,1] & \text{I} & 4 & 11.17359910 & -55.88179357 & 353.0161139 & 8 & -45 & -45.01 \\ \hline
{}_{4}[2;00;2]_{2} & {}_{9}[1\,3\,3\,3\,2\,2\,3\,1] & \text{I} & 4 & 7.159734237 & -16.72060294 & -108.3120509 & 8 & -45 & -45.001 \\ \hline
{}_{4}[2;00;2]_{3} & {}_{9}[1\,3\,3\,3\,2\,2\,3\,1] & \text{II} & 4 & 9.612574113 & -39.43367652 & 374.2608975 & 9 & -55 & -55.001 \\ \hline
{}_{4}[2;00;2]_{4} & {}_{9}[1\,3\,3\,3\,2\,2\,3\,1] & \text{II} & 4 & 11.72075922 & -52.15891607 & 321.0106610 & 9 & -55 & -55.01 \\ \hline
{}_{4}[2;00;3]_{1} & {}_{9}[0\,2\,4\,4\,3\,3\,2\,0] & \text{I} & 4 & 9.840265763 & -37.52041476 & 239.1374903 & 9 & -55 & -55.00 \\ \hline
{}_{4}[2;00;3]_{2} & {}_{9}[0\,2\,4\,4\,3\,3\,2\,0] & \text{I} & 4 & 5.826400904 & -14.12773339 & 57.65531013 & 9 & -55 & -55.00 \\ \hline
{}_{4}[2;00;3]_{3} & {}_{9}[0\,2\,4\,4\,3\,3\,2\,0] & \text{I} & 4 & 8.908255521 & -28.38722321 & 173.7011230 & 10 & -66 & -65.996 \\ \hline
{}_{4}[2;00;3]_{4} & {}_{9}[0\,2\,4\,4\,3\,3\,2\,0] & \text{I} & 4 & 12.89218588 & -57.85781603 & 411.7844363 & 10 & -66 & -66.003 \\ \hline
{}_{4}[2;00;3]_{5} & {}_{9}[0\,2\,4\,4\,3\,3\,2\,0] & \text{I} & 4 & 6.199558600 & -23.57849017 & 230.1858392 & 8 & -45 & -45.003 \\ \hline
{}_{4}[2;00;3]_{6} & {}_{9}[0\,2\,4\,4\,3\,3\,2\,0] & \text{I} & 4 & 15.29806699 & -62.01236470 & 384.0575550 & 12 & -91 & -90.995 \\ \hline
{}_{4}[2;00;3]_{7} & {}_{9}[0\,2\,4\,4\,3\,3\,2\,0] & \text{I} & 4 & 11.42928703 & -42.73962633 & 236.9240189 & 10 & -66 & -65.998 \\ \hline
{}_{4}[2;00;3]_{8} & {}_{9}[0\,2\,4\,4\,3\,3\,2\,0] & \text{I} & 4 & 4.574779621 & -5.100363965 & -2.336008789 & 8 & -45 & -44.9994 \\ \hline
{}_{4}[2;00;3]_{9} & {}_{9}[0\,2\,4\,4\,3\,3\,2\,0] & \text{I} & 4 & 12.75813025 & -55.80056766 & 372.6518171 & 10 & -66 & -66.00 \\ \hline
{}_{4}[2;00;3]_{10} & {}_{9}[0\,2\,4\,4\,3\,3\,2\,0] & \text{I} & 4 & 2.939736113 & -1.735966235 & 3.196964915 & 8 & -45 & -45.00 \\ \hline
{}_{4}[2;00;3]_{11} & {}_{9}[0\,2\,4\,4\,3\,3\,2\,0] & \text{II} & 4 & 9.719300907 & -33.11988599 & 25.52291094 & 9 & -55 & -55.000 \\ \hline
{}_{4}[2;00;3]_{12} & {}_{9}[0\,2\,4\,4\,3\,3\,2\,0] & \text{II} & 4 & 14.17505402 & -60.20542127 & 391.8823024 & 11 & -78 & -78.00 \\ \hline
{}_{4}[2;00;3]_{13} & {}_{9}[0\,2\,4\,4\,3\,3\,2\,0] & \text{II} & 4 & 13.25317811 & -52.16401095 & 317.1345404 & 11 & -78 & -78.00 \\ \hline
{}_{4}[2;00;3]_{14} & {}_{9}[0\,2\,4\,4\,3\,3\,2\,0] & \text{II} & 4 & 10.26794919 & -34.96058084 & 204.7538819 & 10 & -66 & -65.998 \\ \hline
{}_{4}[2;00;3]_{15} & {}_{9}[0\,2\,4\,4\,3\,3\,2\,0] & \text{II} & 4 & 6.852466969 & -18.51068179 & 83.39789455 & 9 & -55 & -54.999 \\ \hline
{}_{4}[2;00;3]_{16} & {}_{9}[0\,2\,4\,4\,3\,3\,2\,0] & \text{II} & 4 & 13.73205081 & -63.53941916 & 438.3798103 & 10 & -66 & -66.01 \\ \hline
{}_{4}[2;01;3]_{1} & {}_{9}[0\,2\,5\,5\,2\,2\,2\,0] & \text{I} & 4 & 13.60417080 & -62.50896731 & 431.4771004 & 10 & -64 & -64.002 \\ \hline
{}_{4}[2;01;3]_{2} & {}_{9}[0\,2\,5\,5\,2\,2\,2\,0] & \text{I} & 4 & 9.786723602 & -32.33911024 & 190.3650416 & 10 & -64 & -63.996 \\ \hline
{}_{4}[2;01;3]_{3} & {}_{9}[0\,2\,5\,5\,2\,2\,2\,0] & \text{I} & 4 & 4.088936412 & -4.855340032 & 9.016294488 & 8 & -43 & -42.998 \\ \hline
{}_{4}[2;01;3]_{4} & {}_{9}[0\,2\,5\,5\,2\,2\,2\,0] & \text{I} & 4 & 8.605337066 & -35.71975321 & 231.3866867 & 8 & -43 & -43.002 \\ \hline
{}_{4}[2;01;3]_{5} & {}_{9}[0\,2\,5\,5\,2\,2\,2\,0] & \text{I} & 4 & 5.581498784 & -14.66942181 & 53.77153067 & 8 & -43 & -42.999 \\ \hline
{}_{4}[2;01;3]_{6} & {}_{9}[0\,2\,5\,5\,2\,2\,2\,0] & \text{I} & 4 & 6.612415013 & -17.24596182 & 74.08421521 & 9 & -53 & -52.998 \\ \hline
{}_{4}[2;01;3]_{7} & {}_{9}[0\,2\,5\,5\,2\,2\,2\,0] & \text{I} & 4 & 11.51902574 & -51.81872092 & 349.9373258 & 9 & -53 & -53.003 \\ \hline
{}_{4}[2;01;3]_{8} & {}_{9}[0\,2\,5\,5\,2\,2\,2\,0] & \text{I} & 4 & 13.16186036 & -50.85418272 & 301.6956984 & 11 & -76 & -75.996 \\ \hline
{}_{4}[2;01;3]_{9} & {}_{9}[0\,2\,5\,5\,2\,2\,2\,0] & \text{I} & 4 & 9.340692720 & -32.12545230 & 154.1909752 & 9 & -53 & -53.000 \\ \hline
{}_{4}[2;01;3]_{10} & {}_{9}[0\,2\,5\,5\,2\,2\,2\,0] & \text{I} & 4 & 5.334800826 & -17.56230146 & 79.21762596 & 7 & -34 & -34.001 \\ \hline
{}_{4}[2;01;3]_{11} & {}_{9}[0\,2\,5\,5\,2\,2\,2\,0] & \text{I} & 4 & 8.355883716 & -29.24687106 & 180.8170443 & 9 & -53 & -52.998 \\ \hline
{}_{4}[2;01;3]_{12} & {}_{9}[0\,2\,5\,5\,2\,2\,2\,0] & \text{I} & 4 & 2.675321621 & -2.257620843 & 0.8936716659 & 7 & -34 & -33.999 \\ \hline
{}_{4}[2;01;3]_{13} & {}_{9}[0\,2\,5\,5\,2\,2\,2\,0] & \text{II} & 4 & 11.44948974 & -43.67253376 & 248.9789648 & 10 & -64 & -63.998 \\ \hline
{}_{4}[2;01;3]_{14} & {}_{9}[0\,2\,5\,5\,2\,2\,2\,0] & \text{II} & 4 & 10.63667176 & -43.67461663 & 257.7805844 & 9 & -53 & -53.000 \\ \hline
{}_{4}[2;01;3]_{15} & {}_{9}[0\,2\,5\,5\,2\,2\,2\,0] & \text{II} & 4 & 14.12488542 & -58.78841608 & 371.6491887 & 11 & -76 & -75.998 \\ \hline
{}_{4}[2;01;3]_{16} & {}_{9}[0\,2\,5\,5\,2\,2\,2\,0] & \text{II} & 4 & 12.00000000 & -48.33333333 & 297.7486007 & 10 & -64 & -63.999 \\ \hline
{}_{4}[2;01;3]_{17} & {}_{9}[0\,2\,5\,5\,2\,2\,2\,0] & \text{II} & 4 & 9.238442818 & -34.53696729 & 213.6058971 & 9 & -53 & -53.000 \\ \hline
{}_{4}[2;01;3]_{18} & {}_{9}[0\,2\,5\,5\,2\,2\,2\,0] & \text{II} & 4 & 6.550510257 & -19.99413291 & 82.38784099 & 8 & -43 & -43.000 \\ \hline
{}_{4}[2;02;3]_{1} & {}_{9}[0\,2\,6\,6\,1\,1\,2\,0] & \text{I} & 4 & 7+\sqrt{5} & -34.64771610 & 215.3215646 & 9 & -50 & -49.998 \\ \hline
{}_{4}[2;02;3]_{2} & {}_{9}[0\,2\,6\,6\,1\,1\,2\,0] & \text{I} & 4 & 7-\sqrt{5} & -13.85228390 & 51.62567716 & 7 & -31 & -30.9996 \\ \hline
{}_{4}[2;02;3]_{3} & {}_{9}[0\,2\,6\,6\,1\,1\,2\,0] & \text{I} & 4 & 11.79962209 & -46.82085534 & 288.6757930 & 10 & -61 & -60.997 \\ \hline
{}_{4}[2;02;3]_{4} & {}_{9}[0\,2\,6\,6\,1\,1\,2\,0] & \text{I} & 4 & 6.719738077 & -20.82935825 & 86.00691584 & 8 & -40 & -39.999 \\ \hline
{}_{4}[2;02;3]_{5} & {}_{9}[0\,2\,6\,6\,1\,1\,2\,0] & \text{I} & 4 & 7.448896376 & -28.31467375 & 181.7454053 & 8 & -40 & -39.999 \\ \hline
{}_{4}[2;02;3]_{6} & {}_{9}[0\,2\,6\,6\,1\,1\,2\,0] & \text{I} & 4 & 2.031743456 & -2.535112658 & 0.3812374463 & 6 & -23 & -22.9998 \\ \hline
{}_{4}[2;20;3]_{1} & {}_{9}[0\,2\,6\,4\,3\,1\,2\,0] & \text{I} & 4 & 6 & -33/2 & 735/8-3\pi^{2} & 8 & -42 & -41.999 \\ \hline
{}_{4}[2;20;3]_{2} & {}_{9}[0\,2\,6\,4\,3\,1\,2\,0] & \text{I} & 4 & 3.283048043 & -3.892923546 & 2.118186325 & 7 & -33 & -32.9996 \\ \hline
{}_{4}[2;20;3]_{3} & {}_{9}[0\,2\,6\,4\,3\,1\,2\,0] & \text{I} & 4 & 10.27000706 & -40.72366662 & 236.7690366 & 9 & -52 & -51.999 \\ \hline
{}_{4}[2;20;3]_{4} & {}_{9}[0\,2\,6\,4\,3\,1\,2\,0] & \text{I} & 4 & 13.65409819 & -54.58004899 & 331.7848350 & 11 & -75 & -74.996 \\ \hline
{}_{4}[2;20;3]_{5} & {}_{9}[0\,2\,6\,4\,3\,1\,2\,0] & \text{I} & 4 & 8.792846716 & -31.30336084 & 190.8183487 & 9 & -52 & -51.999 \\ \hline
{}_{4}[2;20;3]_{6} & {}_{9}[0\,2\,6\,4\,3\,1\,2\,0] & \text{II} & 4 & 12 & -48 & 340-16\pi^{2}/3 & 10 & -63 & -62.998 \\ \hline
{}_{4}[2;20;3]_{7} & {}_{9}[0\,2\,6\,4\,3\,1\,2\,0] & \text{II} & 4 & 12 & -48 & 340-16\pi^{2}/3 & 10 & -63 & -62.998 \\ \hline
{}_{4}[4;00;2]_{1} & {}_{9}[0\,4\,3\,3\,2\,2\,4\,0] & \text{I} & 4 & 9 & -187/6 & 175.4195474 & 9 & -57 & -57.002 \\ \hline
{}_{4}[4;00;2]_{2} & {}_{9}[0\,4\,3\,3\,2\,2\,4\,0] & \text{I} & 4 & 11.55386952 & -45.25588239 & 264.1497325 & 10 & -68 & -68.001 \\ \hline
{}_{4}[4;00;2]_{3} & {}_{9}[0\,4\,3\,3\,2\,2\,4\,0] & \text{I} & 4 & 4.902386695 & -7.990970201 & 56.17998921 & 8 & -47 & -47.002 \\ \hline
{}_{4}[4;00;2]_{4} & {}_{9}[0\,4\,3\,3\,2\,2\,4\,0] & \text{I} & 4 & 10.21041045 & -50.17907334 & 322.5897457 & 8 & -47 & -47.01 \\ \hline
{}_{4}[4;00;2]_{5} & {}_{9}[0\,4\,3\,3\,2\,2\,4\,0] & \text{II} & 4 & 11 & -47 & 279.6381054 & 9 & -57 & -57.00 \\ \hline
{}_{4}[4;00;2]_{6} & {}_{9}[0\,4\,3\,3\,2\,2\,4\,0] & \text{II} & 4 & 37/3 & -1366/27 & 300.3714968 & 10 & -68 & -68.00 \\ \hline
{}_{4}[4;01;2]_{1} & {}_{9}[0\,4\,4\,4\,1\,1\,4\,0] & \text{I} & 4 & 10+\sqrt{5} & -49.77642267 & 295.6819587 & 10 & -66 & -66.000 \\ \hline
{}_{4}[4;01;2]_{2} & {}_{9}[0\,4\,4\,4\,1\,1\,4\,0] & \text{I} & 4 & 10-\sqrt{5} & -29.27913288 & 166.6080529 & 8 & -45 & -45.001 \\ \hline
{}_{4}[4;01;2]_{3} & {}_{9}[0\,4\,4\,4\,1\,1\,4\,0] & \text{I} & 4 & 10.40651482 & -41.72527749 & 240.8799858 & 9 & -55 & -55.001 \\ \hline
{}_{4}[4;01;2]_{4} & {}_{9}[0\,4\,4\,4\,1\,1\,4\,0] & \text{I} & 4 & 4.260151848 & -9.922870654 & 24.06450982 & 7 & -36 & -36.001 \\ \hline
{}_{4}[6;00;1]_{1} & {}_{9}[0\,6\,2\,2\,1\,1\,6\,0] & \text{I} & 4 & 25/3 & -895/27 & 135.7333574 & 8 & -50 & -50.01 \\ \hline
\end{xltabular}
}
\appendix\setcounter{section}{1}
\section{Exact dimensions at weak coupling}\label{app:exact}

Table~\ref{tab:allStates} gives the coefficients of $\Delta=\Delta_0+\gamma_1g^2+\gamma_2g^4+\gamma_3g^6+O(g^8)$\footnote{For the two doublets of
degenerating solutions of section~\ref{sec:special} the remainder is $O(g^7)$.} mostly as decimals. Here we give their exact values for all
188 solutions. They are not derived but fitted to the numerical results, as in section~\ref{sec:strong}. 

For $\gamma_1$ the ansatz is a root of an irreducible polynomial with integer coefficients. Such a polynomial is found for every solution, and its other roots are the $\gamma_1$ of solutions with the same quantum numbers and the same Type. For the $d$ solutions whose
$\gamma_1$ are the roots of one polynomial of degree $d$ we then fit $\gamma_2$ and $\gamma_3$ together to the ansatz
\begin{equation}
\gamma_2=\sum_{i=0}^{d-1}\big(r_i+r_i'\,\pi^2\big)\,\gamma_1^{\,i},\qquad
\gamma_3=\sum_{i=0}^{d-1}\big(s_i+s_i'\,\pi^2+s_i''\,\pi^4+t_i\,\zeta_3\big)\,\gamma_1^{\,i},
\label{eq:conj}
\end{equation}
with rational coefficients. In all cases $r_i'=t_i=0$. Every fit uses at most 150 digits of the numerical values and
reproduces them to at least 240 digits. Table~\ref{tab:short} lists the solutions with $d\le2$, Table~\ref{tab:long} the
polynomials with $d\ge3$.

{\footnotesize\setlength{\tabcolsep}{3.4pt}\renewcommand{\arraystretch}{1.45}
\begin{longtable}{@{}l@{\ \ }c >{$}l<{$} >{$}l<{$} >{$}l<{$}@{}}
\caption{Exact coefficients of the 84 solutions with $d\le2$, whose $\gamma_1$ is rational or a root of a quadratic polynomial.
State ID and Type as in Table~\ref{tab:allStates}. The two solutions of one quadratic polynomial share a row.}\label{tab:short}\\
\toprule State ID & Type & \gamma_1 & \gamma_2 & \gamma_3\\\midrule\endfirsthead
\caption[]{(continued)}\\\toprule State ID & Type & \gamma_1 & \gamma_2 & \gamma_3\\\midrule\endhead
\bottomrule\endfoot
${}_{1}[0;00;1]_{1}$ & I & 4 & -16 & 128-\tfrac{56}{45}\pi^4\\
${}_{2}[0;00;2]_{1,2}$ & I & 5\pm\sqrt{5} & -18\mp8\sqrt{5} & \begin{aligned}[t]&185\pm\tfrac{437}{5}\sqrt{5}\\[2pt] &\quad{}+\tfrac{26}{3}\pi^2\pm\tfrac{10}{3}\sqrt{5}\,\pi^2-\tfrac{14}{9}\pi^4\mp\tfrac{14}{15}\sqrt{5}\,\pi^4\end{aligned}\\
${}_{2}[0;01;2]_{1}$ & I & 6 & -24 & 168-4\pi^2\\
${}_{2}[0;01;2]_{2}$ & I & 2 & -4 & 16-\tfrac{4}{3}\pi^2\\
${}_{2}[2;00;1]_{1}$ & I & 6 & -24 & 204+4\pi^2-\tfrac{28}{15}\pi^4\\
${}_{5/2}[1;10;2]_{1}$ & II & 8 & -32 & 224-\tfrac{16}{3}\pi^2\\
${}_{3}[0;00;2]_{2,1}$ & I & \tfrac{23}{3}\pm\tfrac{1}{3}\sqrt{37} & -\tfrac{7504}{297}\mp\tfrac{43886}{10989}\sqrt{37} & \begin{aligned}[t]&\tfrac{18242621}{323433}\pm\tfrac{43131321379}{442779777}\sqrt{37}\\[2pt] &\quad{}+\tfrac{242}{9}\pi^2\pm\tfrac{1654}{333}\sqrt{37}\,\pi^2-\tfrac{658}{135}\pi^4\mp\tfrac{98}{135}\sqrt{37}\,\pi^4\end{aligned}\\
${}_{3}[0;00;3]_{1}$ & I & 9 & -\tfrac{69}{2} & \tfrac{501}{2}-\tfrac{7}{2}\pi^2\\
${}_{3}[0;01;3]_{1}$ & I & 4 & -12 & \tfrac{139}{2}-\tfrac{8}{3}\pi^2\\
${}_{3}[0;01;3]_{3,2}$ & I & \tfrac{11}{2}\pm\tfrac{1}{2}\sqrt{17} & -\tfrac{71}{4}\mp\tfrac{225}{68}\sqrt{17} & \tfrac{247}{2}\pm\tfrac{15145}{578}\sqrt{17}-\tfrac{25}{12}\pi^2\mp\tfrac{79}{204}\sqrt{17}\,\pi^2\\
${}_{3}[0;02;3]_{1}$ & I & 4 & -12 & 68-\tfrac{8}{3}\pi^2\\
${}_{3}[0;02;3]_{2,3}$ & I & 4\pm2\sqrt{2} & -14\mp9\sqrt{2} & 98\pm\tfrac{269}{4}\sqrt{2}-\tfrac{4}{3}\pi^2\mp\tfrac{2}{3}\sqrt{2}\,\pi^2\\
${}_{3}[0;20;3]_{1,2}$ & I & 6\pm2\sqrt{3} & -20\mp10\sqrt{3} & 132\pm\tfrac{223}{3}\sqrt{3}-\tfrac{8}{3}\pi^2\mp\tfrac{4}{3}\sqrt{3}\,\pi^2\\
${}_{3}[2;00;2]_{1}$ & I & 9 & -\tfrac{447}{10} & \tfrac{194567}{375}+\tfrac{2897}{90}\pi^2-\tfrac{784}{135}\pi^4\\
${}_{3}[2;00;2]_{2}$ & I & 4 & -\tfrac{24}{5} & \tfrac{1936}{125}-\tfrac{16}{45}\pi^2+\tfrac{56}{135}\pi^4\\
${}_{3}[2;00;2]_{3}$ & I & \tfrac{25}{3} & -\tfrac{790}{27} & \tfrac{192725}{972}-\tfrac{65}{18}\pi^2\\
${}_{3}[2;00;2]_{4}$ & II & 10 & -42 & \tfrac{820}{3}-\tfrac{124}{9}\pi^2+\tfrac{28}{27}\pi^4\\
${}_{3}[2;01;2]_{1}$ & I & 7 & -27 & \tfrac{753}{4}-\tfrac{23}{6}\pi^2\\
${}_{3}[2;01;2]_{2,3}$ & I & \tfrac{13}{2}\pm\tfrac{1}{2}\sqrt{41} & -\tfrac{93}{4}\mp\tfrac{409}{164}\sqrt{41} & \tfrac{619}{4}\pm\tfrac{128135}{6724}\sqrt{41}-\tfrac{15}{4}\pi^2\mp\tfrac{137}{492}\sqrt{41}\,\pi^2\\
${}_{3}[4;00;1]_{1}$ & I & \tfrac{22}{3} & -\tfrac{790}{27} & \tfrac{62111}{243}+\tfrac{64}{9}\pi^2-\tfrac{308}{135}\pi^4\\
${}_{7/2}[1;10;3]_{3,4}$ & II & \tfrac{21}{2}\pm\tfrac{1}{2}\sqrt{21} & -41\mp\tfrac{17}{7}\sqrt{21} & \tfrac{1729}{6}\pm\tfrac{2801}{147}\sqrt{21}-\tfrac{59}{12}\pi^2\mp\tfrac{13}{84}\sqrt{21}\,\pi^2\\
${}_{7/2}[1;10;3]_{5,7}$ & II & \tfrac{15}{2}\pm\tfrac{1}{2}\sqrt{21} & -27\mp\tfrac{47}{14}\sqrt{21} & \tfrac{2275}{12}\pm\tfrac{5337}{196}\sqrt{21}-\tfrac{47}{12}\pi^2\mp\tfrac{5}{12}\sqrt{21}\,\pi^2\\
${}_{7/2}[1;11;3]_{2}$ & II & 8 & -30 & 212-\tfrac{8}{3}\pi^2\\
${}_{7/2}[1;11;3]_{1,3}$ & II & 8\pm2\sqrt{2} & -29\mp10\sqrt{2} & 194\pm\tfrac{625}{8}\sqrt{2}-4\pi^2\mp\tfrac{2}{3}\sqrt{2}\,\pi^2\\
${}_{7/2}[3;10;2]_{1}$ & II & 9 & -36 & \tfrac{2031}{8}-\tfrac{11}{2}\pi^2\\
${}_{7/2}[3;10;2]_{2}$ & II & 11 & -\tfrac{89}{2} & \tfrac{2523}{8}-\tfrac{35}{6}\pi^2\\
${}_{4}[0;00;3]_{2,1}$ & I & 9\pm\tfrac{2}{3}\sqrt{3} & -\tfrac{5813}{198}\mp\tfrac{3385}{594}\sqrt{3} & \tfrac{23023411}{143748}\pm\tfrac{61324289}{862488}\sqrt{3}-\tfrac{23}{6}\pi^2\pm\tfrac{22}{81}\sqrt{3}\,\pi^2\\
${}_{4}[0;00;3]_{7}$ & II & 11 & -41 & 282-\tfrac{31}{6}\pi^2\\
${}_{4}[0;00;3]_{9,8}$ & II & \tfrac{25}{2}\pm\tfrac{1}{2}\sqrt{17} & -\tfrac{209}{4}\mp\tfrac{169}{68}\sqrt{17} & \tfrac{3047}{8}\pm\tfrac{46639}{2312}\sqrt{17}-\tfrac{23}{4}\pi^2\mp\tfrac{13}{204}\sqrt{17}\,\pi^2\\
${}_{4}[0;00;4]_{1,2}$ & I & 9\pm\sqrt{5} & -\tfrac{1413}{44}\mp\tfrac{581}{220}\sqrt{5} & \tfrac{5570663}{21296}\pm\tfrac{917897}{532400}\sqrt{5}-\tfrac{17}{6}\pi^2\mp\tfrac{1}{30}\sqrt{5}\,\pi^2\\
${}_{4}[0;01;3]_{1}$ & I & 9 & -\tfrac{537}{14} & \tfrac{98550}{343}-\tfrac{7}{2}\pi^2\\
${}_{4}[0;01;3]_{10}$ & II & 12 & -48 & 340-\tfrac{16}{3}\pi^2\\
${}_{4}[0;01;4]_{16}$ & II & 12 & -48 & 340-\tfrac{16}{3}\pi^2\\
${}_{4}[0;02;4]_{1}$ & I & 6 & -\tfrac{33}{2} & \tfrac{2213}{24}-3\pi^2\\
${}_{4}[0;03;4]_{1,2}$ & I & 3\pm\sqrt{5} & -9\mp\tfrac{19}{5}\sqrt{5} & 55\pm\tfrac{607}{25}\sqrt{5}-\tfrac{4}{3}\pi^2\mp\tfrac{8}{15}\sqrt{5}\,\pi^2\\
${}_{4}[0;03;4]_{3,4}$ & I & 5\pm\sqrt{5} & -17\mp5\sqrt{5} & 117\pm\tfrac{207}{5}\sqrt{5}-\tfrac{4}{3}\pi^2\\
${}_{4}[0;20;4]_{1,2}$ & I & 8\pm\sqrt{2} & -\tfrac{101}{4}\mp\tfrac{25}{8}\sqrt{2} & \tfrac{2619}{16}\pm\tfrac{3021}{128}\sqrt{2}-\tfrac{17}{6}\pi^2\pm\tfrac{1}{4}\sqrt{2}\,\pi^2\\
${}_{4}[0;20;4]_{3,4}$ & I & 9\pm\sqrt{29} & -\tfrac{1749}{52}\mp\tfrac{7915}{1508}\sqrt{29} & \begin{aligned}[t]&\tfrac{8495575}{35152}\pm\tfrac{1246107847}{29562832}\sqrt{29}\\[2pt] &\quad{}-\tfrac{233}{78}\pi^2\mp\tfrac{979}{2262}\sqrt{29}\,\pi^2\end{aligned}\\
${}_{4}[0;20;4]_{9,11}$ & II & 9\pm\sqrt{13} & -33\mp\tfrac{73}{13}\sqrt{13} & 229\pm\tfrac{7651}{169}\sqrt{13}-4\pi^2\mp\tfrac{16}{39}\sqrt{13}\,\pi^2\\
${}_{4}[0;20;4]_{10,12}$ & II & 11\pm\sqrt{5} & -41\mp\tfrac{23}{5}\sqrt{5} & 283\pm\tfrac{823}{25}\sqrt{5}-4\pi^2\mp\tfrac{8}{15}\sqrt{5}\,\pi^2\\
${}_{4}[0;21;4]_{1,2}$ & I & 6\pm2\sqrt{2} & -18\mp10\sqrt{2} & 118\pm77\sqrt{2}-\tfrac{4}{3}\pi^2\mp\tfrac{2}{3}\sqrt{2}\,\pi^2\\
${}_{4}[2;00;2]_{1,2}$ & I & \tfrac{55}{6}\pm\tfrac{1}{6}\sqrt{145} & -\tfrac{66649}{1836}\mp\tfrac{86579}{53244}\sqrt{145} & \begin{aligned}[t]&\tfrac{4329193825}{9550872}\pm\tfrac{1515967314239}{40161416760}\sqrt{145}\\[2pt] &\quad{}+\tfrac{2017}{36}\pi^2\pm\tfrac{4979}{1044}\sqrt{145}\,\pi^2-\tfrac{245}{27}\pi^4\mp\tfrac{91}{135}\sqrt{145}\,\pi^4\end{aligned}\\
${}_{4}[2;00;2]_{4,3}$ & II & \tfrac{32}{3}\pm\tfrac{1}{3}\sqrt{10} & -\tfrac{2473}{54}\mp\tfrac{2173}{1080}\sqrt{10} & \begin{aligned}[t]&\tfrac{1190887}{3888}\mp\tfrac{28699349}{777600}\sqrt{10}\\[2pt] &\quad{}-\tfrac{551}{18}\pi^2\mp\tfrac{1507}{180}\sqrt{10}\,\pi^2+\tfrac{476}{135}\pi^4\pm\tfrac{154}{135}\sqrt{10}\,\pi^4\end{aligned}\\
${}_{4}[2;00;3]_{1,2}$ & I & \tfrac{47}{6}\pm\tfrac{1}{6}\sqrt{145} & -\tfrac{2789}{108}\mp\tfrac{15211}{15660}\sqrt{145} & \begin{aligned}[t]&\tfrac{344917}{1944}\pm\tfrac{323620037}{40872600}\sqrt{145}\\[2pt] &\quad{}-\tfrac{953}{324}\pi^2\mp\tfrac{1819}{46980}\sqrt{145}\,\pi^2\end{aligned}\\
${}_{4}[2;00;3]_{16,14}$ & II & 12\pm\sqrt{3} & -\tfrac{197}{4}\mp\tfrac{33}{4}\sqrt{3} & \tfrac{2941}{8}\pm\tfrac{227}{3}\sqrt{3}-\tfrac{14}{3}\pi^2\mp\tfrac{5}{6}\sqrt{3}\,\pi^2\\
${}_{4}[2;01;3]_{16}$ & II & 12 & -\tfrac{145}{3} & 346-\tfrac{44}{9}\pi^2\\
${}_{4}[2;01;3]_{13,18}$ & II & 9\pm\sqrt{6} & -\tfrac{191}{6}\mp\tfrac{29}{6}\sqrt{6} & 209\pm\tfrac{10741}{288}\sqrt{6}-\tfrac{79}{18}\pi^2\mp\tfrac{1}{3}\sqrt{6}\,\pi^2\\
${}_{4}[2;02;3]_{1,2}$ & I & 7\pm\sqrt{5} & -\tfrac{97}{4}\mp\tfrac{93}{20}\sqrt{5} & \tfrac{2583}{16}\pm\tfrac{14773}{400}\sqrt{5}-\tfrac{17}{6}\pi^2\mp\tfrac{1}{30}\sqrt{5}\,\pi^2\\
${}_{4}[2;20;3]_{1}$ & I & 6 & -\tfrac{33}{2} & \tfrac{735}{8}-3\pi^2\\
${}_{4}[2;20;3]_{6}$ & II & 12 & -48 & 340-\tfrac{16}{3}\pi^2\\
${}_{4}[2;20;3]_{7}$ & II & 12 & -48 & 340-\tfrac{16}{3}\pi^2\\
${}_{4}[4;00;2]_{1}$ & I & 9 & -\tfrac{187}{6} & \tfrac{45431}{216}-\tfrac{191}{54}\pi^2\\
${}_{4}[4;00;2]_{5}$ & II & 11 & -47 & \tfrac{7019}{24}-\tfrac{355}{18}\pi^2+\tfrac{28}{15}\pi^4\\
${}_{4}[4;00;2]_{6}$ & II & \tfrac{37}{3} & -\tfrac{1366}{27} & \tfrac{362681}{972}-\tfrac{59}{18}\pi^2-\tfrac{56}{135}\pi^4\\
${}_{4}[4;01;2]_{1,2}$ & I & 10\pm\sqrt{5} & -\tfrac{1423}{36}\mp\tfrac{55}{12}\sqrt{5} & \tfrac{45203}{162}\pm\tfrac{109501}{3240}\sqrt{5}-\tfrac{131}{27}\pi^2\mp\tfrac{1}{2}\sqrt{5}\,\pi^2\\
${}_{4}[4;01;2]_{3,4}$ & I & \tfrac{22}{3}\pm\tfrac{1}{3}\sqrt{85} & -\tfrac{2789}{108}\mp\tfrac{15833}{9180}\sqrt{85} & \tfrac{166307}{972}\pm\tfrac{188538049}{14045400}\sqrt{85}-\tfrac{317}{81}\pi^2\mp\tfrac{2323}{13770}\sqrt{85}\,\pi^2\\
${}_{4}[6;00;1]_{1}$ & I & \tfrac{25}{3} & -\tfrac{895}{27} & \tfrac{571825}{1944}+\tfrac{515}{54}\pi^2-\tfrac{70}{27}\pi^4\\
\end{longtable}}

For the polynomials with $d\ge3$ the coefficients in (\ref{eq:conj}) are long, and Table~\ref{tab:long} gives $\gamma_2$ and
$\gamma_3$ in the form
\begin{equation}
\gamma_2=\frac{R_2(\gamma_1)}{p'(\gamma_1)}\,,\qquad\gamma_3=\frac{R_3(\gamma_1)}{p'(\gamma_1)}\,,
\label{eq:Rform}
\end{equation}
where $p(z)$ is the polynomial of degree $d$ whose roots are the $\gamma_1$, and $R_2$ and $R_3$ are polynomials of degree at most
$d-1$. The coefficients of $R_2$ are rational, and $R_3$ has rational combinations of $1$, $\pi^2$ and $\pi^4$. Dividing by
$p'(\gamma_1)$ does not change the ansatz (\ref{eq:conj}), since $1/p'(\gamma_1)$ is itself a polynomial of degree at most $d-1$ in
$\gamma_1$: it only keeps the coefficients short.

{\footnotesize\setlength{\tabcolsep}{3.4pt}\renewcommand{\arraystretch}{1.2}\relpenalty=10000\medmuskip=4mu plus 2mu minus 0mu
\def\fl#1{\par\noindent\hangindent=2em\hangafter=1$#1$}\def\fc#1{\par\noindent\hangindent=2em\hangafter=0$#1$}
\begin{longtable}{@{}l@{\ \ }c@{\ \ }>{\raggedright\arraybackslash}p{10.35cm}@{}}
\caption{The remaining 104 solutions, one row for each polynomial $p(z)$ of degree $d\ge3$. The roots of $p$ are the $\gamma_1$
of the solutions whose numbers are written in the State ID, in the order of increasing $\gamma_1$. Their $\gamma_2$ and $\gamma_3$
follow from $R_2$ and $R_3$ through (\ref{eq:Rform}).}\label{tab:long}\\
\toprule State ID & Type & $p(z)$, $R_2(z)$, $R_3(z)$\\\midrule\endfirsthead
\caption[]{(continued)}\\\toprule State ID & Type & $p(z)$, $R_2(z)$, $R_3(z)$\\\midrule\endhead
\bottomrule\endfoot
${}_{3}[0;00;3]_{4,2,3}$ & I & \fl{p(z)=z^{3}-19z^{2}+96z-128}\fl{R_2(z)=-\tfrac{1}{11}\big(833z^{2}-7928z+13120\big)}\fl{R_3(z)=\tfrac{1}{378004}\big(398307089z^{2}-4570646128z+7929213824\big)}\fc{{}-\tfrac{\pi^2}{6}\big(47z^{2}-416z+640\big)}\\[3pt]
${}_{3}[0;01;3]_{4,6,5}$ & I & \fl{p(z)=z^{3}-21z^{2}+126z-168}\fl{R_2(z)=-2\big(39z^{2}-438z+700\big)}\fl{R_3(z)=\tfrac{1}{36}\big(20061z^{2}-221536z+340716\big)}\fc{{}-\tfrac{\pi^2}{6}\big(59z^{2}-670z+1064\big)}\\[3pt]
${}_{7/2}[1;10;3]_{2,6,1,8}$ & II & \fl{p(z)=z^{4}-36z^{3}+467z^{2}-2546z+4771}\fl{R_2(z)=-\tfrac{1}{2}\big(270z^{3}-6853z^{2}+54361z-129369\big)}\fl{R_3(z)=\tfrac{1}{85862}\big(82084072z^{3}-2062608597z^{2}+16132719300z-37501179761\big)}\fc{{}-\tfrac{\pi^2}{3}\big(47z^{3}-1204z^{2}+9682z-23616\big)}\\[3pt]
${}_{4}[0;00;2]_{3,2,1}$ & I & \fl{p(z)=3z^{3}-73z^{2}+553z-1274}\fl{R_2(z)=-\tfrac{1}{1332}\big(370966z^{2}-5195155z+15745562\big)}\fl{R_3(z)=\tfrac{1}{133065025776}\big(572971018055509z^{2}-7613237407507426z+22006693077681368\big)}\fc{{}+\tfrac{\pi^2}{18}\big(9901z^{2}-127834z+373184\big)}\fc{{}-\tfrac{14\pi^4}{45}\big(265z^{2}-3395z+9604\big)}\\[3pt]
${}_{4}[0;00;3]_{3,5,4,6}$ & I & \fl{p(z)=3z^{4}-110z^{3}+1407z^{2}-7252z+12488}\fl{R_2(z)=-\tfrac{2}{1665}\big(388072z^{3}-9779151z^{2}+74002196z-165755716\big)}\fl{R_3(z)=\tfrac{1}{99799795055250}\big(446215571125507144z^{3}-11861538548543839452z^{2}+97619570193582031187z-248315486908054596802\big)}\fc{{}-\tfrac{\pi^2}{27}\big(1231z^{3}-31053z^{2}+234644z-518728\big)}\\[3pt]
${}_{4}[0;00;4]_{10,8,6,5,9,4,7,3}$ & I & \fl{p(z)=z^{8}-70z^{7}+2052z^{6}-32724z^{5}+308444z^{4}-1744800z^{3}+5722832z^{2}-9811648z+6579328}\fl{R_2(z)=-\tfrac{1}{10}\big(2273z^{7}-129634z^{6}+3002728z^{5}-36327036z^{4}+245429040z^{3}-914632240z^{2}+1715542976z-1220537472\big)}\fl{R_3(z)=\tfrac{1}{69028933946492000}\big(87916837939732980516z^{7}-4777304000533594746233z^{6}+103949503767801269316126z^{5}-1157026669667332669154302z^{4}+6970568202797647488329440z^{3}-22118851419728258943481720z^{2}+33344838390183948474010272z-18693367783832907498185664\big)}\fc{{}-\tfrac{\pi^2}{3}\big(67z^{7}-3870z^{6}+90916z^{5}-1117548z^{4}+7688096z^{3}-29234480z^{2}+55960128z-40347776\big)}\\[3pt]
${}_{4}[0;01;3]_{4,2,3}$ & I & \fl{p(z)=z^{3}-26z^{2}+201z-468}\fl{R_2(z)=-\tfrac{1}{9}\big(893z^{2}-12945z+42318\big)}\fl{R_3(z)=\tfrac{1}{164592}\big(135031607z^{2}-2071249086z+7430685831\big)}\fc{{}-\tfrac{\pi^2}{27}\big(283z^{2}-4245z+13788\big)}\\[3pt]
${}_{4}[0;01;3]_{9,8,5,7,6}$ & I & \fl{p(z)=3z^{5}-119z^{4}+1821z^{3}-13345z^{2}+46384z-60392}\fl{R_2(z)=-\tfrac{2}{153}\big(30715z^{4}-915906z^{3}+9751103z^{2}-43286360z+66047704\big)}\fl{R_3(z)=\tfrac{1}{33504513097608}\big(54893670406174481z^{4}-1423290412791826989z^{3}+12048363828879932329z^{2}-33070610871057624841z-772509030666610576\big)}\fc{{}-\tfrac{\pi^2}{54}\big(3275z^{4}-100554z^{3}+1106311z^{2}-5112088z+8237240\big)}\\[3pt]
${}_{4}[0;01;4]_{6,3,5,7,4,1,2}$ & I & \fl{p(z)=z^{7}-58z^{6}+1386z^{5}-17636z^{4}+128428z^{3}-531504z^{2}+1146096z-978624}\fl{R_2(z)=-\tfrac{1}{14}\big(2662z^{6}-124383z^{5}+2315376z^{4}-21842624z^{3}+109188128z^{2}-270983568z+256425984\big)}\fl{R_3(z)=\tfrac{1}{25360382768}\big(30733479856201z^{6}-1398810168173061z^{5}+25248816970849304z^{4}-229545787092024636z^{3}+1097434274680539684z^{2}-2586281356610027632z+2327757765056317168\big)}\fc{{}-\tfrac{\pi^2}{3}\big(50z^{6}-2361z^{5}+44504z^{4}-425852z^{3}+2161264z^{2}-5441472z+5203584\big)}\\[3pt]
${}_{4}[0;01;4]_{15,11,14,10,8,13,9,12}$ & I & \fl{p(z)=z^{8}-62z^{7}+1618z^{6}-23116z^{5}+196644z^{4}-1011840z^{3}+3039600z^{2}-4790400z+2959488}\fl{R_2(z)=-\tfrac{1}{34}\big(7502z^{7}-387221z^{6}+8195180z^{5}-91632072z^{4}+579412528z^{3}-2044407920z^{2}+3651132416z-2466504576\big)}\fl{R_3(z)=\tfrac{1}{58293502745196144}\big(109404406195893304566z^{7}-5750969702780015554319z^{6}+124391345889394348469002z^{5}-1427639068753598597723588z^{4}+9316048498649922719972912z^{3}-34131810529074572366540544z^{2}+63598229298790221111721056z-44472492942196154050545408\big)}\fc{{}-\tfrac{\pi^2}{3}\big(66z^{7}-3437z^{6}+73372z^{5}-826956z^{4}+5264704z^{3}-18666944z^{2}+33403520z-22542336\big)}\\[3pt]
${}_{4}[0;02;4]_{5,3,2,4}$ & I & \fl{p(z)=z^{4}-26z^{3}+238z^{2}-892z+1128}\fl{R_2(z)=-\tfrac{1}{2}\big(177z^{3}-3143z^{2}+16914z-26644\big)}\fl{R_3(z)=\tfrac{1}{345760}\big(212426300z^{3}-3723529583z^{2}+19689954794z-30283054124\big)}\fc{{}-\tfrac{\pi^2}{3}\big(25z^{3}-463z^{2}+2618z-4292\big)}\\[3pt]
${}_{4}[0;02;4]_{12,11,6,8,10,9,7}$ & I & \fl{p(z)=z^{7}-46z^{6}+852z^{5}-8144z^{4}+42784z^{3}-121536z^{2}+170496z-89856}\fl{R_2(z)=-2\big(79z^{6}-2859z^{5}+39798z^{4}-268304z^{3}+907112z^{2}-1441296z+828288\big)}\fl{R_3(z)=\tfrac{1}{576537798}\big(623621718170z^{6}-22408159406741z^{5}+309140095686846z^{4}-2059620508116604z^{3}+6856507856942144z^{2}-10701777882981024z+6041218251514176\big)}\fc{{}-\tfrac{4\pi^2}{3}\big(12z^{6}-439z^{5}+6182z^{4}-42232z^{3}+145112z^{2}-235152z+137664\big)}\\[3pt]
${}_{4}[0;20;4]_{5,6,7,8}$ & I & \fl{p(z)=z^{4}-28z^{3}+272z^{2}-1040z+1184}\fl{R_2(z)=-\tfrac{2}{13}\big(606z^{3}-11325z^{2}+61056z-81496\big)}\fl{R_3(z)=\tfrac{1}{1709266}\big(1082841795z^{3}-20033974830z^{2}+106506432444z-139312986040\big)}\fc{{}-\tfrac{4\pi^2}{39}\big(101z^{3}-1907z^{2}+10436z-13912\big)}\\[3pt]
${}_{4}[0;21;4]_{3,4,5}$ & I & \fl{p(z)=z^{3}-20z^{2}+108z-128}\fl{R_2(z)=-4\big(17z^{2}-170z+248\big)}\fl{R_3(z)=\tfrac{4}{127}\big(14351z^{2}-139328z+192352\big)}\fc{{}-\tfrac{8\pi^2}{3}\big(3z^{2}-32z+48\big)}\\[3pt]
${}_{4}[2;00;3]_{5,3,4}$ & I & \fl{p(z)=z^{3}-28z^{2}+250z-712}\fl{R_2(z)=-\tfrac{1}{34}\big(3734z^{2}-65623z+277852\big)}\fl{R_3(z)=\tfrac{1}{71984018272}\big(66530296474432z^{2}-1184886218546053z+5121960719338468\big)}\fc{{}-\pi^2\big(11z^{2}-193z+820\big)}\\[3pt]
${}_{4}[2;00;3]_{10,8,7,9,6}$ & I & \fl{p(z)=z^{5}-47z^{4}+826z^{3}-6638z^{2}+23700z-30000}\fl{R_2(z)=-\tfrac{1}{18}\big(3013z^{4}-102416z^{3}+1173977z^{2}-5172930z+7491000\big)}\fl{R_3(z)=\tfrac{1}{1327260536931024}\big(1546769148720774838z^{4}-52074074853683545527z^{3}+588095144202499857681z^{2}-2531301078201682464450z+3575773453290228027000\big)}\fc{{}-\tfrac{\pi^2}{54}\big(935z^{4}-31894z^{3}+366448z^{2}-1614240z+2328000\big)}\\[3pt]
${}_{4}[2;00;3]_{15,11,13,12}$ & II & \fl{p(z)=z^{4}-44z^{3}+709z^{2}-4940z+12512}\fl{R_2(z)=-\tfrac{1}{2}\big(328z^{3}-10445z^{2}+107639z-357648\big)}\fl{R_3(z)=\tfrac{1}{237772}\big(239852505z^{3}-7510456488z^{2}+76097233898z-249520779136\big)}\fc{{}-\tfrac{\pi^2}{3}\big(58z^{3}-1877z^{2}+19686z-66560\big)}\\[3pt]
${}_{4}[2;01;3]_{3,5,4,2,1}$ & I & \fl{p(z)=3z^{5}-125z^{4}+2000z^{3}-15330z^{2}+56136z-78444}\fl{R_2(z)=-\tfrac{1}{18}\big(8105z^{4}-252605z^{3}+2821233z^{2}-13321866z+22402332\big)}\fl{R_3(z)=\tfrac{1}{35259363504}\big(113205192488608z^{4}-3489041059816543z^{3}+38495073527575233z^{2}-179252238335731638z+296747562992767596\big)}\fc{{}-\tfrac{\pi^2}{54}\big(2531z^{4}-80072z^{3}+909480z^{2}-4371852z+7464924\big)}\\[3pt]
${}_{4}[2;01;3]_{12,10,6,11,9,7,8}$ & I & \fl{p(z)=3z^{7}-171z^{6}+4060z^{5}-51894z^{4}+384128z^{3}-1637556z^{2}+3691968z-3350272}\fl{R_2(z)=-\tfrac{1}{18}\big(10860z^{6}-509699z^{5}+9643125z^{4}-93721126z^{3}+490343352z^{2}-1296319680z+1329466880\big)}\fl{R_3(z)=\tfrac{1}{17969880076046064}\big(74222426612988002548z^{6}-3468535647674399507263z^{5}+65306329853029729157495z^{4}-631290754299951913874978z^{3}+3282565307887562301168372z^{2}-8614590378325592480945728z+8751406169148136567820032\big)}\fc{{}-\tfrac{\pi^2}{54}\big(3873z^{6}-183508z^{5}+3507072z^{4}-34450052z^{3}+182244324z^{2}-487141056z+504593152\big)}\\[3pt]
${}_{4}[2;01;3]_{17,14,15}$ & II & \fl{p(z)=z^{3}-34z^{2}+379z-1388}\fl{R_2(z)=-\big(137z^{2}-3044z+16665\big)}\fl{R_3(z)=\tfrac{1}{568}\big(559196z^{2}-12408983z+67855548\big)}\fc{{}-\tfrac{\pi^2}{3}\big(43z^{2}-957z+5232\big)}\\[3pt]
${}_{4}[2;02;3]_{6,4,5,3}$ & I & \fl{p(z)=z^{4}-28z^{3}+270z^{2}-1032z+1200}\fl{R_2(z)=-\tfrac{1}{2}\big(197z^{3}-3699z^{2}+20396z-29080\big)}\fl{R_3(z)=\tfrac{1}{1632}\big(1085892z^{3}-20161893z^{2}+109434748z-150980200\big)}\fc{{}-\tfrac{\pi^2}{3}\big(33z^{3}-639z^{2}+3660z-5560\big)}\\[3pt]
${}_{4}[2;20;3]_{2,5,3,4}$ & I & \fl{p(z)=z^{4}-36z^{3}+458z^{2}-2384z+4048}\fl{R_2(z)=-\tfrac{1}{2}\big(261z^{3}-6493z^{2}+48896z-102888\big)}\fl{R_3(z)=\tfrac{1}{15008}\big(13452796z^{3}-332066663z^{2}+2467424616z-5039071960\big)}\fc{{}-\tfrac{\pi^2}{3}\big(41z^{3}-1021z^{2}+7696z-16296\big)}\\[3pt]
${}_{4}[4;00;2]_{3,4,2}$ & I & \fl{p(z)=3z^{3}-80z^{2}+674z-1735}\fl{R_2(z)=-\tfrac{1}{36}\big(11170z^{2}-181831z+653423\big)}\fl{R_3(z)=\tfrac{1}{1180895760}\big(3453036334561z^{2}-55940816699707z+195439775464238\big)}\fc{{}+\tfrac{\pi^2}{54}\big(6592z^{2}-108736z+368165\big)}\fc{{}-\tfrac{14\pi^4}{75}\big(121z^{2}-1962z+6513\big)}\\[3pt]
\end{longtable}}

\bibliographystyle{JHEP}
\bibliography{biblio}

\end{document}